\pdfoutput=1
\input{glyphtounicode}\pdfgentounicode=1
\documentclass[11pt,a4paper]{article}
\usepackage[T1]{fontenc}
\usepackage{lmodern}
\usepackage{amsmath,amssymb,amsthm,mathtools}
\usepackage[margin=1.08in]{geometry}
\usepackage{booktabs,array,enumitem,microtype,xcolor}
\usepackage{tikz}
\usepackage{multicol,needspace,placeins}
\usetikzlibrary{arrows.meta,calc,patterns}
\usepackage[font=small,labelfont=bf,margin=1.5em]{caption}
\usepackage[unicode,colorlinks=true,linkcolor=blue!45!black,citecolor=blue!45!black,urlcolor=blue!45!black]{hyperref}
\usepackage{accsupp}
\DeclareUnicodeCharacter{00D7}{\ensuremath{\times}}
\DeclareUnicodeCharacter{03B2}{\ensuremath{\beta}}
\DeclareUnicodeCharacter{03C1}{\ensuremath{\rho}}
\DeclareUnicodeCharacter{2102}{\BeginAccSupp{method=hex,unicode,ActualText=2102}\ensuremath{\mathbb{C}}\EndAccSupp{}}
\DeclareUnicodeCharacter{2115}{\BeginAccSupp{method=hex,unicode,ActualText=2115}\ensuremath{\mathbb{N}}\EndAccSupp{}}
\DeclareUnicodeCharacter{211D}{\BeginAccSupp{method=hex,unicode,ActualText=211D}\ensuremath{\mathbb{R}}\EndAccSupp{}}
\DeclareUnicodeCharacter{2192}{\ensuremath{\to}}
\DeclareUnicodeCharacter{2200}{\ensuremath{\forall}}
\DeclareUnicodeCharacter{2203}{\ensuremath{\exists}}
\DeclareUnicodeCharacter{2227}{\ensuremath{\wedge}}
\DeclareUnicodeCharacter{2264}{\ensuremath{\leq}}
\hypersetup{pdftitle={The energy-barrier scale limits passive quantum memory for every local Hamiltonian},pdfauthor={Seth Douglas and Nidhal Mghirbi}}
\newtheorem{mainthm}{Theorem}

\newtheorem{thm}{Theorem}[section]
\newtheorem{lem}[thm]{Lemma}
\newtheorem{prop}[thm]{Proposition}
\newtheorem{cor}[thm]{Corollary}
\theoremstyle{definition}
\newtheorem{defn}[thm]{Definition}
\newtheorem{ass}{Assumption}

\newcommand{\tr}{\operatorname{Tr}}
\newcommand{\id}{\mathrm{id}}
\newcommand{\dist}{\operatorname{dist}}
\newcommand{\ad}{\operatorname{ad}}
\newcommand{\eps}{\varepsilon}
\newcommand{\cE}{\mathcal E}
\newcommand{\cD}{\mathcal D}
\newcommand{\cN}{\mathcal N}
\newcommand{\cL}{\mathcal L}
\newcommand{\cR}{\mathcal R}
\newcommand{\cU}{\mathcal U}
\newcommand{\cH}{\mathcal H}
\newcommand{\ket}[1]{\lvert #1\rangle}
\newcommand{\bra}[1]{\langle #1\rvert}
\newcommand{\norm}[1]{\lVert#1\rVert}
\newcommand{\KMS}{\mathrm{KMS}}
\newcommand{\dd}{\mathrm d}
\newcommand{\ii}{\mathrm i}
\newcommand{\thref}[1]{Theorem~\textup{\ref{#1}}}
\newcommand{\lref}[1]{Lemma~\textup{\ref{#1}}}
\newcommand{\pref}[1]{Proposition~\textup{\ref{#1}}}

\definecolor{sea}{HTML}{096961}
\definecolor{rust}{HTML}{AB421D}
\definecolor{ink}{HTML}{213952}
\definecolor{gold}{HTML}{C88A24}
\tikzset{flow/.style={-{Stealth[length=2mm]},draw=ink,semithick},box/.style={draw=ink,rounded corners=2pt,align=center,minimum height=9mm,inner sep=4pt,fill=ink!4},every picture/.style={font=\small}}
\setlist{leftmargin=*,topsep=4pt,itemsep=3pt,parsep=0pt}
\newcommand{\EF}{E_{\mathrm F}}
\newcommand{\EC}{E_{\mathrm C}}
\newcommand{\EE}{\mathbb E}
\newcommand{\Adv}{\operatorname{Ad}}
\newcommand{\cost}{\ell_X}
\newcommand{\cl}{\mathcal C}
\newcommand{\hx}{\log(2+h)}
\newcommand{\Ord}{\mathrm{ord}}
\newcommand{\Fid}{F_0}
\newcommand{\ddist}{\mathsf P}
\newcommand{\calA}{\mathcal A}
\newcommand{\calB}{\mathcal B}
\makeatletter
\newcommand{\compacttoc}{%
 \renewcommand*{\l@section}{\@dottedtocline{1}{0em}{1.95em}}
 \setlength{\multicolsep}{6pt}
 \setlength{\columnsep}{1.6em}
 \renewcommand{\tableofcontents}{\section*{\contentsname}%
  \begin{multicols}{2}\raggedcolumns\@starttoc{toc}\end{multicols}}%
 \renewcommand*{\l@part}[2]{%
  \addpenalty{-\@highpenalty}\vskip 3pt plus 1pt
  \begingroup\parindent\z@\rightskip\@pnumwidth\parfillskip-\@pnumwidth
  \leavevmode\bfseries ##1\hfil\hb@xt@\@pnumwidth{\hss ##2}\par\nobreak
  \endgroup}%
 \renewcommand{\section}{\@startsection{section}{1}{\z@}%
  {-1.2ex plus -.3ex}{.9ex}{\normalfont\Large\bfseries}}}
\g@addto@macro\normalsize{\abovedisplayshortskip 4\p@ \@plus2\p@}
\AtBeginDocument{\abovedisplayshortskip 4\p@ \@plus2\p@}
\newcommand{\keeppart}{%
 \let\kp@addcl\addcontentsline
 \def\addcontentsline##1##2##3{\kp@addcl{##1}{##2}{##3}\nobreak
  \let\addcontentsline\kp@addcl}}
\makeatother
\title{\vspace{-2.5em}The energy-barrier scale limits passive quantum memory\\for every local Hamiltonian\\[.25em]\small One bath measurement bounds private information per site in dimensions $D\ge2$}
\author{\begin{tabular}{@{}c@{\qquad}c@{}}Seth Douglas & Nidhal Mghirbi\\[-1pt]\small\href{https://orcid.org/0009-0007-4708-3252}{0009-0007-4708-3252} & \small\href{https://orcid.org/0009-0005-6534-1118}{0009-0005-6534-1118}\end{tabular}\\[3pt]\normalsize\href{https://finite.works}{finite.works}}
\date{\normalsize December 2026\vspace{-.9em}}
\begin{document}
\maketitle
\begin{abstract}
How long can a passive quantum memory protect a qubit at fixed positive temperature? In a box of side $L$ in dimension $D\ge2$, local stabilizer codes have energy barriers of order at most $L^{D-2}$, and recent constructions in $D\ge3$ keep a qubit at low temperature for times $T$ with $\log T$ of that order up to logarithms. We prove that in $D\ge3$ no bounded finite-range Hamiltonian, commuting or not, does better under Gibbs-preserving Markovian noise with uniform single-site dissipation: storing even one qubit or one secret bit at fixed accuracy requires $\log T\le CL^{D-2}$ up to powers of $\log L$. For the Davies--Metropolis bath with all single-site jumps at a sufficiently low fixed temperature these constructions satisfy our assumptions and match this bound up to logarithms. In $D\ge3$, limits at this scale were known only for commuting Hamiltonians and their small perturbations. In the plane, storing $k$ qubits or secret bits on $N$ sites requires $\log(1+T)\le C\log^4(2+N/k)$. The bounds limit private information: for each waiting time $T$, one finite measurement of the purified bath, fixed before the input, leaves at most $C\exp(-cu^{1/4})$ nats of conditional mutual information per site in the plane and $Cu^{-2/(D-2)}$ up to logarithms for $D\ge3$, where $u=1+\log(1+T)$, for every encoding and reference. Public classical data can survive longer. Two finite-dimensional results carry the proof: small conditional mutual information bounds entanglement cost through the conditioning entropy and local dimension, and that cost with a second conditional mutual information bounds the correlations left by a measurement on one subsystem of a purification. Lean 4 proves the upper bounds for finite environments and both finite-dimensional results.
\end{abstract}
\begin{center}\small
The language models Claude Opus 5.5 and GPT-6.3 Astra assisted with this work. The authors take responsibility for every claim \mbox{(see \hyperref[method]{How this work was done}).}
\par\phantomsection\label{archive}Archive, LaTeX and Lean sources: \href{https://doi.org/10.5281/zenodo.25401693}{doi:10.5281/zenodo.25401693}.
Theorems~\ref{law}--\ref{onecopy} were first deposited there on \mbox{18~December~2026}, and the Lean proofs described in Appendix~\ref{lean} on \mbox{19~December~2026}.
\end{center}
\vspace{-3pt}\noindent{\small\textit{Keywords}\quad self-correcting quantum memory, private information, entanglement cost, Gibbs states\par
\par}
\par\vspace{-4pt}
{\small
\setlength{\baselineskip}{10.6pt}
\renewcommand{\numberline}[1]{\makebox[1.95em][l]{#1}}
\let\contentskip\addvspace
\renewcommand{\addvspace}[1]{\contentskip{.12pt plus .15pt}}
\compacttoc
\tableofcontents}
\section[Introduction]{Introduction}\label{intro}
A magnet can remember a bit long after the bath has learned its value.
A quantum memory has to do more. To return half of a Bell pair it must
retain correlations with the other half that a classical record in the
bath cannot explain. How long can a local system do this with no
intervention between encoding and decoding?

In a three-dimensional cube of side $L$ we prove that the logarithm of
the lifetime of even one qubit is at most linear in $L$ up to logarithmic
factors. This ceiling applies to every bounded finite-range Hamiltonian,
including noncommuting interactions, at fixed positive temperature under
Gibbs-preserving Markov dynamics, not necessarily in detailed balance, with uniform dissipation in every
single-site direction. The complete exact Davies--Metropolis bath, the Davies generator with Metropolis rates and all single-site jump operators, is
one example (\pref{davies}). Both the encoder and the decoder may act
on the entire system.

The power in dimension $D\ge3$ is $D-2$, the largest possible power of the energy barrier
for a logical error in a local stabilizer code. The system here need have
no distinguished code space. Yuan's constructions attain this power up to
logarithms \cite[Theorem 11]{yuan}. For the complete exact bath both his
lifetime argument and our assumptions apply to the same generator, so the
power is sharp up to logarithms there (Section~\textup{\ref{discussion}}).

A secret bit obeys the same ceiling as a qubit. An ordinary bit may be
public. Engineered diagonal Hamiltonians at low temperature can keep
public bits on the larger logarithmic time scale $L^{D-1}$ up to
logarithms \cite[Theorems B and 11.1]{private}. In this sense private
information lives one dimension lower than public information. Our
bound concerns what remains after one measurement of the purified bath.
It does not bound the lifetime of public classical data at the private scale.
In dimensions $D\ge3$, for commuting interactions and their sufficiently small perturbations, this separation was proved in
\cite[Theorems A and F and Corollary 3.1]{private}, with the lifetime bound $1+\log(1+T)\le C_\delta L^{D-2}$ and no
logarithmic factors. Here neither commutation nor smallness is assumed.

\subsection{One measurement works for all encodings}
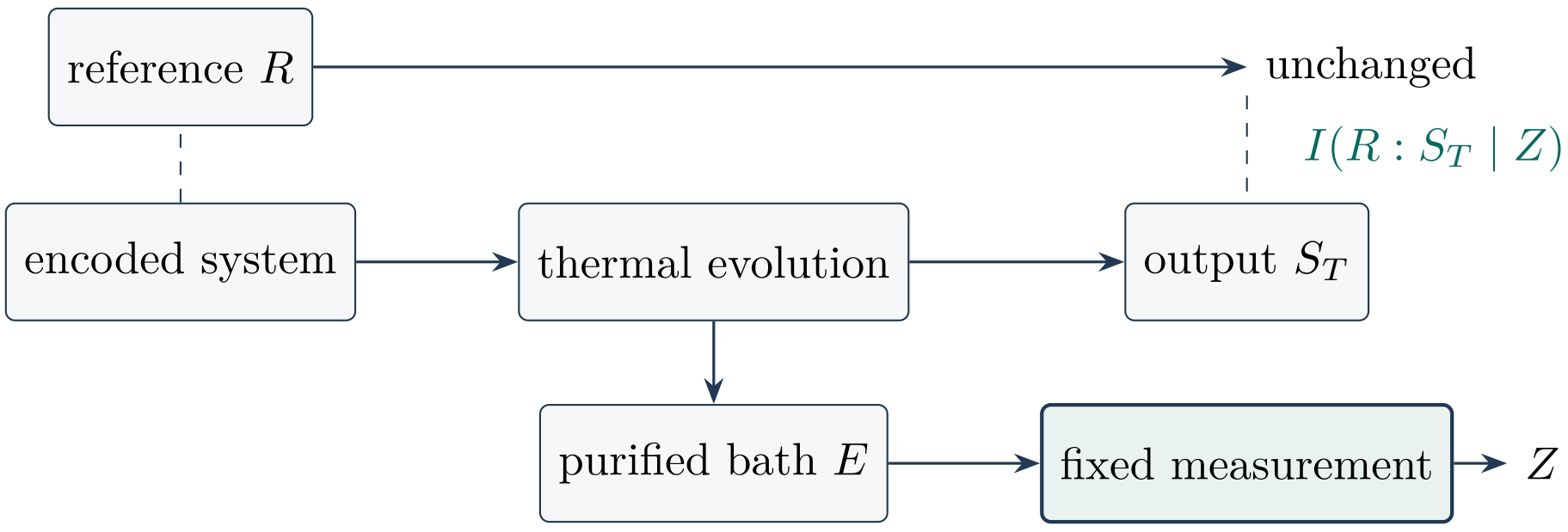
\begin{figure}[ht]
\centering
\begin{tikzpicture}
\node[box,minimum width=2.6cm] (s) at (0,0) {encoded system};
\node[box,minimum width=2.9cm] (w) at (4.1,0) {thermal evolution};
\node[box] (y) at (8.2,0) {output $S_T$};
\node[box] (e) at (4.1,-1.55) {purified bath $E$};
\node[box,fill=sea!9,line width=.8pt] (m) at (8.2,-1.55) {fixed measurement};
\node[box] (r) at (0,1.5) {reference $R$};
\draw[flow] (s)--(w);\draw[flow] (w)--(y);\draw[flow] (w)--(e);
\draw[flow] (e)--(m);\draw[flow] (m)--++(2,0) node[right]{$Z$};
\draw[flow] (r)--(8.2,1.5) node[right]{unchanged};
\draw[ink,dashed] (s)--(r);
\draw[ink,dashed] (8.2,1.28)--(y);
\node[anchor=west,text=sea] at (8.5,.87) {$I(R:S_T\mid Z)$};
\end{tikzpicture}
\caption{One storage experiment. The observer holds the entire complementary output, the purified bath $E$, and applies the fixed measurement (heavy box), chosen before the input, with answer $Z$. The decoder receives only the system output $S_T$. Dashed lines indicate correlations.}\label{experiment}
\end{figure}

Fix the waiting time $T$ and write $u=1+\log(1+T)$. In the experiment of
Figure~\ref{experiment}, the observer chooses a single finite measurement
before the input is known. The bounds hold simultaneously for every
joint input of the lattice and any reference.

\paragraph{Theorem A (informal).}
One measurement bounds the conditional mutual information per site
in every dimension $D\ge2$. In the plane the bound is
$C\exp(-cu^{1/4})$. In higher dimensions it is $Cu^{-2/(D-2)}$
up to powers of $\log(2+u)$ (\thref{law}).

\paragraph{Theorem B (informal).}
Storing $k$ secret bits or $k$ qubits at fixed accuracy in the plane
requires $u\le C_\delta\log^4(2+N/k)$.
In dimensions $D\ge3$ even one secret bit or qubit requires
$u\le C_\delta L^{D-2}\log^{2D+6}(2+L)$ (\thref{higher}).
At fixed positive storage rate the lifetime is bounded independently of size. For ordinary and hence secret
messages this was already known for every interaction, with a bound on $T$ polynomial in $N/k$
\cite[Corollary~3.1 and Theorem~D]{private}. Here the bounds on $u$ are $\log^4(2+N/k)$ in the plane and $L^{D-2}$
up to logarithms above it, they come from one classical bath record, and they also cover the entanglement-fidelity test.
Table~\textup{\ref{landscape}} compares these bounds with earlier storage limits.

\paragraph{Theorem C (informal).}
A state that nearly satisfies the local Gibbs identities has two
properties. A core and a separated ring are close to separable, and
three conditional mutual informations in a purification are small.
The error depends on the cost of cutting a shell (\thref{static}).

\paragraph{Theorems D and E (informal).}
Two estimates hold for arbitrary finite-dimensional states.
Small conditional mutual information bounds entanglement cost when
we also charge the entropy of the conditioning system (\thref{costbound}).
For a pure state on five registers, that cost and a second conditional
mutual information control what one measurement on a specified register
can leave correlated on the others (\thref{onecopy}). The measurement
uses one copy even though the cost is defined through many copies.

\begin{table}[ht]
\centering\small
\begin{tabular}{@{}>{\raggedright\arraybackslash}p{4.1cm}>{\raggedright\arraybackslash}p{4.9cm}>{\raggedright\arraybackslash}p{4.9cm}@{}}
\toprule Setting & Conclusion & Source\\\midrule
2D local stabilizers & Constant energy barrier for a logical error & Bravyi--Terhal \mbox{\cite[Theorem~2]{bt}}\\\addlinespace[4pt]
2D commuting qubits & Entanglement-fidelity lifetime ${aT=O_\delta((N/k)\log(2+N/k))}$ & Wang \mbox{\cite[Theorem~11.1]{wang}}\\\addlinespace[4pt]
2D general interactions & Polynomial lifetime bound for one qubit & Earlier work \mbox{\cite[Theorem~D]{plane}}\\\addlinespace[4pt]
Commuting, $D=3$ & Entanglement-fidelity lifetime bound $u=O_\delta(L)$ & Wang \cite[Theorem~10.1 and Proposition~9.5]{wang}\\\addlinespace[3pt]
Stabilizers, $D\ge3$ & Specified Pauli dynamics and encodings, $\log T=O(L^{D-2})$ & Yuan \cite[Theorem~73]{yuan}, Wang \cite[Theorem~23]{wanglife}\\\addlinespace[3pt]
Commuting or weakly perturbed, $D\ge3$ & Classical outcome, density $O(u^{-2/(D-2)})$ & Earlier work \cite[Theorems~A and~F]{private}\\\addlinespace[3pt]
General, $D\ge2$ & Quantum register, density $O(u^{-2/(D-1)})$ & Earlier work \cite[Theorem~D]{private}\\\addlinespace[3pt]
General 2D interactions & Classical outcome, density $O(\exp(-cu^{1/4}))$ & This paper, \thref{law}\\\addlinespace[3pt]
General, $D\ge3$ & Classical outcome, density $O(u^{-2/(D-2)})$ up to logs & This paper, \thref{law}\\
\bottomrule
\end{tabular}
\caption{Storage limits under the dynamics of each source. Density is conditional mutual information per site. The planar entanglement-fidelity estimate holds at fixed thickness, and $a$ denotes Wang's dissipation strength.}\label{landscape}
\end{table}

\subsection{What the storage test changes}
For local stabilizer Hamiltonians, Bravyi and Terhal \cite[Theorem 2]{bt} move a logical string through the plane at
bounded energy cost. Haah and Preskill \cite[Theorem 3 and Section~VIII]{hp} locate a logical operator on a thin slab
for commuting projector codes and explain the difficulty of splitting it into local operations. Landon-Cardinal and
Poulin \cite[Noise model]{lp} study a bounded-energy error sequence under local topological order. A barrier concerns
a path between states of a code. The question in Figure~\textup{\ref{experiment}} ranges over encodings anywhere in the
Hilbert space.

For specific self-correcting candidates the barrier controls the time scales of Davies dynamics. For the
two-dimensional toric code the largest relaxation time under the specified Davies dynamics is bounded uniformly in
the system size \cite{afh}. Below a critical temperature, dressed logical operators of the four-dimensional toric code
have relaxation times at least exponential in $L$, and their bound keeps the average input-state fidelity high for
times exponential in $L$ \cite{ahhh}. See \cite{dklp} for the toric code as a memory and \cite{brown} for a review.

For local commuting Pauli Hamiltonians with the single-qubit Davies couplings of \cite{temme} and a size-independent
positive minimum transition rate at fixed temperature, the mixing time is at most $O(N^2e^{2\beta\bar\varepsilon})$,
where $\bar\varepsilon$ is a generalized energy barrier that is at least the usual one \cite{temme}. For cyclic quantum
doubles in two dimensions the corresponding bound has a barrier independent of the system size \cite{klt}. Chesi,
Loss, Bravyi and Terhal give thermodynamic stability criteria for stabilizer and subsystem codes \cite{clbt}.

In three dimensions the cubic code has a barrier of order $\log L$ \cite{bh11}. On lattice sizes where it encodes a
bounded number of qubits, for fixed $0<a<1$ its memory time is at least of order $L^{ac\beta-3}$ for
$L\le e^{(1-a)\beta/3}$, with a constant $c>0$ from the source \cite{bh13}. A welded code has a barrier growing like
$L^{2/3}$ \cite{michnicki}, and stabilizer codes with translation and scale symmetry have a bounded barrier
\cite{yoshida}.

These scales are compatible with \thref{higher}. For a fixed number of qubits the planar upper bound allows a lifetime
independent of the size. For $D=4$ a time $e^{cL}$ gives $u=cL+O(1)$, below the upper bound
$C_\delta L^2\log^{14}(2+L)$.

In higher dimensions a stabilizer logical operator fits in a slab of
bounded thickness \cite[Proposition 1]{bt}. Sweeping it along a second
axis exposes only $O(L^{D-2})$ sites at the advancing boundary. Yuan \cite[Appendix C, Theorem 73]{yuan}
turns it into an upper bound by a reversible-chain comparison. His
single-qubit Pauli dynamics includes $X,Z$ updates with a heat-bath rate
comparison. The input lies in the code space or uses the decoder-defined
thermal encoding. The test is recovery of the entire register at
entanglement fidelity $2/3$. Wang \cite[Theorems 23 and 29]{wanglife} gives the per-qubit ceiling
$\log\kappa T\le\beta B_D+O(\log L)$ with $B_D=O(L^{D-2})$ for stabilizer codes, also for individual logical qubits.

Wang also bounded storage at fixed entanglement fidelity for
stabilizer Hamiltonians in every $D\ge3$ and for commuting Hamiltonians
in three dimensions \cite[Theorems 7.3, 8.1 and 10.1]{wang}.
His survival bound \cite[Theorem 5.2]{survival} counts logical Pauli
observables that can be read separately. His path analysis
\cite[Section 1]{wangpath} studies how often a thermal error is used
on a logical path. Here one decoder must return the entire register.

On the construction side, Balasubramanian, Davydova and Lin
\cite[Theorem 1.1(1), Eq.~(3), and Section 1.3, item 6]{bdl} give a three-dimensional
stabilizer memory for one qubit that persists to fixed error for a stretched-exponential time
at sufficiently low temperature. They leave the best exponent open.
Yuan \cite[Theorem 11 and Eqs.~(23)--(24)]{yuan} obtains the power $D-2$
for both the logarithmic lifetime and the number of logical qubits up to
logarithmic losses. A rate comparison for a classical error process
does not by itself establish the matrix inequality used here; for the exact bath both hold (Section~\textup{\ref{discussion}}).

In the commuting plane a complete local Davies bath already gives a linear one-qubit upper bound for arbitrary
encodings \cite[Theorem A]{commuting}. Wang \cite[Eq.~(11.3)]{wang} proves, at fixed thickness, an entanglement-fidelity bound of
the form
\[
 F\le 2^{-k}\exp\!\left(CN\,\frac{\log(2+z)}{1+z}\right),
 \qquad z=aT/B_t ,
\]
where $B_t$ is fixed by thickness and microscopic parameters. At $F\ge2^{-k}+\delta$, taking logs gives a lower bound
$\log(1+2^k\delta)\ge c_\delta k$ on the exponent. Inverting the increasing function $(1+z)/\log(2+z)$ gives the rate
in Table~\textup{\ref{landscape}}, by substitution of a sufficiently large multiple of $(N/k)\log(2+N/k)$. His right-weighted
unfiltered dissipation bound \cite[Eq.~(8.3)]{wang} differs from the averaged symmetric bound below. This sharper
entanglement-fidelity estimate applies on the intersection of the hypotheses.

For general planar interactions, \cite[Theorems D and F(D)]{plane} already excludes superpolynomial single-qubit
lifetimes, and in particular a self-correcting quantum memory. With a finite exponent $b_{\rm pl}$ depending only on
$\beta$ and the local bounds, it gives a polynomial lifetime bound $N^{b_{\rm pl}}$ for one qubit and, from
$N^{b_{\rm pl}+2}$, diamond distance $O(N^{-7/2})$ to an entanglement-breaking channel. This is stronger for a single
qubit. If $\log(2+N/k)=o((\log N)^{1/4})$, our bound $\exp(C\log^4(2+N/k))$ is $N^{o(1)}$, and hence lies below
these polynomial bounds for all sufficiently large $N$.

Our information estimate holds at all times. Measuring a quantum conditioning system can increase conditional mutual
information. Thus the quantum register of \cite[Theorem D]{private} presents a further problem even once its
information bound is known. We prove Claim L of \cite[Appendix J]{private} in the plane (Corollary~\textup{\ref{directplane}}; in the notation of that claim $b=4$ and
$\theta=1/72$).

\subsection{How equilibrium enters}
At sufficiently high temperature Bakshi, Liu, Moitra and Tang \cite[Theorem 4.20]{blmt} prove separability of the
entire Gibbs state under their locality bounds. At arbitrary fixed temperature, Kim \cite[Theorem 1 and Proposition
1]{kim} and Nishikawa and Kuwahara \cite[Theorem 1]{nk} obtain exponential decay of conditional mutual information
across a separating region. We use Kim's ordered products of real-time evolutions to allow an unrestricted term in
the exterior.

Goel's Theorem 4.1 \cite{goel} already gives exponentially accurate separability of separated Gibbs regions with a
polynomial size factor, including additional interactions inside the target regions. It covers multiple regions and
the corresponding doubled regions. This overlaps the separated-region separability conclusion of our Gibbs case, with a polynomial factor in the total site count in the general geometry. His Theorems 1.3 and A.13 also address the locality of a tilted Gibbs logarithm and the Markov estimate with terminal interactions. His companion \cite[Theorem D]{companion} treats
structured families of weighted joint tests along lines. Here the input to the measurement lemma can be any finite
state. The bound charges specified nearby dimensions, even for an arbitrarily large exterior. The measurement has a
prescribed support in a purification, which is essential when combining the answers.

\subsection{Proof idea and dependencies}

Surround a piece by three rings. In a purification there is a second copy of each ring. The first cut bounds the
entanglement cost between the inside and the doubled outside. Imagine a memory emitting two lists of systems. A small
conditional mutual information lets us interchange emissions from different lists. Many matched pairs then have
nearly the same state, while the entanglement across the two lists is bounded by the memory entropy. The
broadcasting inequality of Wyderka et al.\ \cite[Theorem 1]{wb} divides that budget among the matched pairs.

Entanglement cost is an asymptotic quantity. The single-copy measurement theorem uses the second cut to control what an
auxiliary measurement on a few copies can reveal. Sampling unused copies lets one keep just one actual input. The
third cut limits how much information the answer can add when the system is already known. Figure~\textup{\ref{ringfig}} in
Section~\textup{\ref{rings}} shows the cuts for one piece, and \lref{assembly}
combines measurements on disjoint regions.

The geometric problem is to make the cut errors small. Entropy production supplies approximate identities for small
powers of the state. We compare a patch with a Gibbs state having a free exterior potential. Opening the entire
boundary of a long planar strip would cost an exponential in its length. Instead we construct a linear map supported
on a slightly thicker strip and apply it on both sides of a short transverse cut. Recursing leaves a total exponent
polynomial in the logarithm of the length.

A broad face in higher dimensions defeats the planar count. We use
a second argument. On a finite block we maximize a reciprocal power
of a weighted inverse moment over channels that discard a core.
The multiplicative recovery bound compares the optimum to the one
for a slightly larger core. The ordered evolution has a first factor
common to all translations. A Gaussian average controls the cost of
translation. This permits Kim's entropy derivative
\cite[Eqs.~(11)--(15)]{kim} to control a logarithm without an additive
error in the recovered amplitude. The logarithmic recursion gives a
bounded loss per subdivision. A cut through a face now costs the size
of a ridge, of order $h^{D-2}$ up to logarithms at scale $h$.

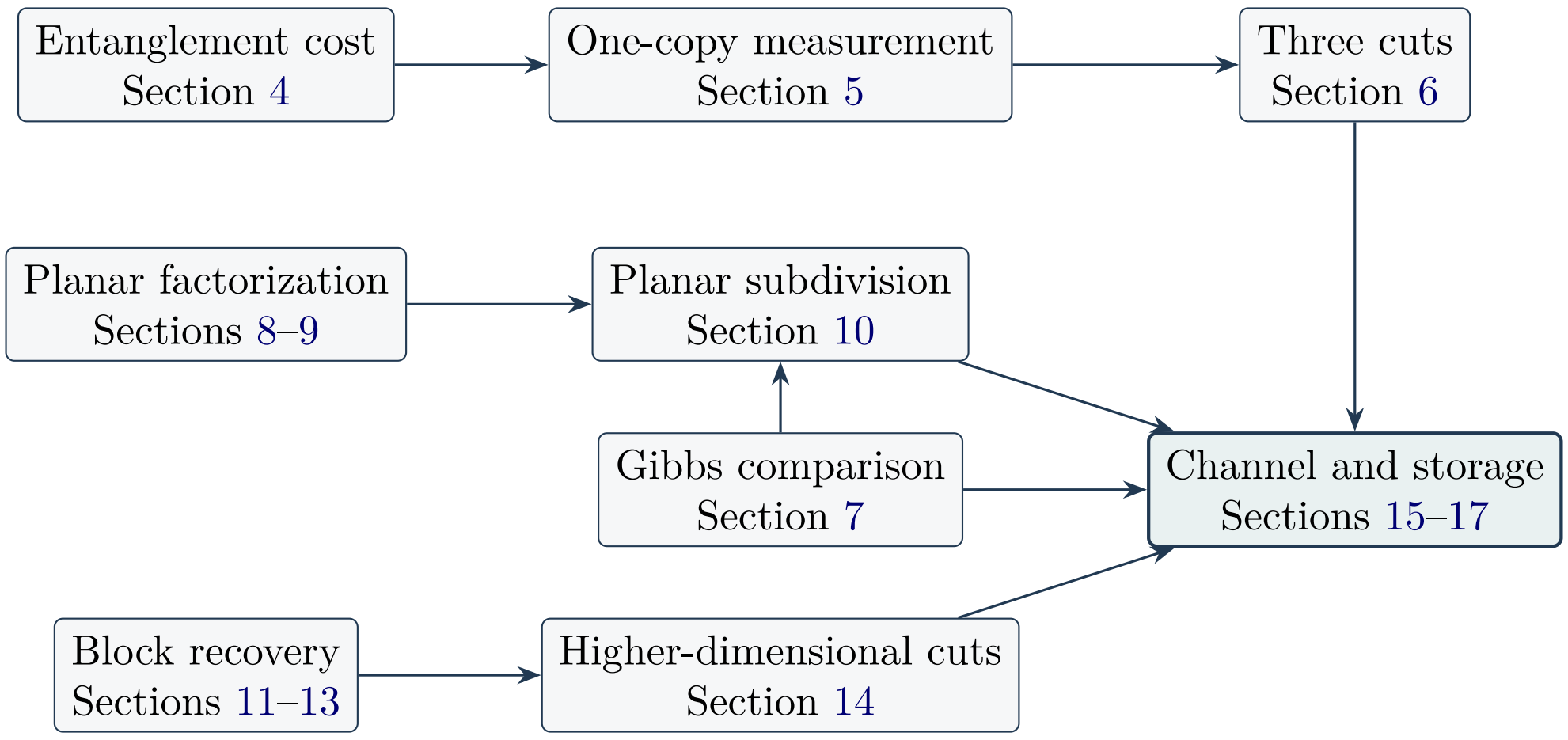
\begin{figure}[ht]
\centering
\begin{tikzpicture}
\node[box] (a) at (0,2) {Entanglement cost\\Section~\ref{cost}};
\node[box] (b) at (4.8,2) {One-copy measurement\\Section~\ref{record}};
\node[box] (c) at (9.6,2) {Three cuts\\Section~\ref{rings}};
\node[box] (d) at (0,0) {Planar factorization\\Sections~\ref{locality}--\ref{recovery}};
\node[box] (e) at (4.8,0) {Planar subdivision\\Section~\ref{shells}};
\node[box,fill=sea!9,line width=.8pt] (f) at (9.6,-1.55) {Channel and storage\\Sections~\ref{time}--\ref{storage}};
\node[box] (g) at (0,-3.1) {Block recovery\\Sections~\ref{sec:ordered}--\ref{sec:logrec}};
\node[box] (h) at (4.8,-3.1) {Higher-dimensional cuts\\Section~\ref{sec:broad}};
\node[box] (j) at (4.8,-1.55) {Gibbs comparison\\Section~\ref{patch}};
\foreach \x/\y in {a/b,b/c,c/f,d/e,e/f,g/h,j/f,h/f,j/e} \draw[flow] (\x)--(\y);

\end{tikzpicture}
\caption{The information estimates and the spatial estimates meet in the
storage proof. The Gibbs comparison enters the planar proof in
Section~\ref{shells} and the higher-dimensional proof in
Section~\ref{higherproof}, inside the channel and storage box.
The left column shows the starting points of the three arguments.}\label{dependencies}
\end{figure}

Section~\ref{setting} fixes the model and Section~\ref{results} states the
results. Figure~\ref{dependencies} shows the dependencies. Part I proves
the information inequalities. Part II compares the local state with a
Gibbs state and treats the plane, adapting \cite[Sections 6--8 and
Appendix A]{plane}. Part III treats higher dimensions. Part IV combines
disjoint measurements and converts information into lifetimes. The appendices cover broadcasting, Schmidt number, spatial decay and prior results.
Appendix~\ref{lean} describes Lean~4 proofs of Theorems~\ref{law} and~\ref{higher} for finite environments and of
Theorems~\ref{static}--\ref{onecopy}.

\section[Setting and assumptions]{Setting and assumptions}\label{setting}
We use the dynamics and one-shot tests of \cite[Section 2]{private}. We spell them out because changing which systems
the observer can access changes the question.
\subsection{The lattice and its channel}
\begin{ass}[Local interactions]\label{local}
The system $S$ occupies the box $\{1,\ldots,L\}^D$ or its periodic version, with $D\ge2$ and $N=L^D$. Distances use
the maximum norm, with periodic distances on a torus. A site has Hilbert space dimension at most $d_0$. The
Hamiltonian $H=\sum_\lambda H_\lambda$ is fixed. Each Hermitian term has diameter at most $r\ge1$ and norm at most
$J$, and each site meets at most $z_0$ terms. The inverse temperature $0<\beta<\infty$ is fixed. We set
\[
 K=\beta H,\qquad \sigma=e^{-K}/\tr e^{-K},\qquad
 \alpha_t(A)=e^{\ii tK}Ae^{-\ii tK}.
\]
\end{ass}
We discard scalar terms. Unused sites may have dimension one. A bounded number of spins can form one site, with the
bath acting on the full site algebra. Alternatively one may take them as separate vertices at the same position, with
a basis on each spin. With bounded multiplicity the same arguments count vertices in place of positions at a constant
cost. In this convention $N$ remains the volume.

\begin{defn}[Storage channel and environment]\label{channel}
We write $\cN_{t,s}$ for the channel on states from $s$ to $t$, and $\cN_T=\cN_{T,0}$. An isometry
$V_T:S\to S_T\otimes E$ realizes $\cN_T$ by tracing out $E$. We call $E$ the environment. It includes all purifying
degrees of freedom of an initially mixed bath. A finite measurement on $E$ is a positive operator-valued measure
(POVM) $\{M_z\}$ with $\sum_zM_z=I$. Its classical answer $Z$ defines the joint output
\[
 \omega_{RS_T Z}=\sum_z\tr_E\!\left[(I\otimes M_z)V_T\rho_{RS}V_T^\dagger\right]\otimes\ket z\bra z .
\]
Here and below identities on a reference are implicit. The reference $R$ is arbitrary and finite dimensional. The
environmental support of a finite-dimensional channel can be restricted to the span of the matrix entries of its
isometry over input and output. Measurements on this span extend to any larger dilation.
\end{defn}

\begin{ass}[Gibbs-preserving Markov evolution]\label{markov}
The completely positive trace-preserving propagators satisfy $\cN_{s,s}=\mathrm{id}$, compose at intermediate times, are absolutely continuous in each
endpoint on compact intervals and satisfy the following equations almost everywhere.
\[
 \partial_t\cN_{t,s}=\cL_{t*}\cN_{t,s},\qquad
 \partial_s\cN_{t,s}=-\cN_{t,s}\cL_{s*}.
\]
The locally integrable instantaneous generators $\cL_t$ in the Heisenberg picture generate unital
completely positive semigroups and satisfy $\cL_{t*}\sigma=0$ almost everywhere. The star denotes trace duality. Detailed balance is not assumed.
\end{ass}
In particular $\cN_{t,s}(\sigma)=\sigma$ by the second equation. During the wait there is no intervention by the
encoder or decoder. We allow any spatial range for the dynamics subject to the following bound.

\subsection{Dissipation in every single-site direction}
\begin{defn}[Norms and tests]\label{norms}
We use the ordinary trace for the Schatten norms $\norm{X}_p=(\tr |X|^p)^{1/p}$, with $\norm{X}$ the operator norm.
With $\tau=\sigma\otimes I_R/\dim R$, we set
\[
 (X,Y)_{\KMS}=\tr\sqrt\tau X^\dagger\sqrt\tau Y,\quad
 \norm{X}_{\KMS}=\norm{\tau^{1/4}X\tau^{1/4}}_2,\quad
 \norm{X}_\tau=\norm{X\sqrt\tau}_2 .
\]
The first norm uses the symmetric Kubo--Martin--Schwinger inner product. The last norm places the entire weight on
the right. At each site take a Hermitian orthonormal basis for the trace inner product on matrices. We denote their
combined list by $(A_j)_j$, extending each element by identities elsewhere. The sums over $j$ have no volume normalization.
\end{defn}

If $K=\sum_\lambda \lambda P_\lambda$ is the spectral resolution, write
\[
 A_x=\sum_{\lambda-\lambda'=x}P_\lambda A P_{\lambda'},\qquad
 J_{j\ell}=\sum_x f_\ell(x)(A_j)_x,\qquad
 \widehat J_{j\ell}= e^{K/4}J_{j\ell}e^{-K/4}.
\]
Thus $x$ is the dimensionless output energy minus the input energy. Equal gaps stay grouped. We use either row of the
following display, with fixed $b_f>0$ and $c_f\ne0$.
\begin{equation}\label{filters}
\begin{array}{lll}
& f_\ell(x)&\dd\nu(\ell)\\[2pt]
\text{Time shifts}&\exp(-b_fx^2-x/4+\ii\ell x/\beta)&
 \tfrac12{\bf1}_{[-1,1]}(\ell)\,\dd\ell\\
\text{Frequency shifts}&c_f\sqrt{\gamma(\ell)}\exp[-b_f(x-\beta\ell)^2]&
 \dd\ell\quad(\ell\in\mathbb R).
\end{array}
\end{equation}
In the second row $\gamma$ is nonnegative, bounded above and bounded away from zero on $[-1,1]$, and the following
form is finite. This interval condition suffices. Define
\begin{equation}\label{form}
 \cD(X)=\sum_j\int\!\!\int_{\mathbb R}
 \norm{[\alpha_v(\widehat J_{j\ell}),X]}_{\KMS}^2
 \frac{\dd v}{\cosh(2\pi v)}\,\dd\nu(\ell).
\end{equation}
The time-shift convention is that of \cite[Section 2]{private}. The frequency-shift row includes the Gaussian-filtered
jumps of Chen, Kastoryano and Gily\'en \cite[Sections I--II]{ckg} for the corresponding choices of parameters and
transition weight.

\begin{ass}[Dissipation bound]\label{bath}
At almost every time $t$ there is a probability law $\mu_t$ on the compact closure of the rotations
$\{\alpha_v:v\in\mathbb R\}$ such that, with fixed $c_{\rm d}>0$, all system matrices satisfy
\begin{equation}\label{diss}
 -\Re (X,\cL_t X)_{\KMS}
 \ \ge\ c_{\rm d}\int\cD(\cU X)\,\dd\mu_t(\cU).
\end{equation}
Here $\tau=\sigma$ on the system alone, and the left side is the Dirichlet form of $\cL_t$. The same filter parameters and dissipation constant apply throughout the family.
\end{ass}

\subsection{An example with all energy differences}
The complete exact Davies--Metropolis dynamics \cite{davies}, the Davies generator with Metropolis rates and all single-site jump operators, provides a concrete case of the assumptions for
noncommuting interactions too. We give the calculation of \cite[Proposition 2.6 and Lemma~B.1]{private} to fix the
time normalization.

\begin{defn}[Complete exact bath]\label{exact}
For a nonnegative rate function $a$, write
\[
 \cL_a(X)=\sum_{j,x}a(x)\left(B^\dagger X B-\tfrac12\{B^\dagger B,X\}\right),
 \qquad B=(A_j)_x .
\]
The braces denote the anticommutator. The exact bath takes $a(x)=\kappa\min(1,e^{-x})$ for fixed $\kappa>0$,
including $x=0$, with optional drift $\ii[H,X]$.
\end{defn}

\begin{prop}[Dissipation for the exact bath]\label{davies}
Under Assumption~\textup{\ref{local}} the exact bath preserves $\sigma$ and satisfies Assumption~\textup{\ref{bath}} with the time
shifts of \eqref{filters}, Haar probability on the closed rotation group and
$c_{\rm d}=\kappa e^{-1/(32b_f)}$. The bound persists on adding any Gibbs-preserving Markov generator.
\end{prop}
\begin{proof}
Write $G=\sqrt{\sigma}$. For the gap $x$, $GB=e^{-x/2}BG$, $B^\dagger=(A_j)_{-x}$ and $B^\dagger B$ commutes with
$G$. Pairing opposite gaps shows that $\cL_a$ preserves $\sigma$ for every $a(x)=e^{-x}a(-x)$, since
$B\sigma B^\dagger=e^x\sigma BB^\dagger$. The drift preserves the state and contributes zero real part.

Move a rotation from $X$ to the other factor of each commutator in \eqref{form} by invariance of the norm. Distinct
gaps define distinct characters on the closed group, since they already differ on the dense one-parameter group. Haar
averaging thus deletes cross terms between distinct gaps. The tilt in $\widehat J$ cancels $e^{-x/4}$. The remaining
phases have modulus one, the label measure has mass one and the integral of $1/\cosh(2\pi v)$ is $1/2$. Consequently
for $q(x)=e^{-2b_fx^2-x/2}$,
\[
 \int\cD(\cU X)\,\dd\mu_{\rm H}(\cU)
 =\tfrac12\sum_{j,x} e^{-2b_fx^2}\norm{[B,X]}_{\KMS}^2
 =-\Re(X,\cL_q X)_{\KMS}.
\]
For the second equality, cycling the trace gives the identities below. Reversing $x$ in the second sum then gives the
same rate $q(x)$ in all three terms.
\begin{align*}
 \norm{BX}_{\KMS}^2&=e^{-x/2}(X,B^\dagger B X)_{\KMS},\\
 \norm{XB}_{\KMS}^2&=e^{x/2}(X,XBB^\dagger)_{\KMS},\\
 (BX,XB)_{\KMS}&=e^{-x/2}(X,B^\dagger X B)_{\KMS}.
\end{align*}

The difference rates $a-c_{\rm d} q$ are nonnegative because
$-2b_f x^2+|x|/2\le1/(32b_f)$. They obey the same opposite-gap identity. Finally any unital completely positive map
$P$ preserving $\sigma$ in the dual is contractive for $\norm{X G}_2$ by Schwarz and stationarity, and for
$\norm{G X}_2$ by adjunction of the argument. Interpolate on Hilbert--Schmidt space using
\[
 Y\longmapsto\sigma^{z/2}P(\sigma^{-z/2}Y\sigma^{-(1-z)/2})\sigma^{(1-z)/2},
 \qquad 0\le\Re z\le1 .
\]
Imaginary powers are unitary, so scalar three lines at $1/2$ gives KMS contraction. Differentiating the squared norm
of a stationary semigroup at zero shows that the difference generator and any further stationary generator contribute
nonnegative dissipation. This proves \eqref{diss}.
\end{proof}

\subsection{Information, accuracy and secrecy}
\begin{defn}[Information measures]\label{info}
Logarithms are natural. For a state $\rho$ the entropy is \mbox{$H(A)=-\tr\rho_A\log\rho_A$}, with $H(A\mid B)=H(AB)-H(B)$ and
$I(A:B\mid C)=H(A\mid C)-H(A\mid BC)$. We omit a trivial conditioning register. For classical $C$ this is the mean of
the mutual informations in the conditional states. We write $D(\rho\Vert\eta)=\tr\rho(\log\rho-\log\eta)$ on nested
supports, and $+\infty$ otherwise. The binary entropy is $h_2(p)=-p\log p-(1-p)\log(1-p)$. Zero terms are interpreted
by continuity. We set $u=1+\log(1+T)$. For a classical register $M$ and the environment $E$ of
Definition~\textup{\ref{channel}}, $I(M:S_T)-I(M:E)$ is the private information of the input ensemble. For a pure input, the
coherent information is $I(R\rangle S_T)=\tfrac12[I(R:S_T)-I(R:E)]$.
\end{defn}

\begin{defn}[Codes for the channel]\label{scores}
A classical encoder prepares a state for each of $2^k$ equally likely messages $M$. A decoder acts on $S_T$ and has
average block error $p_e$ over these messages. The message is $\eps$-secret if
\[
 \tfrac12\norm{\omega_{ME}-2^{-k}I_M\otimes\omega_E}_1\le\eps.
\]
In one-shot lifetime statements we take $p_e$ and $\eps$ at most $1/16$ each.

For $k$ qubits let $q=2^k$ and $\Phi_q$ denote the projector onto $q^{-1/2}\sum_{a=1}^q\ket a\ket a$. The recovered
entanglement fidelity of encoder $\cE$ and decoder $\cR$ is
\[
 F=\tr\big[\Phi_q(\id\otimes\cR\cN_T\cE)(\Phi_q)\big].
\]
We require $F\ge q^{-1}+\delta$ for a fixed $\delta>0$. Both channels may be global and depend on $T$. 
\end{defn}

\begin{defn}[Approximation and doubling]\label{distance}
For states $\alpha,\eta$ write $v(\alpha,\eta)=\tfrac12\norm{\alpha-\eta}_1$,
$\Fid(\alpha,\eta)=\norm{\sqrt\alpha\sqrt\eta}_1$ and
$\ddist(\alpha,\eta)=\sqrt{1-\Fid(\alpha,\eta)^2}$. We write
\[
 f_j(A:B)_\alpha=\min_{\eta\colon\,\mathrm{SN}(\eta)\le j}\ddist(\alpha_{AB},\eta)^2 .
\]
Schmidt number at most $j$ means a mixture of vectors of Schmidt rank at most $j$. In particular $j=1$ means
separable. For a matrix $W$, $\ket W=\sum_{ab}W_{ab}\ket a\ket{\bar b}$ uses primed conjugate spaces for the column
indices. We double a state $\rho$ by the unit vector $\ket{\rho^{1/2+\ii t}}$. A positive-real-part power is zero on
the kernel. The live, or unprimed, marginal is always $\rho$.
\end{defn}

\begin{defn}[Formation and cost]\label{formdef}
For a bipartite density $\xi_{AB}$ let $\EF(\xi)$ be the minimum mean entropy of $A$ over finite pure ensembles for
$\xi$. The entanglement cost in nats is
\[
 \EC(\xi)=\lim_{n\to\infty}\frac{\EF(\xi^{\otimes n})}{n}
         =\inf_{n\ge1}\frac{\EF(\xi^{\otimes n})}{n}.
\]
We use the regularized formula throughout. Product ensembles give subadditivity and hence the equality. For several
pairs the two parties hold the two entire lists.
\end{defn}
We use the continuity bound
$\omega_d(t)=2t\log d+(1+t)h_2(t/(1+t))$ for $0\le t\le1$.

\subsection{Shells, panels and the three cuts}
A superscript $+a$ denotes the closed lattice neighbourhood of radius $a$.
The reference is at infinite distance from the lattice. The physical
partition is the same in both spatial arguments.
 
\begin{defn}[Pieces at resolution $h$]\label{pieces}
Take a sufficiently large integer $h$ and set
\[
 w=\lceil c_0\hx\rceil,\quad
 p=2\left\lceil C_0(1+w)^D/2\right\rceil,\quad s=1/p,\quad m=p/2,\quad W_{\rm p}=100w.
\]
Choose $C_0$ sufficiently large in terms of local bounds and then $c_0$ sufficiently large. We use the partition of
\cite[Definitions 6.2 and J.1]{private}. For $h<L$ split each axis into $\lfloor L/h\rfloor$ intervals of lengths
differing by at most one. Mark the first $W_{\rm p}$ sites of each. The union of marked coordinate bands is the wall. Reserve
the wall sites with a marked coordinate and another coordinate within $W_{\rm p}$ of a mark. The remaining rectangular parts
of the wall, split by bands and transverse intervals, are panels. Inside each complementary rectangle (room), the
sites of integer depth $jW_{\rm p}$ through $(j+1)W_{\rm p}-1$ from its faces form shell $j$, starting at depth zero.
\[
 \calA=\{\text{even shells}\},\quad
 \calB=\{\text{odd shells and panels}\},\quad
 A=\bigcup\calA,\quad B=\bigcup\calB,\quad C_* = S\setminus(AB).
\]
For $h\ge L\ge1000w$, instead divide one axis into $2\lfloor L/(2W_{\rm p})\rfloor$ balanced intervals, forming alternating
parallel slabs of widths $W_{\rm p}$ to $2W_{\rm p}$, with empty reserve. The parameter $h$ stays unchanged. For $L<1000w$ in this
regime we use a separate whole-system estimate.
\end{defn}

\begin{defn}[Tests and cuts]\label{cuts}
A piece $X\in\calA\cup\calB$ has patch $P=X^{+15w}$. For any $\rho$ on $RS$ and region $Q$ define
\begin{align}
 g_s(Q)&=\sum_{j:\,\mathrm{site}(j)\in Q}
 \norm{A_j\rho^s-\rho^s e^{sK}A_j e^{-sK}}_p^2,\qquad
 g_X=g_s(X^{+C_6 w\hx}).\label{tests}
\end{align}
The four nested regions and three intervening rings are
\[
 J_i=X^{+2iw}\ (1\le i\le4),\quad Y_i=J_{i+1}\setminus J_i,\quad
 U_i=J_{i+1}^c(J_{i+1}^c)'\ (1\le i\le3).
\]
Complements include $R$. In the doubled vector of Definition~\textup{\ref{distance}}, with $t$ uniform on $[-1,1]$,~put
\begin{align}
 \delta_i(t)&=I(J_iJ_i':U_i\mid Y_i),\qquad
 \bar\delta=\EE_t\sum_{i=1}^3\delta_i(t),\label{deltas}\\
 \cl_h(X)&=\min_{1\le j\le\dim X}\big\{f_j(X:Y_1)_\rho+
                               \sqrt{1+j}\,\bar\delta^{1/4}\big\}.\label{test}
\end{align}
Here $\dim X$ denotes Hilbert space dimension and $|X|$ counts sites. The same cuts can be used around any region $X$.
\end{defn}

\begin{defn}[Neighbourhoods for the matrix estimate]\label{hyp}
Write $\ell=\log(2+h)$. In $D\ge3$ let $k_0=\lceil C_3p\ell\rceil$,
$W=100k_0w$ and $\widehat g_X=g_s(X^{+C_7 W\ell})$.
The constants $C_3,C_7$ are fixed in Sections~\ref{sec:logrec} and
\ref{sec:broad}. We use
\[
 (\mathfrak g_X,b_D)=
 \begin{cases}
 (g_X,4),&D=2,\\
 (\widehat g_X,2D+6),&D\ge3 .
 \end{cases}
\]
Only the set of tested sites changes. The rings and the physical width
$W_{\rm p}=100w$ stay fixed.
\end{defn}
Table~\textup{\ref{notation}} collects the notation of this section.

\begin{table}[ht]
\centering\small\renewcommand{\arraystretch}{1.15}
\begin{tabular}{@{}lp{9.4cm}r@{}}
\toprule Symbol & Meaning & Source\\\midrule
$S,R,E,Z$ & System, reference, purified environment and classical answer & \ref{channel}\\
$K,\sigma$ & Dimensionless Hamiltonian and Gibbs density & Assumption~\textup{\ref{local}}\\
$u,k$ & $1+\log(1+T)$ and message length in bits or qubits & \ref{info}, \ref{scores}\\
$v,\ddist,f_j$ & Trace distance, purified distance, squared distance to Schmidt number at most $j$ & \ref{distance}\\
$h,w,p,s$ & Resolution, width, Schatten exponent and reciprocal power & \ref{pieces}\\
$A,B,C_*$ & Two unions of pieces and the reserve & \ref{pieces}\\
$P,J_i,Y_i,U_i$ & Patch, enlarged core, ring and doubled exterior & \ref{cuts}\\
$g_X,\bar\delta$ & Local test sum and mean sum over the three cuts & \ref{cuts}\\
$W,\mathfrak g_X,b_D$ & Larger buffer, dimension-$D$ test sum and log power & \ref{hyp}\\
\bottomrule
\end{tabular}
\caption{Notation for the lattice estimates. Letters in the information lemmas denote abstract registers until the cuts are substituted.}\label{notation}
\end{table}

\section[Main results]{A uniform measurement bounds private information}\label{results}
We state the bounds for any fixed isometric dilation of the waiting channel. A measurement may depend on the channel,
dilation and time. It has finitely many outcomes. Their number and the complexity of implementing the measurement are
unrestricted.

\begin{mainthm}[Private information in every dimension]\label{law}
Under Assumptions~\textup{\ref{local}}--\textup{\ref{bath}}, for each
$T\ge0$ there is one finite POVM on $E$ such that for all finite
references and joint~inputs,
\begin{align}
 I(R:S_T\mid Z)/N &\le C\exp(-c u^{1/4})
        &&(D=2),\label{planarlaw}\\
 I(R:S_T\mid Z)/N &\le C u^{-2/(D-2)}\log^{\,2+2b_D/(D-2)}(2+u)
        &&(D\ge3).\label{strong}
\end{align}
Here $b_D=2D+6$ for $D\ge3$. The same bounds per site hold for
$I(M:S_T)-I(M:E)$ for every ensemble and prior, and for twice the
coherent information for every pure joint input.
\end{mainthm}

\begin{mainthm}[Storage at the energy-barrier scale]\label{higher}\label{lifetime}
Under the assumptions of \thref{law}, either storage test of
Definition~\textup{\ref{scores}} with $k\ge1$ requires
\begin{equation}\label{eq:cut46}
\begin{aligned}
 k&\le C_\delta N e^{-c u^{1/4}},
 & u&\le C_\delta\log^4(2+N/k) &&(D=2),\\
 k&\le C_\delta N u^{-2/(D-2)}\log^{\,2+2b_D/(D-2)}(2+u),
 & u&\le C_\delta L^{D-2}\log^{b_D}(2+L) &&(D\ge3).
\end{aligned}
\end{equation}
For secret bits the constants use the fixed secrecy and error thresholds.
\end{mainthm}
In three dimensions the density bound is $C u^{-2}\log^{26}(2+u)$ and
even a single qubit requires $u\le C_\delta L\log^{12}(2+L)$.
At any fixed positive storage rate the lifetime is bounded independently of size.

\begin{mainthm}[Local estimate at Schmidt number one]\label{static}
Under Assumption~\textup{\ref{local}}, for sufficiently large $c_0$
there are fixed $a,C,h_0$ and neighbourhood constants as in
Definitions~\textup{\ref{cuts}}--\textup{\ref{hyp}} such that for $h\ge h_0$,
the following bounds hold for every piece and every joint state,
\begin{align}
 f_1(X:Y_1)_\rho+\sqrt{2}\,\bar\delta^{1/4}
 &\le h^{-24}+Ch^a e^{Cs\ell^4}g_X^{1/32}
       &&(D=2),\label{onetest}\\
 \cl_h(X)\le f_1(X:Y_1)_\rho+\sqrt{2}\,\bar\delta^{1/4}
 &\le h^{-4(D+4)}+Ch^a e^{Cs h^{D-2}\ell^{b_D}}\mathfrak g_X^{1/32}
       &&(D\ge2).\label{rankhyp}
\end{align}
\end{mainthm}

The next two results apply to arbitrary finite-dimensional states.
Here $S$ denotes a conditioning register and the dimensions need no
spatial interpretation.
 
\begin{mainthm}[Cost of the two ends]\label{costbound}
For every state on $ASB$, with $x=I(A:B\mid S)$, $d=\min(\dim A,\dim B)$ and $k\ge1$ an integer,
\begin{align}
 \EC(A:B)&\le H(S)/k+\omega_d\bigl(\min(1,C k x^{1/4})\bigr),\label{optcost}\\
 \EC(A:B)&\le C(1+\log d+H(S))x^{1/8}(1+|\log x|).\label{costeq}
\end{align}
The latter expression is zero at $x=0$.
\end{mainthm}

\begin{mainthm}[One-copy measurement]\label{onecopy}
For a pure state $\psi_{AMSUB}$ let $\delta=I(AM:U\mid S)$ and
$l=1+\log\dim(AMS)$. Then
\begin{equation}\label{single}
 \min_{Z\ {\rm from\ a\ finite\ POVM\ on}\ B} I(A:U\mid Z)
       \le 2\EC(A:SUB)_\psi+C l\,\delta^{1/8}.
\end{equation}
In the cost on the right $M$ has been discarded.
\end{mainthm}

\begin{prop}[Spatial limitation]\label{lower}
In each $D\ge2$ there are nearest-neighbour qubit Gibbs states and slabs at $h=L\to\infty$ with $g_X=f_1(X:Y_1)=0$
and $\delta_1(t)\ge c_1 e^{-C_1 w}$ for every $t$. Thus even allowing a fixed polynomial in $h$, no universal spatial
remainder $\exp(-c w^{1+\epsilon})$ with $\epsilon>0$ suffices for these doubled conditional mutual informations.
\end{prop}

Table~\textup{\ref{constants}} records the choices of constants. Sections~\ref{cost}
and \ref{record} prove Theorems~\ref{costbound} and \ref{onecopy}.
Sections~\ref{shells} and \ref{higherproof} prove \thref{static}.
Sections~\ref{time}--\ref{storage} prove the storage bounds.
Appendix~\textup{\ref{example}} proves \pref{lower}.

\begin{table}[ht]
\centering\small
\begin{tabular}{@{}l>{\raggedright\arraybackslash}p{6cm}>{\raggedright\arraybackslash}p{5.7cm}@{}}
\toprule Constants & Choice & Dependence\\\midrule
$D,d_0,r,J,z_0,\beta$ & Fixed in Assumption~\textup{\ref{local}} & Microscopic data, including any occupancy bound\\\addlinespace[3pt]
$b_f,c_f,\gamma,c_{\rm d}$ & Fixed in \eqref{filters} and \eqref{diss} & Additional bath data for time bounds\\\addlinespace[3pt]
$C_0,c_0$ & Short power, then width in Definition~\textup{\ref{pieces}} & Local bounds and the decay rates in Parts II and III\\\addlinespace[3pt]
$C_3,C_6,C_7$ & Number of steps and radii of the test sets & Volume exponent and depths of the subdivisions\\\addlinespace[3pt]
$q,b,b_1$ & Volume, log norm and Taylor exponents in \pref{prop:multi27} & Fixed before $c_0$ as specified there\\\addlinespace[3pt]
$b_D$ & $4$ in the plane, $2D+6$ above & Dimension only\\\addlinespace[3pt]
$c,C$ & Positive, may change between bounds & Fixed data above, independent of $L,h,T,\rho,\dim R$\\\addlinespace[3pt]
$C_\delta$ & Lifetime bound in Section~\textup{\ref{storage}} & Fidelity margin $\delta$ or secrecy and error thresholds\\
\bottomrule
\end{tabular}
\caption{Dependence of constants. Pure information inequalities use absolute constants. A polynomial in a scale has fixed degree.}\label{constants}
\end{table}

\FloatBarrier
\keeppart\part{Measuring a purification}
\section[Entanglement cost]{Small conditional information bounds entanglement cost}\label{cost}
We first prove a continuity estimate that charges only a changed tensor factor. Then we use a strip integral to build
two isometries whose order can be exchanged in a specified state. The entropy between their output lists gives the
entanglement-cost estimate. All registers in this part are finite.

\begin{lem}[Ensembles and distances]\label{ensemble}
The formation minimum exists and is realized by a rank-one POVM on any purifier. Formation is convex and cannot
increase under a local channel. The distance $\ddist$ is contractive under channels, satisfies the triangle
inequality and obeys
$v\le\ddist\le\sqrt{v(2-v)}$. Moreover $f_j$ is the minimum mean sum of Schmidt probabilities after the first $j$ in
decreasing order.
\end{lem}
\begin{proof}
The graph of pure states and their entropies is compact. Its convex hull is compact by the finite-dimensional convex
hull theorem, giving the minimum and convexity. In a Schmidt basis of a purification, the components of each
subnormalized ensemble vector divided by the corresponding positive Schmidt amplitudes and conjugated give a
measurement vector. Their outer products sum to the identity on the support by the ensemble identity. Complete on the
null space. Refining a local channel to individual Kraus outcomes on each member preserves the opposite marginal on
average, so concavity of entropy proves monotonicity.

The maximum overlap of purifications is $\Fid$, by the polar decomposition of $\sqrt\alpha\sqrt\eta$ and enlargement
of the purifying space. Thus $\ddist$ is the minimum trace distance of purifications. Matching two comparisons on
their common middle purification proves the triangle inequality. Isometric dilation and partial trace give
contractivity and $v\le\ddist$. For the upper bound, take $G=\eta+(\alpha-\eta)_+=\alpha+(\alpha-\eta)_-$. Its trace
is $1+v$. On its support $\norm{\sqrt\alpha G^{-1/2}}\le1$ and
\begin{equation}\label{overlap}
 \Re\tr\eta\sqrt\alpha G^{-1/2}
 =\tr\sqrt G\sqrt\alpha-\Re\tr(G-\eta)\sqrt\alpha G^{-1/2}\ge1-v .
\end{equation}
The first term is at least one by operator monotonicity. The left side is at most $\Fid$ by trace duality since
$\norm{G^{-1/2}\sqrt\eta}\le1$.

For the last assertion, purify a rank-$j$ mixture with orthogonal flags and match an optimal purification of $\alpha$
to it. Each normalized vector in the induced ensemble of $\alpha$ overlaps a rank-$j$ vector in squared modulus at
most the sum of its leading $j$ probabilities, by projecting onto the latter vector's left support. Cauchy--Schwarz
over the flags bounds the squared overlap by the mean of these sums. Conversely, truncate each ensemble vector to
these coefficients, normalize and reweight the mixture proportionally to the original weights times the retained
masses. The flagged purifications attain that mean as squared overlap. Compactness gives the minimum as before.
\end{proof}

\begin{lem}[Continuity with a common tensor factor]\label{continuity}
At trace distance $v$ the conditional entropy of a $d$-dimensional register changes by at most $\omega_d(v)$,
independently of the conditioning dimension. For $\alpha,\eta$ on $AB$ and any common state $\zeta$ on $A'B'$, with
$d=\min(\dim A,\dim B)$ and $b=\sqrt{v(2-v)}$,
\[
 \left|\EF(\alpha\otimes\zeta)-\EF(\eta\otimes\zeta)\right|\le\omega_d(b),
 \qquad |\EC(\alpha)-\EC(\eta)|\le\omega_d(b).
\]
\end{lem}
\begin{proof}
We give Winter's argument \cite[Corollary 4, its proof and Proposition 5]{winter}. The state $G/(1+v)$ above has two
mixture representations using the normalized positive and negative parts of the difference. Conditional entropy
exceeds its average over a binary mixture by between zero and the entropy of the mixing bit, by adjoining the bit and
using strong subadditivity. The two residual entropies differ by at most $2\log d$. Rescaling gives the~first~bound.

Suppose $A$ is the smaller side. The vector of $\sqrt\alpha G^{-1/2}\sqrt\eta$ has marginal operators bounded by
$\alpha$ and $\eta^{\mathsf T}$, since both states are dominated by $G$. Add to its projector the tensor product of
the two marginal deficits divided by their common trace, omitting a zero deficit. The resulting coupling has these
two exact marginals. By \eqref{overlap} its overlap probability with $\ket{\sqrt\eta}$ is at least $(1-v)^2$, hence
its trace distance to that pure state is at most $b$.

Use an optimal formation measurement for $\eta\otimes\zeta$ on its square-root purification. Repeat with the coupling
in the first slot. The register $A'B'$ together with the answer is unchanged since the first purifying marginal is
still $\eta^{\mathsf T}$. The new ensemble may be mixed, but its mean left entropy bounds formation from above by
refinement. On subtracting the original mean, the entropy of $A'$ given the answer cancels. Apply conditional entropy
continuity to $A$ given $A'$ and the answer. Reverse the two states to get the other inequality. Replacing one tensor
factor at a time, dividing by the number of copies and taking the limit proves the cost bound.
\end{proof}

The analytic strip comes from Kim \cite[Eqs.~(11), (15)]{kim}. The far edge also enters the crossed entropy
inequality \cite[Theorem C.2]{private}. Goel \cite[Eq.~(4.2) and Proposition A.4]{goel} retains both edges for Gibbs
states. Here unitarity controls the imaginary edge for an arbitrary density, and we need both orders at one time.

\begin{lem}[Two ordered products]\label{strip}
For a faithful state $\xi_{ASB}$ let $x=I(A:B\mid S)_\xi$ and $z=1/2+\ii t$. With $t$ uniform on $[-1,1]$,
\begin{equation}\label{order}
 \EE_t\norm{\xi^z-\xi_{BS}^z\xi_S^{-z}\xi_{AS}^z}_2^2\le Cx
\end{equation}
and the same estimate holds in the reverse order. There is a common $t$ with both norms at most $C\sqrt x$.
\end{lem}
\begin{proof}
On $0\le\Re z\le1/2$ set
$f(z)=\tr \xi^{1-z}\xi_{BS}^z\xi_S^{-z}\xi_{AS}^z$.
It is bounded for the fixed density by its finite exponential expansion. On the imaginary edge $|f|\le1$ by
unitarity. On the other edge $\xi^z$ has Hilbert--Schmidt norm one. The ordered product has the same norm, since in
its squared norm tracing over $B$ first gives $\xi_S^{-\bar z}\xi_S\xi_S^{-z}=I$. Hence $1-\Re f$ is nonnegative
throughout. Direct differentiation gives $f(0)=1$, $f'(0)=-x$.

The far-edge Poisson density at real $y\in(0,1/2)$ is
$\sin(2\pi y)/(\cosh(2\pi t)+\cos(2\pi y))$, by mapping the strip to the upper half-plane with $e^{2\pi\ii z}$. Drop
the nonnegative near-edge term, divide by $y$ and apply Fatou's lemma as $y\downarrow0$. This gives
\[
 \int_{\mathbb R}\frac{\pi(1-\Re f(1/2+\ii t))}{\cosh^2(\pi t)}\,\dd t\le x .
\]
Twice the numerator without $\pi$ is the squared difference in \eqref{order}. The weight is bounded below on the
requested interval. Interchange the two ends and average the sum.
\end{proof}

\begin{figure}[ht]
\centering
\begin{tikzpicture}
\draw[flow] (-.45,0)--(11.2,0);
\foreach \x/\n in {.9/1,2.4/2,4.4/k}{
 \node[box,fill=sea!10,minimum width=1.05cm] at (\x,0) {$P$};
 \draw[flow] (\x,.49)--(\x,1.1) node[above]{$A_{\n}A'_{\n}$};}
\foreach \x/\n in {6.4/1,7.9/2,9.9/k}{
 \node[box,fill=rust!10,minimum width=1.05cm] at (\x,0) {$Q$};
 \draw[flow] (\x,.49)--(\x,1.1) node[above]{$B_{\n}B'_{\n}$};}
\foreach \x in {3.4,8.9}{
 \node[fill=white,inner sep=1.5pt] at (\x,0) {$\cdots$};
 \node at (\x,1.38) {$\cdots$};}
\draw[ink,dashed] (5.4,-.7)--(5.4,1.72);
\node[below] at (5.4,-.72) {memory entropy $H(S)$};
\node[left] at (-.45,0) {$S$};\node[right] at (11.2,0) {$S$};
\end{tikzpicture}
\caption{Memory $S$ passes through $k$ copies of $P$ and then $k$ of $Q$ (Lemma~\textup{\ref{lists}}). Discard the primed outputs. The entropy $H(S)$ at the dashed cut bounds the entanglement of formation of all matched pairs $(A_i,B_i)$ together.}\label{emissions}
\end{figure}
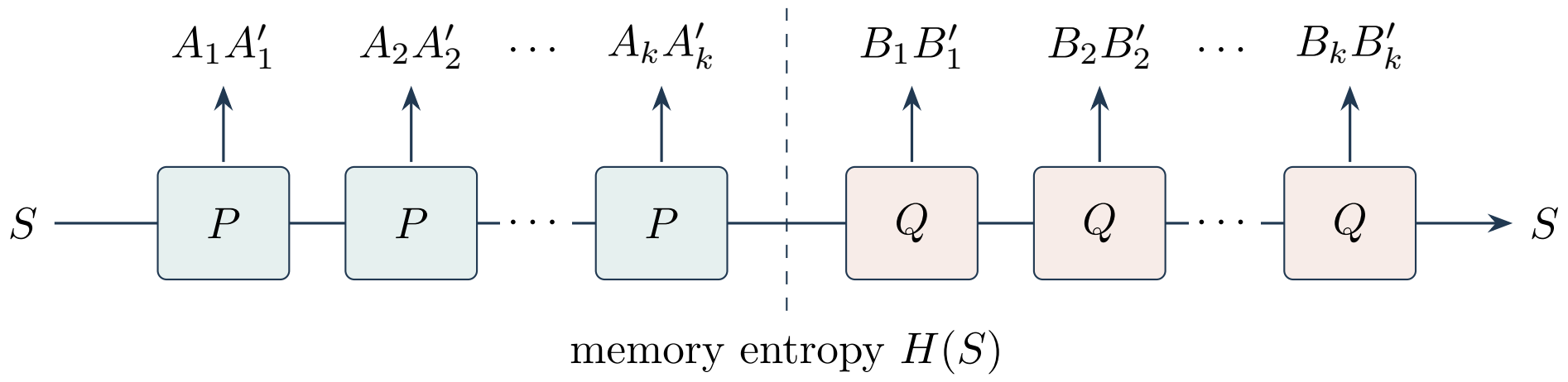

\begin{lem}[Two lists of outputs]\label{lists}
For every positive integer $k$ and faithful $\xi$ as in \lref{strip}, there is a state $\tau_k$ on $k$ pairs with
identical matched marginals $\eta$ such that
\[
 \EF(\tau_k)\le H(S)_\xi,\qquad v(\eta,\xi_{AB})\le\min(1,C k^2\sqrt x).
\]
\end{lem}
\begin{proof}
Choose the common $z$ and write $\theta=\xi_S$. On the memory $S$ introduce two isometries by their output matrices
\[
 P_{aa'}=\bra a\xi_{AS}^z\ket{a'}\theta^{-z},\qquad
 Q_{bb'}=\bra b\xi_{BS}^z\ket{b'}\theta^{-z}.
\]
The indices $i=(a,a')$ or $j=(b,b')$ are emitted coherently. Both maps preserve $\theta$ upon forgetting the output.
Indeed $\sum_i P_i^\dagger P_i=I$ follows by tracing $\xi_{AS}^{\bar z}\xi_{AS}^z$ over $A$, and
$\sum_iP_i\theta P_i^\dagger=\theta$ follows by tracing the opposite product. The calculation for $Q$ uses $B$.

Start with the memory purification $\ket{\theta^z}$. Emitting $P$ then $Q$ gives the vector of the ordered product in
\eqref{order}, by multiplying blocks. The opposite order gives the other product. In either case the first indices
have marginal within $C\sqrt x$ of $\xi_{AB}$. Subtracting the vectors gives
\[
 \sum_{ij}\norm{[P_i,Q_j]\sqrt\theta}_2^2\le Cx.
\]
Emit $k$ copies of the first isometry and then $k$ of the second (Figure~\textup{\ref{emissions}}). The initial purifier and all first outputs are on
the left, the final memory and all second outputs on the right. Entanglement across this cut is $H(S)_\xi$, since the
memory at the cut has density $\theta$ and the suffix is isometric. Discard the private indices, purifier and final memory.

For pair $i$ move to an interleaving in which its two emissions are consecutive, preserving each list's order. This
takes at most $k^2$ adjacent interchanges. Each costs $C\sqrt x$ in vector norm by the commutator estimate, since the
prefix leaves memory marginal $\theta$ and the suffix is isometric. The consecutive pair has the two-output marginal
by stationarity. Take a common random permutation of both lists. This averages the matched marginals and preserves
the formation upper bound by convexity and local unitary invariance.
\end{proof}

\begin{proof}[Proof of \thref{costbound}]
The broadcasting theorem \cite[Theorem 1]{wb}, proved in Appendix~\textup{\ref{broadcast}} for the regularized formula, gives
$k\EC(\eta)\le\EC(\tau_k)\le\EF(\tau_k)$ with no independence requirement. Apply Lemmas~\textup{\ref{lists}} and
\ref{continuity}, using $\sqrt{v(2-v)}\le\min(1,\sqrt{2v})$ and monotonicity of $\omega_d$. Approximation by faithful
densities and continuity give \eqref{optcost} also at a kernel. For $0<x<1$ choose $k=\lceil x^{-1/8}\rceil$, using
$\omega_d(t)\le Ct\log(ed/t)$. For $x\ge1$ use $\EC\le\log d$. At zero let $k\to\infty$.
\end{proof}

\section[A measurement on one copy]{Entanglement cost gives a measurement on one copy}\label{record}
Consider a pure state $\psi_{AMSU B}$. Only $B$ is available for the measurement. To obtain a bound in terms of
regularized formation we will use a fixed group of $q$ positions inside a much larger ensemble of $n$ copies. The
first lemma charges only the $q$ factors that change. The second makes their $U$ systems almost independent after
conditioning. The last step implements the answer with a POVM on $B$ alone.

\begin{lem}[Changing selected factors]\label{few}
Write $\tau=\psi_{AMSU}$, $\sigma=\psi_{SU}$ with $U$ the right party, $\delta=I(AM:U\mid S)$ and
$l=1+\log\dim(AMS)$. For every bipartite $\zeta$,
\begin{equation}\label{replace}
 0\le \EF(\tau\otimes\zeta)-\EF(\sigma\otimes\zeta)
                 \le C l\,\delta^{1/8}.
\end{equation}
On $n$ copies, let $Z$ be the result of a rank-one POVM on $B^n$ realizing $\EF(\tau^{\otimes n})$. For every set
$T_0$ of $q$ positions and rank-one measurement of $M_{T_0}$ with answer $a$,
\begin{equation}\label{accessible}
 I(U^n:a\mid Z)\le q C l\,\delta^{1/8}.
\end{equation}
\end{lem}
\begin{proof}
Discarding $AM$ gives the lower bound. By Fawzi--Renner \cite[Eqs.~(2)--(3)]{fr}, with natural logarithms a channel
on $S$ recovers a state $\widetilde\tau$ from $\sigma$ with $\Fid(\widetilde\tau,\tau)\ge e^{-\delta/2}$. Thus
$v\le\ddist\le\sqrt{1-e^{-\delta}}\le\sqrt\delta$. Recovery acts on the left and cannot increase formation even with
$\zeta$ attached. In \lref{continuity}, $\sqrt{v(2-v)}\le\sqrt{2v}$ and the smaller log dimension is at most
$\log\dim(AMS)$. Hence the comparison costs at most $Cl v^{1/4}$, which proves \eqref{replace}.

By optimality $H(U^n\mid Z)=\EF(\tau^{\otimes n})$. After both measurements, discard $A_{T_0}$ on the left. The
ensemble averages to $\tau^{\otimes(n-q)}\otimes\sigma^{\otimes q}$ up to reordering. Its formation is at most
$H(U^n\mid Za)$, by refining any mixed branch and using entropy concavity. Subtract and replace just those $q$
factors successively by \eqref{replace}. This proves \eqref{accessible}.
\end{proof}

\begin{lem}[Sampling unused systems]\label{sampling}
For any classical-quantum state on $Z U^n$ and fixed $q$ there are disjoint deterministic sets $P_0,T_0$ with
$|T_0|=q$, and a finite measurement $W$ on $U_{P_0}$, such that
\begin{equation}\label{sample}
 \sum_{i\in T_0} H(U_i\mid ZW)-H(U_{T_0}\mid ZW)=o(1).
\end{equation}
The error tends to zero as $n\to\infty$ at fixed $q,\dim U$, uniformly in the state and the size of $Z$.
\end{lem}
\begin{proof}
First consider the distribution obtained by measuring the same informationally complete POVM at every position,
giving $Y_i$ with alphabet size $a_0$. Such a POVM is obtained from small multiples of coordinate projections and
projections onto sums of two basis vectors with relative phases $1,\ii$, completed to the identity. Their real span
contains all Hermitian matrices. The product measurement on $q$ factors therefore has a linear inverse on its image
of finite norm $K_q$ from $\ell_1$ to trace norm.

For a uniform random permutation $\pi$ define
\[
 b_j=\EE_\pi H(Y_{\pi(j+1)}\mid ZY_{\pi(1)}\cdots Y_{\pi(j)}),
                    \qquad 0\le j<n .
\]
They decrease from at most $\log a_0$ to at least zero by conditioning and interchanging unused positions in the
average. For $m_0=\lfloor n/2\rfloor\ge q$, summation over $0\le j<m_0$ telescopes for each offset, giving some $j$ with
\[
 \sum_{t=0}^{q-1}(b_j-b_{j+t})\le q^2\log(a_0)/m_0 .
\]
The left side is the permutation average of the sum of the next $q$ marginal entropies minus their joint entropy, all
conditioned on $Z$ and the first $j$ answers. This follows by expanding the joint entropy in order. Fix a permutation
attaining at most the average. Use the first $j$ positions for $P_0$ and the next $q$ for $T_0$. Actually measure
only $P_0$, obtaining $W$.

The classical entropy difference is the mean relative entropy to the product of the conditional one-position laws.
Pinsker's inequality and Jensen's inequality bound the mean $\ell_1$ error by $q\sqrt{2\log(a_0)/m_0}$. Those laws
come from measuring the conditional density on $U_{T_0}$ and the product of its conditional marginals. Applying the
inverse gives mean trace-norm error at most $K_q q\sqrt{2\log(a_0)/m_0}$. The product has entropy the sum in
\eqref{sample}. Conditional entropy continuity in dimension $(\dim U)^q$ finishes the proof.
\end{proof}

\begin{proof}[Proof of \thref{onecopy}]
Use the ensemble of \lref{few} and the positions given by \lref{sampling}. For the auxiliary answer $a$ choose the
measurement of $M_{T_0}$ that realizes formation of the $q$ copies of $\psi_{A:SUB}$. Its support is disjoint from
those producing $Z,W$. In particular forgetting $Z,W$ leaves exactly the ensemble marginal on $A_{T_0},a$. Since $W$
was obtained on the $U$ side, data processing and the chain rule give
\[
 I(U_{T_0}:a\mid ZW)\le I(U_{T_0}W:a\mid Z)
 \le I(U^n:a\mid Z)\le Cql\,\delta^{1/8}.
\]
Forgetting $a$ leaves the original $A_{T_0}U_{T_0}ZW$ marginal. The entropy triangle inequality in each classical
branch gives
\begin{align}
 I(A_{T_0}:U_{T_0}\mid ZW)
 &\le I(a:U_{T_0}\mid ZW)+2H(A_{T_0}\mid a ZW)\notag\\
 &\le C q l\,\delta^{1/8}+2\EF\big((\psi_{A:SUB})^{\otimes q}\big).\label{fewcost}
\end{align}
Here conditioning on $ZW$ can only decrease $H(A_{T_0}\mid a)$. Strong subadditivity yields
\[
 H(U_{T_0}\mid A_{T_0}ZW)\le\sum_{i\in T_0}H(U_i\mid A_i ZW).
\]
Subtracting from \eqref{sample} gives
\[
 \sum_{i\in T_0} I(A_i:U_i\mid ZW)
 \le I(A_{T_0}:U_{T_0}\mid ZW)+o(1).
\]

For each such $i$ the answer $(Z,W)$ is realizable on $B_i$ alone. All other copies can be prepared independently
within the measurement. More explicitly, for the joint effects $F_z$ of these two measurements on $B_i$ and the other
systems in density $\lambda$, take
$\tr_{\rm aux}[(I\otimes\sqrt\lambda)F_z(I\otimes\sqrt\lambda)]$.
These are positive, sum to identity and give the required joint statistics with $A_iU_i$. The auxiliary measurement
giving $a$ is absent. The one-copy infimum is thus bounded by the average over $i$. Divide \eqref{fewcost} with the
sampling error by $q$, send $n\to\infty$ first and then $q\to\infty$. The inverse norm in \lref{sampling} need never
be uniform in $q$.

Finally measurements of $B$ give decompositions of its complementary marginal into possibly mixed densities.
Conversely refine any such decomposition into pure vectors, apply \lref{ensemble} and group the answers. The compact
graph of densities and their $A:U$ mutual information has a compact convex hull. Minimization at fixed marginal
therefore attains its value with a finite list.
\end{proof}

\section[Three cuts and a local record]{Two cuts give separability and three give a local record}\label{rings}
To use \thref{onecopy} we need two different conditional mutual informations in the same purification. First we
compare each with its ordinary counterpart. The first cut will bound the cost in \eqref{single}, the second will
bound the error and the third will control the effect of keeping the measurement outcome.

\begin{lem}[Doubling]\label{double}
For any $\chi_{LBR}$ and $t$ uniform on $[-1,1]$, in the vector $\ket{\chi^{1/2+\ii t}}$,
\begin{equation}\label{doubleeq}
 \EE_t I(LL':RR'\mid B)
 \le C(1+\log\dim L)\, I(L:R\mid B)_\chi^{3/8}.
\end{equation}
\end{lem}
\begin{proof}
Take $\chi$ faithful and $z=1/2+\ii t$. In the vector of $\chi_{LB}^z\chi_B^{-z}\chi_{BR}^z$, reshape across
$LL'B:B'RR'$. Its coefficient matrix has entries
\[
 \sum_{a,b}(\chi_{LB}^z)_{\ell i,\ell'a}
              (\chi_B^{-z})_{ab}(\chi_{BR}^z)_{b r,j r'} .
\]
The first rectangular matrix has column Gram matrix $\chi_B$ by tracing out $L$. The last has row Gram matrix
$\chi_B$ by tracing out $R$. Removing the two outer isometries leaves $\chi_B^{1-z}$, so the cut entropy is
$H(B)_\chi$. Tracing the live $R$ in the product times its adjoint cancels the two middle powers against $\chi_B$,
giving the exact live $LB$ marginal. Thus $H(LL'\mid B)=0$ in this comparison vector. Taking the adjoint at reflected
time interchanges copies up to conjugation, so the reversed product has $H(LL'\mid B')=0$.

In the true vector purity gives
$I(LL':RR'\mid B)=H(LL'\mid B)+H(LL'\mid B')$.
Bound each term by comparison with the appropriate product using \lref{continuity}. At distance $v$ the modulus is at
most $C(1+\log\dim L)v^{3/4}$. Trace distance is bounded by vector distance. Apply \lref{strip} and Jensen's
inequality. Approximate a singular state by faithful states. The powers converge at the kernel since their real part
is positive, and the entropy bounds allow bounded convergence.
\end{proof}

\begin{prop}[Two successive cuts]\label{twocuts}
Take a density $\chi_{AHSV}$ and let
\[
 x_1=I(A:SV\mid H),\quad x_2=I(AH:V\mid S),\quad n_1=1+\log\dim(AHS).
\]
In its doubled vector define $\Delta_1=I(AA':SV(SV)'\mid H)$ and $\Delta_2=I(AH(AH)':VV'\mid S)$. For each $t$ a
finite measurement of $S'$ gives
\begin{align}
 I(A:VV'\mid Z)&\le Cn_1(\Delta_1^{1/9}+\Delta_2^{1/8}),\label{tworecord}\\
 f_1(A:V)_\chi&\le C n_1^2(x_1^{1/32}+x_2^{1/32}).\label{separable}
\end{align}
The bound on the live state is independent of the dimension of $V$.
\end{prop}
\begin{proof}
In \thref{onecopy} set $M=H(AH)'$, $U=VV'$, $B=S'$. The error uses $\delta=\Delta_2$ and $l\le2n_1$. The remaining
cost is $\EC(A:SV(SV)')$. Discarding $A'$ in the first cut gives $I(A:SV(SV)'\mid H)\le\Delta_1$. Apply
\thref{costbound} on that marginal of the very same vector. Use $y^{1/8}(1+|\log y|)\le Cy^{1/9}$ for $0<y\le1$, and
the dimension bound above one. This gives \eqref{tworecord}.

In each branch discard $V'$ and compare with the product of the two marginals. For densities $\alpha,\eta$, Jensen's
inequality in their spectral bases gives
\[
 D(\alpha\Vert\eta)\ge-2\log\tr\sqrt\alpha\sqrt\eta
 \ge-2\log\Fid(\alpha,\eta)\ge\ddist(\alpha,\eta)^2.
\]
Indeed the weights in the first expectation are $\alpha_i|\langle i|j\rangle|^2$ and the argument of the logarithm is
$\sqrt{\eta_j/\alpha_i}$. The relative entropy to the product is the mutual information. Mix the product comparisons
with weights proportional to the branch probabilities times the squared branch fidelities. Matching classical flags
gives squared fidelity at least their original mean after the flags are dropped, with the zero case automatic. Since
the unconditioned live state is always $\chi_{AV}$, this bounds $f_1$ by \eqref{tworecord}. Average the right side
and apply \lref{double} at both cuts. The resulting exponents $1/24$ and $3/64$ can both be decreased to $1/32$ on
$[0,1]$. Use $f_1\le1$ otherwise.
\end{proof}

\begin{defn}[Three costs of a local measurement]\label{costs}
Set $XY=X^{+10w}$, $Y=XY\setminus X$, $F=(XY)^c$. For a measurement of $(XY)'$ with classical answer $Z_X$ in the
doubled vector, let
\begin{equation}\label{ell}
 \cost=I(X:F\mid Y)+I(X:FF'\mid Z_X)+I(Z_X:FF'\mid XY).
\end{equation}
Unused registers are traced out. The terms concern the live state, the correlations remaining after measurement and
the additional correlations revealed by the answer.
\end{defn}

\begin{figure}[ht]
\centering
\begin{tikzpicture}[x=1cm,y=1cm]
\foreach \y/\lab in {0/primed,1.45/live}{
 \node[left] at (-.16,\y+.45) {\lab};
 \foreach \a/\b/\n in {0/1.9/X,1.9/3.4/{},3.4/5/Y_1,5/6.6/Y_2,6.6/8.2/Y_3,8.2/9.7/{},9.7/11.9/F}{
  \filldraw[draw=ink,fill=ink!5] (\a,\y) rectangle (\b,\y+.9);
  \ifdim\y pt=0pt
    \ifx\n\empty\else\node at ({(\a+\b)/2},\y+.45) {$\n^{\prime}$};\fi
  \else\node at ({(\a+\b)/2},\y+.45) {$\n$};\fi}}
\filldraw[draw=sea,fill=sea!18,thick] (5,0) rectangle (6.6,.9);
\node at (5.8,.45) {$Y_2'$};
\foreach \x/\n in {3.4/1,5/2,6.6/3,8.2/4}{
 \draw[ink,densely dashed] (\x,-.12)--(\x,2.58);
 \node[above] at (\x,2.6) {$J_{\n}$};}
\draw[flow] (5.8,-.05)--(5.8,-.65) node[below]{$Z_X$};
\draw[ink] (0,-.23)--(0,-.4)--(3.4,-.4)--(3.4,-.23);
\node[below] at (1.7,-.43) {first core};
\end{tikzpicture}
\caption{Increasing distance from $X$ to the right. The vertical boundaries under the labels $J_1,\ldots,J_4$ mark the outer edges of the cores. Only the primed second ring is measured. The first exterior begins beyond $Y_1$. The third exterior $U_3$ includes the blank strip $XY\setminus J_4$ and $F=(XY)^c$, together with their primed copies. Measuring $Y'_2$ gives $Z_X$. The unlabelled cells are $J_1\setminus X$ and $XY\setminus J_4$ with their primed copies.}\label{ringfig}
\end{figure}
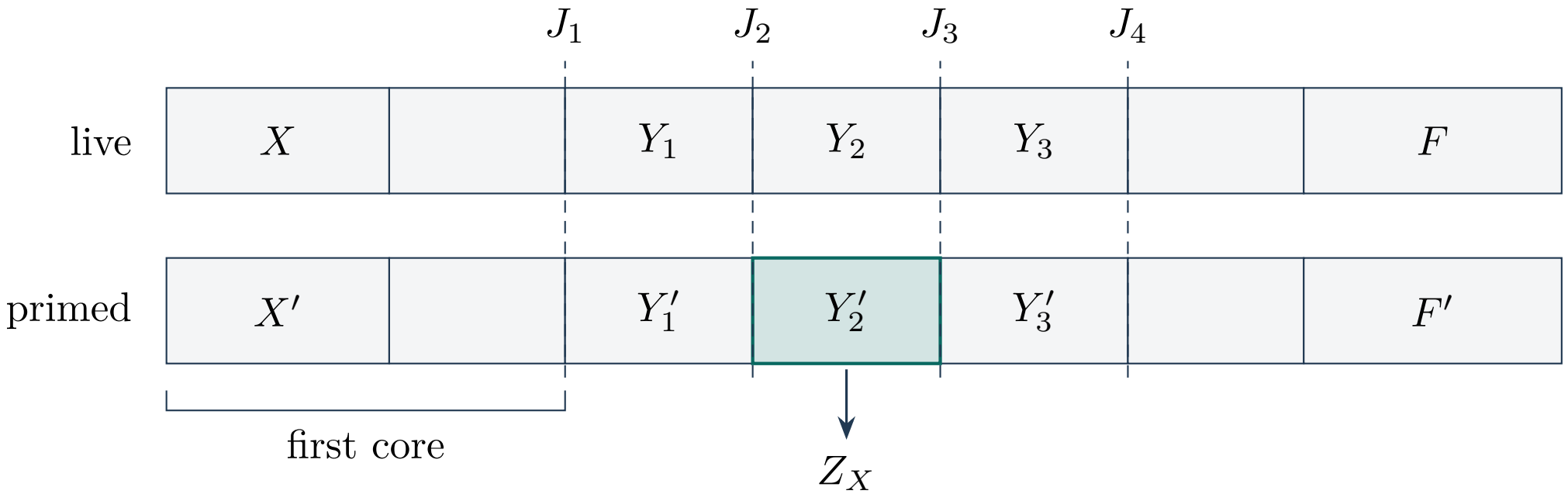

\begin{prop}[A record on the second ring]\label{direct}
For arbitrary states and the cuts of Definition~\textup{\ref{cuts}} with $|XY|\le C h^D$, at each $t$ one finite POVM on
$Y_2'$ satisfies
\begin{equation}\label{directeq}
 \cost\le\delta_2(t)+\delta_3(t)
             +C h^D\big(\delta_1(t)^{1/9}+\delta_2(t)^{1/8}\big).
\end{equation}
\end{prop}
\begin{proof}
Figure~\textup{\ref{ringfig}} shows the regions. Use \eqref{tworecord} with $(A,H,S,V)=(J_1,Y_1,Y_2,J_3^c)$. Its two quantities
are precisely $\delta_1,\delta_2$.
Restrict the first side to $X$ and the last to $FF'$ to bound the second cost. In $\delta_2$ retain $J_2$ and the
live exterior of $J_3$. Move $J_2\setminus X$ and $XY\setminus J_3$ into the conditioning system, giving the first
cost. Each move drops a nonnegative chain term.

For the third cost keep $J_3$ on the left of $\delta_3$ and perform the selected measurement on $Y_2'\subset J_3'$.
On the right retain $FF'$ and $XY\setminus J_4$. Move the latter live layers and $J_3$ to the middle, which is now
$XY$. This proves the three bounds with the same answer. Infima over finite POVMs are measurable in $t$ by taking a
countable dense family for each finite outcome count and then their union.
\end{proof}

We use this direct estimate in both dimension regimes. Appendix~\ref{rank}
gives an alternative that retains the dependence on Schmidt number in
\eqref{test}.

\keeppart\part{Local estimates in the plane}
\section[Comparison with a Gibbs state]{Approximate site identities give a Gibbs comparison}\label{patch}
The proof in this section works in every dimension. We first express the approximation problem as a distance in a
weighted matrix norm. We give the full-boundary estimate by exchanging a patch with a Gibbs copy. We then prove that
any bound on the distance gives a state with an arbitrary exterior potential, and derive the ordinary Markov bound
with that potential. These arguments adapt \cite[Lemmas 9.3, C.4 and D.1--D.5]{private} so that both spatial estimates can enter directly in place of the exchange.

\begin{defn}[Distance to operators outside a patch]\label{avoid}
With $s=1/p$ as above, let
\[
 V=\rho^s e^{sK},\quad \norm{M}_*=\norm{Me^{-sK}}_p,\quad
 \mathcal A_Q=I_Q\otimes\mathcal B(Q^c),\quad
 d(Q)=\inf_{M\in\mathcal A_Q}\norm{V-M}_* .
\]
We say that an operator in $\mathcal A_Q$ avoids $Q$. To vary both
the list and the matrix we write
\[
 \begin{gathered}
 n_K(M)=\|M e^{-sK}\|_p,\qquad
 d_K(Q,M)=\inf_{B\in\mathcal A_Q}n_K(M-B),\\
 j_K(U,M)^2=\sum_{j:\,\mathrm{site}(j)\in U} n_K([A_j,M])^2 .
 \end{gathered}
\]
Thus $d(Q)=d_K(Q,V)$ and $g_s(U)=j_K(U,V)^2$.
All these spaces include the reference. We have $d(Q)\le1$, and the tests in \eqref{tests} are squares of
$\norm{[A_j,V]}_*$. We write $\Gamma_x^H(M)=e^{xH}Me^{-xH}$ and drop the superscript for $H=K$.
\end{defn}

\begin{lem}[Short imaginary times]\label{radius}
For a local term or site operator $O$ and an interaction list with the fixed bounds,
$\norm{\ad_K^j(O)}\le C^j j!\norm O$. For any prescribed $q>0$, if $|x|$ is sufficiently small, the commutator
expansion of $\Gamma_x(O)$ from degree $j$ onward has norm sum at most $C e^{-qj}\norm O$. If $K_0$ differs by local
terms of total norm $v_0$, then
\[
 \norm{e^{xK}e^{-xK_0}},\ \norm{e^{xK_0}e^{-xK}}\le e^{C|x|v_0}
\]
for such $x$. The bounds hold with a fixed number of layers of spins per site.
\end{lem}
\begin{proof}
At step $i$ a nonzero commutator must meet a union of at most $Ci$ sites, giving total incident norm at most $C'i$.
Each commutator costs at most twice the product of the norms. Multiplication and then summation of the exponential
series give the first two bounds, also for a prescribed sequence of lists. The left logarithmic derivative of
$e^{xK}e^{-xK_0}$ is $\Gamma_x^K(K-K_0)$. Each summand has bounded norm relative to its initial norm. Integrate along
the segment, and do the same for the inverse.
\end{proof}

\begin{lem}[Exchange at the full boundary cost]\label{exchange}
Order the sites of any patch $P$. Let $b_P$ be the total strength of terms crossing its boundary plus the largest
total strength of internal terms crossing from a prefix to the rest of $P$, in units of $K$. Then
\begin{equation}\label{sweep}
 d(P)\le C\sqrt{1+|P|}\, e^{Cs b_P}\sqrt{g_s(P)} .
\end{equation}
\end{lem}
\begin{proof}
Put $K_0=K_P+K_{P^c}$, where subscripts keep only terms internal to the indicated set. Append an independent copy
$P'$ in density $\gamma=e^{-K_P}/\tr e^{-K_P}$ with Hamiltonian $K_{P'}$. For the pair of lists use
$\widetilde K=K+K_{P'}$, $D=\rho^s\otimes\gamma^s$ and $E(O)=OD-D\Gamma_s^{\widetilde K}(O)$. Then
$E(O_1O_2)=O_1 E(O_2)+E(O_1)\Gamma_s^{\widetilde K}(O_2)$. The error vanishes on the added copy. At a site the swap
is $\sum_a A_{xa}\otimes A'_{xa}$ with identical matrix bases, by pairing with product matrices in trace. Its error
is bounded in Schatten $p$ by $C\sum_a\norm{[A_{xa},V]}_*$ by \lref{radius}.

Let $U_j$ swap a prefix. The lists $\widetilde K$ and $U_j\widetilde K U_j^\dagger$ differ only on terms crossing the
prefix or patch boundary, with total change at most $4b_P$. Thus $\norm{\Gamma_s^{\widetilde K}(U_j)}\le e^{Cs b_P}$.
Expanding the product error of the complete swap $U$ uses one such prefix per summand and a unitary suffix on the
left. Cauchy--Schwarz bounds $\norm{E(U)}_p$ by the right side of \eqref{sweep}.

For $G=e^{sK}e^{-sK_0}$ and $M=\rho^sG$, commutation of $U$ with $K_0+K_{P'}$ gives
\[
 E(U)(G\otimes I)=[U,M\otimes\gamma^s].
\]
Multiply on the right by $U$ and contract the copy against $\gamma^{1-s}$. The contraction has norm at most one by
Schatten duality since $\norm{\gamma^{1-s}}_{1/(1-s)}=1$. The two terms become $\gamma^s\otimes Z$ for an exterior
matrix $Z$, and $M$. Multiply by $G^{-1}$. Both changes of weight cost at most $e^{Cs b_P}$. Finally
$(\gamma^s\otimes Z)G^{-1}$ is an exterior matrix times $e^{-sK}$ since $\gamma^s e^{sK_P}$ is scalar.
\end{proof}

\subsection{The exterior weight can have arbitrarily small eigenvalues}
Write $E_0=P^c$ including the reference, $J=P^{+w}\setminus P$, $F_0=E_0\setminus J$, $n=1+|P|+|J|$. Neighbourhoods
of the exterior retain all its nonspatial systems. Throughout this comparison $p=2m$ is as in Definition~\textup{\ref{pieces}}.

\begin{lem}[Relative truncation]\label{relative}
Write $K_l,K_{0l}$ for restrictions of $K,K_0$ to terms internal to $P^{+w}$, with $K_0$ as in \lref{exchange}. There
is a matrix
\[
 B=e^{-sK_l}(I_P\otimes Y)e^{-sK_l},\quad Y\ge0,\quad \tr B^m=1,
\]
such that $\norm{\rho-B^m}_1\le C(n+w)^C(e^{-cw}+d(P))$.
\end{lem}
\begin{proof}
Let $M_*\in\mathcal A_P$ attain $d(P)$ in Definition~\textup{\ref{avoid}}. Write $M_*e^{-sK}=(\gamma^s\otimes Z)e^{sK_0}e^{-sK}$ by
absorbing exterior factors into $Z$; its Schatten $p$ distance to $\rho^s$ is $d(P)$. Normalize in Schatten $p$, at most doubling the error. When an error before normalization
is larger than $1/2$ the trace bound two suffices with any normalized comparison. For $V_0=K-K_0=K_l-K_{0l}$ set
\[
 R(x)=e^{xK}e^{-xK_0}e^{xK_{0l}}e^{-xK_l},\qquad
 R'R^{-1}=\Gamma_x^K\left(V_0-\Gamma_{-x}^{K_0}\Gamma_x^{K_{0l}}V_0\right).
\]
For each crossing term the coefficients through degree $\lfloor w/(3r)\rfloor$ vanish. A nested commutator of that
length cannot reach any omitted term, and replacing $K_{0l}$ by $K_0$ gives zero. The expansion at total degree $j$
costs at most $(Cx)^j$ times the starting norm by \lref{radius} and the multinomial formula. Integration gives
$\norm{R(s)-I}\le Cn e^{-cw}$ when the latter is small. Right multiplication by $R(s)$ therefore truncates the last
two factors at this cost on the normalized approximant, regardless of boundary strength. Normalize once more to get
$W_l$. Then $B=W_l^\dagger W_l$ has the stated form. Telescope the $p$ factors of $(W_l^\dagger W_l)^m$ against
$\rho^s$ using Schatten H\"older.
\end{proof}

In the next three lemmas abbreviate $K_l$ by $K$ inside the proofs. We include the details of the logarithm
comparison from \cite[Appendix D]{private}.

\begin{lem}[Regularization on the exterior]\label{regpatch}
For the sandwich of Lemma~\textup{\ref{relative}}, up to trace error $Ce^{-cw}$ in $B^m$ one can restrict $F_0$ to a support
and take $B$ faithful there with
${\norm{H-H_f}\le C(n+w)}$, where $H=-\log B$ and $H_f$ acts only on $F_0$.
\end{lem}
\begin{proof}
Let $d_J=\dim\cH_J$, $Y_f=\tr_JY$. Pinching into $d_J$ blocks gives $Y\le d_J I_J\otimes Y_f$ (apply Cauchy--Schwarz
to the sum of block vectors after $\sqrt Y$). Restrict to the support of $Y_f$ and add $\xi I_J\otimes Y_f$ to $Y$,
with $\xi=e^{-C_1(n+w)}$. By duality $\norm{I_J\otimes Y_f}_m\le d_J\norm Y_m$, and
$\norm{I_P\otimes Y}_m\le e^{2s\norm K}$. Thus the change in $B$ in Schatten $m$ costs at most
$\xi d_J e^{4s\norm K}$. Normalize in that norm and telescope, costing at most $2m$ times this error. Take $C_1$
large since $\norm K\le Cn$. The new $Y$ lies between $\xi$ and $d_J+\xi$ times the same rescaled $I_J\otimes Y_f$.
Congruence by $e^{-sK}$ costs factors $e^{\pm2s\norm K}$ because $K$ misses $F_0$. Operator monotonicity of log gives
the assertion with $H_f$ the negative logarithm of the rescaled exterior weight.
\end{proof}

\begin{lem}[Agreement of local evolutions]\label{evolpatch}
On the regularized support of Lemma~\textup{\ref{regpatch}}, for a site unitary $A$ at depth greater than $3w$ in $P$ and $|t|\le1$,
\[
 \norm{B^{\ii t}e^{2\ii stK} A e^{-2\ii stK} B^{-\ii t}-A}
 \le C(n+w)^C e^{-cw}.
\]
\end{lem}
\begin{proof}
Let $K_b$ be internal to the radius-$w$ ball at the site and $K_d$ the result of deleting just the boundary terms of
this ball. Write $G=e^{-sK}$. On the strip of width $1/2$ set
\[
 L(z)=B^zG^{-1} e^{(2z-1)sK_b} A e^{-(2z-1)sK_b}G B^{-z}.
\]
On the far edge this is unitary since $B^{1/2}G^{-1}$ is a unitary times $\sqrt Y$ by polar decomposition, and
$\sqrt Y$ commutes with the ball. On the near edge the expression between the $B$ powers is $R A_b(t)R^{-1}$ with
$R=e^{sK}e^{-sK_d}$ and $A_b(t)=e^{2\ii stK_b}Ae^{-2\ii stK_b}$. The detached exterior cancels. Lemma~\textup{\ref{radius}}
bounds both norms of $R^{\pm1}$ by a constant since $sw^D$ is bounded.

For $|t|\le w$ truncate the series for $A_b(t)$, the corresponding full evolution and each term of the generator
$\Gamma_x^K(K-K_d)$, $0\le x\le s$, at degree $\lfloor w/(5r)\rfloor$. The tails are $Ce^{-cw}$ per term by
\lref{radius}, since $2sw$ is within half the convergence radius. The first two truncations agree and commute with
the third by separation of supports. Integrating the commutator of $e^{xK}e^{-xK_d}$ with $A_b(t)$ therefore costs
$Ce^{-cw}$, absorbing powers of $w$ into the exponent. Consequently, for both $A$ and $A^\dagger$,
\[
 \norm{R A_b(t)R^{-1}-e^{2\ii stK}Ae^{-2\ii stK}}\le Ce^{-cw}.
\]

The log norms of $L$ and $L^{-1}$ on either edge are thus bounded above by a constant everywhere and by $Ce^{-cw}$
for $|\Im z|\le w$. In $|\Im z|\le2$ throughout the strip they are at most $\epsilon=Ce^{-c'w}$. Indeed
$\Re(C'e^{-c'w}\cos(z-1/4))$ majorizes the edge bounds for $0<c'<\min(c,1)$ and large $C'$. Apply the maximum
principle to scalar pairings divided by the exponential of this analytic majorant on expanding rectangles. At fixed
size the strip norms are finite.

On a circle of radius $a$ inside the smaller rectangle, the mean of $\norm{L(z)v}^2$ for unit $v$ is at least the
squared centre value plus $a^2\norm{L'v}^2$ there, by Taylor expansion. The centre value squared is at least
$e^{-2\epsilon}$ by the inverse bound, so $\norm{L'}\le C\sqrt\epsilon/a$. Join $d$ to $d+\ii t$ via real part $1/4$
for $0<d<1/8$. Radii half the distance to the nearer edge give total variation at most $C\sqrt\epsilon(1+\log(1/d))$.

For the two remaining segments, differentiation on the near edge costs at most $C(n+w)^C$. Indeed the commutator with
$H$ there can use $H-H_f$ since $H_f$ misses $R A_b(t)R^{-1}$, and differentiating $A_b(t)$ costs at most
$4s\norm{K_b}$. The strip norm is bounded by an absolute constant by three lines. For $L(z)-L(\ii t)$ the near-edge
Poisson density at $d+\ii t$ is
\[
 \sin(2\pi d)/(\cosh(2\pi(y-t))-\cos(2\pi d)).
\]
It is at most $Cd/(d^2+(y-t)^2)$ for $|y-t|\le1$ and has tail mass $O(d)$. The opposite edge has mass $2d$.
Integrating the near-edge Lipschitz bound on that unit interval and the constant elsewhere costs
$C(n+w)^C d(1+\log(1/d))$. Use $d=e^{-w}$ at both ends and the truncated comparison above at $0$ and $t$.
\end{proof}

\begin{lem}[A Gibbs state with an exterior term]\label{polarpatch}
For the original normalized sandwich of \lref{relative}, some Hermitian $V$ supported in $E_0^{+5w}$ satisfies
\[
 \left\| B^m-\frac{\exp(-K_l-V)}{\tr\exp(-K_l-V)}\right\|_1
 \le C(n+w)^C e^{-cw}.
\]
\end{lem}
\begin{proof}
Use \lref{regpatch}. Set $H_0=2sK$, $U(t)=e^{-\ii tH}e^{\ii tH_0}$. Average over site unitaries on all sites deeper
than $3w$ by the conditional expectation $\mathcal E$ that traces them out and restores normalized identities.
Lemma~\textup{\ref{evolpatch}} and telescoping give $\norm{U(t)-\mathcal E U(t)}\le\delta=C(n+w)^C e^{-cw}$ for $|t|\le1$. If
$\delta$ is larger than a small constant use the trace bound two. Otherwise the polar unitary $V_t$ of
$\mathcal E U(t)$ is within $2\delta$ of $U(t)$ and supported in $E_0^{+3w}$.

The derivative of $e^{\ii tH_f}V_t$ costs at most a polynomial. Before polar normalization this follows from
$\norm{H-H_f}+\norm{H_0}$ and the bimodule property of $\mathcal E$ over the exterior. For singular values in
$[1/2,2]$ the polar operation has bounded derivative by differentiating
\[
 (A^\dagger A)^{-1/2}=\pi^{-1}\int_0^\infty v^{-1/2}(A^\dagger A+v I)^{-1}\,\dd v .
\]
Thus $D_t=\ii V_t'V_t^\dagger-H_f+V_tH_0V_t^\dagger-H_0$ is Hermitian, polynomially bounded and supported in
$E_0^{+4w}$, since all disjoint terms cancel. For $W_t=U(t)V_t^\dagger$ differentiation gives
\[
 \ii W_t'=H W_t-W_t(H_0+H_f+D_t).
\]

Average $W_t,D_t$ with a smooth probability density compactly supported in $(-1,1)$ to get $W,D$. With
$H_1=H_0+H_f+D$, integration by parts gives
$\norm{HW-WH_1}\le C(n+w)^C\delta$.
Indeed the derivative integral uses $W_t-I$ and the covariance term uses $(W_t-W)D_t$. The polar unitary $O$ of $W$
satisfies the same estimate up to a constant and $\norm{O-I}\le C\delta$. To see this put $A=HW-WH_1$. Then
$[H_1,W^\dagger W]=W^\dagger A-A^\dagger W$, and the resolvent integral bounds the commutator with the inverse square
root. No exterior log norm occurs.

The generators $mO^\dagger H O$ and $mH_1$ now differ by a polynomial times $\delta$. For normalized Gibbs densities
a generator change $B_1$ costs at most $2\norm{B_1}$ in trace norm. Along a straight segment with instantaneous
density $\omega$ the derivative is $-\int_0^1\omega^v B_1\omega^{1-v}\dd v+\omega\tr(\omega B_1)$, so this follows by
H\"older. Undoing $O$ costs at most $2\norm{O-I}$. Since $mH_0=K_l$, take $V=m(H_f+D)$ on the restricted support. On
its complement in $F_0$ use a sufficiently large scalar energy to give trace error at most $e^{-w}$. The local
generator misses $F_0$, so this extension preserves the support assertion.
\end{proof}

\begin{prop}[Comparison from the weighted distance]\label{gibbs}
For any patch as above there exists a faithful $\gamma\propto e^{-K-V_{\rm out}}$, with $V_{\rm out}$ supported in
$E_0^{+5w}$, satisfying
\begin{equation}\label{cmp}
 \norm{\rho-\gamma}_1\le C(n+w)^C\big(e^{-cw}+d(P)\big).
\end{equation}
When $P$ is the entire lattice, $\gamma$ can be taken to be a product of the lattice Gibbs state and a reference
state with error at most $2p\,d(P)$, for any sufficiently small reciprocal even power.
\end{prop}
\begin{proof}
Combine Lemmas~\textup{\ref{relative}} and \ref{polarpatch}. Set $V_{\rm out}=V+K_l-K$, so that $K+V_{\rm out}=K_l+V$.
All omitted terms lie outside $P$ for $w>r$. With no physical exterior the normalized approximant already factors, so telescoping its
alternating adjoints gives the product assertion. In this last assertion the reference density may be singular.
\end{proof}

\subsection{The ordinary information across a separating region}
We give the ordered estimate of Kim \cite[Proposition 1]{kim} in the special case needed here, then the distance sum
of \cite[Lemma C.4]{private}. Compare also the treatment of arbitrary terminal interactions in \cite[Theorem A.13]{goel}.

\begin{lem}[Ordered evolution]\label{ordered}
Let $\gamma\propto e^{-K}$ on $FYX$, where $K=K_L+K_R$ with terms on $FY$ and $YX$ respectively. Define
\[
 \norm{U}_{\Ord}=\inf_{U=\sum_i L_i R_i}\sum_i\norm{L_i}\norm{R_i},
 \qquad L_i\in\mathcal B(FY),\quad R_i\in\mathcal B(YX).
\]
Then
\[
 I(F:X\mid Y)_\gamma\le
 \int_{\mathbb R}\frac{\pi\log\norm{e^{-\ii tK}}_{\Ord}}{\sinh^2(\pi t)}\,\dd t .
\]
\end{lem}
\begin{proof}
Write $\lambda=\gamma_{FY},\mu=\gamma_{YX},\theta=\gamma_Y$ and consider
$f(z)=\tr\theta^{z-1}\lambda^{1-z}\gamma^z\mu^{1-z}$
on the strip in \lref{strip}. It is bounded at fixed dimension. Tracing out both ends gives $f(0)=1$. Differentiating
gives $f'(0)=I(F:X\mid Y)$, since the term from $\log\gamma$ splits over $FY$ and $YX$, and each term reduces to its
marginal trace by cycling the end trace. On the far edge use Hilbert--Schmidt Cauchy--Schwarz between $\gamma^z$ and
$\mu^{1-z}\theta^{z-1}\lambda^{1-z}$, both of norm one as in \lref{strip}.

At $z=\ii t$, expand $\gamma^z$ in ordered products $LR$. Put
\[
 P=\theta^{-1/2}\tr_F(\lambda^{1-\ii t}L)\quad\text{and}\quad Q=\tr_X(R\mu^{1-\ii t})\theta^{-1/2}.
\]
The trace for this term is $\tr\theta^{\ii t} P Q$. We have $\norm P_2\le\norm L$ by testing against a
Hilbert--Schmidt unit $D$ and factoring
$D^\dagger\theta^{-1/2}\lambda^{1/2}\cdot\lambda^{1/2-\ii t}L$.
The first factor has Hilbert--Schmidt norm one after tracing $F$ and the second has Hilbert--Schmidt norm at most
$\norm L$. The adjoint argument gives $\norm Q_2\le\norm R$. Thus $|f(\ii t)|\le\norm{e^{-\ii tK}}_{\Ord}$.

Apply the strip Poisson majorant to $\log|f|$ and divide by the positive real argument tending to zero. The near-edge
density divided by that argument tends to $\pi/\sinh^2(\pi t)$ and is bounded by it. The log norm is nonnegative,
bounded at fixed dimension and $O(t^2)$ at zero because the ordered unitary $e^{-\ii t K_L}e^{-\ii t K_R}$ agrees to
first order and finite-dimensional norms are equivalent. Dominated convergence proves the claim.
\end{proof}

\begin{lem}[Distance sum with an unrestricted exterior]\label{weightedkim}
Let $X$ and $F$ be disjoint, with $F$ allowed to contain arbitrary reference systems, and let $Y$ be the complement of
$XF$. Suppose the local list satisfies Assumption~\textup{\ref{local}}, with any extra Hermitian term supported on $F$. For
$\dist(X,F)>r$ the resulting Gibbs density on $XYF$ satisfies
\begin{equation}\label{distancebound}
 I(X:F\mid Y)_\gamma\le C\sum_{x\in X}e^{-c\,\dist(x,F)}.
\end{equation}
The constant is independent of the norm of the extra term and the dimension of $F$.
\end{lem}
\begin{proof}
Use \lref{ordered}. We detail the locality argument of \cite[Lemma 1]{kim} with the distance counting of \cite[Lemma
C.4]{private}.

For $t\ge0$ let $G(t)$ be the supremum of the ordered norm of evolutions $U(t)$ over piecewise continuous generators
of the same bounds, with an unrestricted term on $F$. Matrix units on $X$ bound $G$ by $(\dim X)^2$. Write $U_J$ for
the evolution with terms contained in $J$ and put
\[
 D_O(t)=OU(t)-U(t)U_{YX}(t)^\dagger O U_{YX}(t),\qquad O\in\mathcal B(YX).
\]
Let $K_R$ collect the terms meeting $X$, so that
\[
 K_R=K-K_{FY}=K_{YX}-K_Y.
\]
Differentiating
$U_{FY}^\dagger U(U_Y^\dagger U_{YX})^\dagger$ gives
$-\ii U_{FY}^\dagger D_{K_R}(U_Y^\dagger U_{YX})^\dagger$, with all factors evaluated at the same time. Left $FY$ and
right $YX$ unitaries preserve the ordered norm, by absorption into the factors and the inverse operation. Thus
\[
 \norm{U(t)}_{\rm ord}\le1+\int_0^t\norm{D_{K_R(v)}(v)}_{\rm ord}\,\dd v.
\]
For fixed $O$ differentiate $U(t,v)D_O(v)$ instead. Its integral gives $D_O(t)$ with integrand
\[
 -\ii U(t,v)\big(D_{[O,K_{YX}(v)]}(v)+[O,K(v)-K_{YX}(v)]U(v)\big).
\]
The unrestricted term is absent from both commutators. Expand each bounded local operator in products of site
unitaries, using shift and clock matrices. The coefficient sum is at most a constant times its norm. The identity
$D_{AB}=A D_B+D_A U_{YX}^\dagger B U_{YX}$
reduces subsequent steps to single sites. Each step costs a bounded coefficient sum by incidence, moves at most $r$,
and can terminate only at a term meeting $F$.

Each chronological product costs just $G(t)$. Its right factors are $YX$ unitaries. Move intervening site products to
the far left by conjugating the later generators. They stay in the same class, and the intervals together have length
$t$. The $X$ part of a left site product commutes through every first factor of an ordered decomposition. The
unexpanded remainder after $j$ steps costs at most $2G(t)(Ct)^j/j!$ per unit initial norm by expanding the final
difference. For a starting term incident to $x\in X$, termination requires $jr\ge\dist(x,F)-r$ and $j\ge1$. Fix
$\mu=1/r$; the velocity $v=v(\mu)$ below then depends only on the local data, not on the width coefficient. Weighting
the series by $e^{\mu(jr+r-\dist(x,F))}$ therefore bounds the term by $CG(t)t\exp(vt-\mu\dist(x,F))$ times its norm.
Summing by incidence and applying Gronwall to the integral inequality gives
\[
 \log G(t)\le Ct^2\sum_{x\in X} e^{vt-\mu\dist(x,F)} .
\]
This handles $|t|\le1$, including the singularity. For $|t|\ge1$ put the sites $X_0$ within $M|t|+2r$ of $F$ in the
middle instead. Expand the first factor on $X_0$ in matrix units and move the units to the second factor. Each block
has norm at most the original norm. This adds at most $2|X_0|\log d_0$ to the log bound (times the occupancy bound
for grouped sites). With $M>2v/\mu$ every remaining site retains half its spatial exponent. Each moved site is
charged only for $|t|\ge(\dist(x,F)-2r)/M$ against an exponentially decreasing kernel. Integrating and using both
signs proves the result.
\end{proof}

\section[Planar factorization]{Planar boundaries admit a local factorization}\label{locality}
The exchange estimate pays for every term crossing a patch boundary. For a long narrow rectangle this includes both
long edges. We will replace that step by maps on separated subrectangles. This section develops the support bounds,
the factorization and a comparison of weighted norms. Section~\textup{\ref{recovery}} constructs the maps. The argument
follows the cut and recovery methods of \cite[Sections 6--8 and Appendix A]{plane}. Nishikawa and Kuwahara
\cite[Theorems 1--2 and Lemma 8]{nkplane} also exploit one-dimensional control of a cut for planar Gibbs updates and
conditional independence. Here we need an error relative to the weight at a small imaginary time, and constants
independent of the total lattice size.

\begin{defn}[Ball expansions]\label{balls}
An expansion at a site $x$ with rate $q>0$ writes $O=\sum_{j\ge0}O_j$ with $O_j$ supported on the ball of radius
$j+r$ about $x$ and $\sum_j e^{qj}\norm{O_j}\le C_q$. We allow several summands at an index, counting all their
norms. The centre is called a root. Fixed changes to the additive radius only affect constants. Bounds for
time-dependent generators are uniform in their path parameter.
\end{defn}

\begin{lem}[Real-time localization]\label{real}
For local lists $H$ of the fixed bounds, $O$ supported in a ball of radius $j+r$ and $\alpha_t^H=\Adv_{e^{\ii tH}}$,
the evolution has a decomposition on balls enlarged by $l\ge0$ whose terms have norms bounded by
\[
 C_q(1+j)^C e^{v_q |t|-q l}\norm O .
\]
Every fixed finite $q$ is allowed. Filtering by a scalar kernel with all exponential moments of its absolute value
sends a sufficiently high rate to any prescribed finite rate. If two lists coincide within distance $d$ of a common
local input, the filtered outputs differ by an expansion of weighted norm at most $C_q e^{-q d}\norm O$ at rate $q$.
\end{lem}
\begin{proof}
For an operator $B$ of norm one at a site $y$ let $C_B(Z,t)$ be the supremum of $\norm{[\alpha_t^H(A),B]}$ for
contractions on $Z$. Differentiate the commutator using just the terms meeting $Z$. The Jacobi identity gives a
commutator with the transported sum of these terms, removed by a unitary evolution, and a source bounded by
$2\sum_{a:a\cap Z\ne\varnothing}\norm{H_a} C_B(a,t)$.
Iteration of the integrated inequality gives chains of overlapping terms, with $|t|^k/k!$ at depth $k$. The first sum
costs $C|Z|$, each next one costs $C$ by incidence, and a contributing chain satisfies $kr\ge\dist(Z,y)$. The
remainder vanishes by the factorial bound. Weight by $\exp(q'(kr-\dist(Z,y)))$ to get
$C|Z|e^{v_{q'}|t|-q'\dist(Z,y)}$, including depth zero. Average over single-site unitaries off the enlarged ball and
telescope. Summing over distance shells and taking differences of successive normalized partial traces gives the
claimed expansion with $q'>q$.

To compare lists use Duhamel's formula. Each term of their difference is commuted with an evolved observable. The
same chain proof for a fixed-size final support bounds the sum over distant terms by $C_q e^{v_q|t|-qd}$ for local
input, after increasing rates. Integrate against the kernel. To promote any such norm comparison to a weighted
expansion, take differences of successive conditional expectations onto balls. The norm of each difference is bounded
both by twice the total error and by the two high-rate tails. Their geometric mean is summable at the requested rate
when the starting rates are large enough. For a ball expansion as input split at radius $d/2$, using the same proof
for small balls and the high-rate tail for the others. The corresponding statements for $\Gamma_s^H$ on fixed local
inputs follow from \lref{radius}, since the first $d/(2r)$ commutators agree for sufficiently large $d$.
\end{proof}

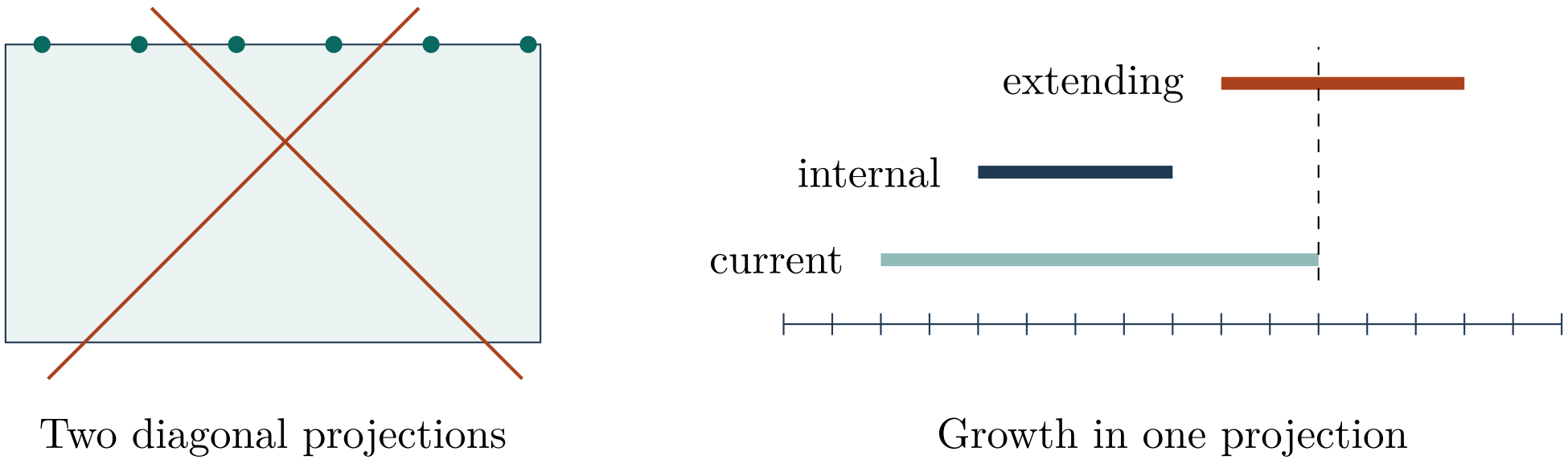
\begin{figure}[ht]
\centering
\begin{tikzpicture}
\begin{scope}
\fill[sea!8] (0,0) rectangle (4.4,2.45);
\draw[ink] (0,0) rectangle (4.4,2.45);
\foreach \x in {.3,1.1,1.9,2.7,3.5,4.3}\fill[sea] (\x,2.45) circle (2pt);
\draw[rust,thick] (1.2,2.75)--(4.25,-.3);
\draw[rust,thick] (.35,-.3)--(3.4,2.75);
\node[below] at (2.2,-.49) {Two diagonal projections};
\end{scope}
\begin{scope}[shift={(6.4,.15)}]
\draw[ink] (0,0)--(6.4,0);
\foreach \x in {0,.4,...,6.4} \draw[ink] (\x,-.09)--(\x,.09);
\draw[sea!45,line width=3pt] (.8,.53)--(4.4,.53);
\draw[ink,line width=3pt] (1.6,1.25)--(3.2,1.25);
\draw[rust,line width=3pt] (3.6,1.98)--(5.6,1.98);
\draw[dashed] (4.4,.36)--(4.4,2.28);
\node[left] at (.63,.53) {current};
\node[left] at (1.43,1.25) {internal};
\node[left] at (3.43,1.98) {extending};
\node[below] at (3.2,-.64) {Growth in one projection};
\end{scope}
\end{tikzpicture}
\caption{Left, the dots are roots on one axial segment of a boundary, and the two lines are level sets of the diagonal coordinates $x_1+x_2$ and $x_1-x_2$, which bound the bins of the two projections. Each axial segment has bounded multiplicity in a diagonal bin. Right, in either projection an interval extending the current support (bottom bar) must cover an endpoint, marked by the dashed line.}\label{projfig}
\end{figure}

\begin{lem}[Conjugation along segments]\label{segments}
In the plane suppose the generator of a matrix evolution of duration at most one has roots within fixed distance of a
bounded number of axial segments, with bounded root multiplicity. Assume uniform ball expansions of sufficiently high
finite rate. For each prescribed output rate $q$, conjugation sends an operator $T$ on a radius-$j$ ball to a sum on
balls of radii $C_2(j+1)+l$ with
\begin{equation}\label{projected}
 \sum_{l\ge0} e^{q l}\norm{T_l}\le C_q e^{C_3(j+1)}\norm T .
\end{equation}
Here $C_2$ is geometric and $C_3$ depends only on low-rate bounds. The estimate includes partial, inverse,
right-ordered and adjoint evolutions.
\end{lem}
\begin{proof}
Project onto each of the two coordinates $x_1+x_2$ and $x_1-x_2$ (Figure~\textup{\ref{projfig}}). For one projection cover each summand by its
projected interval of bins, of length at most a constant times its ball radius plus one. At each bin the sum of twice
the norms of terms covering it, weighted by $e^{a\cdot\mathrm{length}}$, is bounded by $B_a$ for every required
finite $a$. Indeed at radius $i+r$ at most $C(1+i)$ roots per segment can contribute. This also holds in cyclic bins.
Choose the unweighted bound $B_0$ first.

Expand conjugation in time-ordered nested commutators. Use the same list of nonzero terms for both projections. In
one projection start with the initial interval of length $l_0=O(j+1)$ and enlarge by the intervals of the successive
factors. Each meets the current interval. Call a step extending if the interval grows. For $k$ extending steps of
lengths $m_1,\ldots,m_k$, put $m'=\sum_i m_i$. Internal steps always cost at most $B_0(l_0+m')$ each. For $n$
internal steps their interlacings with the extending steps have integrated volume at most
$\binom{n+k}{k}/(n+k)!=1/(n!k!)$. These bounds hold for time-dependent coefficients by summing internal choices at
each time. Internal steps leave the interval unchanged, so the list of possible extensions depends only on earlier
extensions. Summing in $n$ gives $e^{B_0(l_0+m')}/k!$. Each extending interval contains an endpoint. Its weighted sum
is bounded by $2B_{a+B_0}$, absorbing both $e^{B_0m'}$ and the weight $e^{a m'}$. Summing over $k$ therefore costs at
most $e^{B_0 l_0+2B_{a+B_0}}$.

On a torus retain a connected arc until the circle fills. If $j+1$ or either total growth length exceeds a fixed
small fraction of $L$, a radius bounded by a constant times their sum covers the entire torus. Otherwise lift the
initial ball and successively lift each intersecting ball along an already touched site. Their two projections remain
in the short lifted arcs through the initial centre. Indeed each lifted interval meets the old one and both fit in
the uniquely continued arc of length less than half the period. This rules out a second inverse image of the same
pair of cyclic bins. In either case the physical radius is bounded by $C_2(j+1)$ plus a constant times the sum of the
two extension lengths. Cauchy--Schwarz on the common list with doubled weights proves \eqref{projected}. Reversing
the time order, changing signs or taking adjoints gives the other cases.
\end{proof}

\Needspace{9\baselineskip}
\subsection{A relative error at both interfaces}
\begin{defn}[The separating band]\label{band}
Let $J$ be a rectangle or a bounded union of rectangles with sides $O(h)$ in the plane. Rectangles may cross periodic
seams or end at a physical boundary. With $b_0=\lfloor w/4\rfloor$, set
\[
 Y=J^{+b_0},\qquad Z=J^{+2b_0}\setminus Y,\qquad E=(YZ)^c .
\]
Here $Z$ denotes the band, locally in Sections~\textup{\ref{locality}} and \ref{recovery}. Delete the interactions crossing
its two interfaces to obtain $K_0=K_E+K_Z+K_Y$. Restore $V_0=K-K_0$ on $K_\lambda=K_0+\lambda V_0$,
$0\le\lambda\le1$. We call $E$ the entrance and $Y$ the exit. Missing interfaces contribute zero.
\end{defn}

Each distance sublevel set is a union of the same bounded number of enlarged rectangles. Its boundary lies along a
bounded number of axial segments of total length $O(h)$, even after splitting at periodic seams. The distance
function is 1-Lipschitz, so distinct level cuts separated by a fixed fraction of $b_0$ are physically separated up to
the interaction range.

\begin{lem}[Thermal factorization]\label{factor}
Let $k(t)$ be proportional to $\exp(-\cosh t)$ with integral one and let $f(x)=\int k(t)e^{\ii tx}\dd t$. With
continuous values at zero put
\[
 A(x)=(f(x)-1)/x,\qquad B(x)=(1-e^{x/2}f(x))/x.
\]
Starting at the identity, evolve
\[
 U'=A(\ad_{K_\lambda})(V_0)U,\qquad
 F'=F B(\ad_{K_\lambda})(V_0).
\]
Then $U$ is unitary and $e^{-K/2}=U e^{-K_0/2}F$ at the endpoint. Both multipliers have integral kernels with all
absolute exponential moments.
\end{lem}
\begin{proof}
In an eigenbasis at fixed $\lambda$, with energy difference $x$, the derivative of the exponential has multiplier
$(e^{-x/2}-1)/x$ against $V_0 e^{-K_\lambda/2}$ by the integral derivative formula. This equals $A(x)+e^{-x/2}B(x)$.
Uniqueness of the linear differential equation gives the factorization. The real odd multiplier $A$ gives a
skew-adjoint generator. Translating $k(t)$ to $k(t+\ii/2)$ multiplies its Fourier integral by $e^{x/2}$ by contour
displacement. Both kernels have mass one and decay doubly exponentially in the closed strip. Use
$(e^{\ii tx}-1)/x=\ii\int_0^t e^{\ii ux}\dd u$ and swap the integrals.
\end{proof}

\begin{lem}[Localization in the two required norms]\label{localized}
Isolate the tubes of levels within $\lfloor b_0/100\rfloor$ of the two interfaces by deleting terms that cross their
boundaries. Use the resulting $K_\lambda^d$ inside the two multipliers of \lref{factor}, with $V_0$ unchanged, to
obtain $\widehat U,\widehat F$. They split into independent entrance and exit factors and satisfy
\begin{equation}\label{relerror}
 \norm{F^{-1}\widehat F-I}+
 \norm{e^{sK}\widehat U U^\dagger e^{-sK}-I}\le Ch e^{-c b_0}
\end{equation}
for sufficiently large $C_0,c_0$.
\end{lem}
\begin{proof}
The two tubes evolve independently since no term crosses their boundaries. Every new deletion is at distance at least
$c b_0$ from every original crossing root, for large $w$. By \lref{real} the difference of the two $B$ generators at
each root has weighted expansion norm $C_q e^{-q b_0}$ at any prescribed finite rate (start at a larger rate). For
left evolutions $P'=HP$, $Q'=H'Q$, the left generator of $P^{-1}Q$ is $P^{-1}(H'-H)P$. Reverse the time order of the
right evolutions to view their endpoints as left products. Conjugation by partial products satisfies \lref{segments}.
Summing \eqref{projected} against the high-rate differences and then over $O(h)$ roots costs $Ch e^{-c b_0}$.
Integration bounds the first error by the exponential of this quantity minus one, which has the asserted size for
large $c_0$.

For the second product first conjugate both generators by $e^{sK}$. For $H=K_\lambda$ or $K_\lambda^d$ a crossing
term $v$ gives
\begin{equation}\label{echoeq}
 \Adv_{R_H(s)}\!\left(A(\ad_H)(\Gamma_s^H(v))\right),
 \qquad R_H(x)=e^{xK}e^{-xH}.
\end{equation}
This follows by commuting the two functions of $\ad_H$. The two expressions inside parentheses have expansions of
every required rate with exponentially small weighted difference by Lemmas~\textup{\ref{radius}} and \ref{real}. The
generators $R_H'R_H^{-1}=\Gamma_x^K(K-H)$ on $0\le x\le s$ have roots along the original cuts and the tube
boundaries, with the required rates by \lref{radius}. Thus \lref{segments} bounds the conjugated expansions, with
rates chosen successively from the desired output back to the input.

For clarity, the difference of these last two generators has roots only on the distant tube boundaries. In the
Duhamel difference of their conjugation maps, first apply the partial evolution to the input in \eqref{echoeq}.
Commute each resulting ball of radius $i+r$ with a difference term of radius $j+r$. A nonzero term requires
$i+j+2r\ge c b_0$. There are at most $C(1+i+j)^2$ possible other roots and the output radius around the original root
is at most $2(i+j)+C$. The remaining partial conjugation costs at most $Ce^{C(i+j)}$ in norm by \lref{segments}.
Summation at sufficiently high starting rates gives $C_q e^{-q b_0}$ in norm at each requested rate. The conditional
expectation argument of \lref{real} gives the corresponding weighted difference. The low-rate bounds are fixed before
the higher rates in \eqref{projected}, so a finite list of choices and a sufficiently small upper bound on $s$ suffice.

Finally view the conjugated endpoints as right products by reversing time. For $P'=PH$, $Q'=QH'$ the right generator
of $QP^{-1}$ is $P(H'-H)P^{-1}$. Apply \lref{segments} once more to the differences just bounded and integrate as for
$F$. This proves the second estimate with the indicated order of multiplication.
\end{proof}

\begin{lem}[Comparison of the weights]\label{weights}
Put $G_I=e^{-K_I/2}$ for $I=E,Z,Y$. Write $l,r$ for entrance and exit factors and set
\[
 \Omega_l=G_E\widehat F_l\widehat F_l^\dagger G_E,\qquad
 \Omega_r=G_Y\widehat F_r\widehat F_r^\dagger G_Y,\qquad
 r_1=G_Z\Omega_l\Omega_r G_Z,\quad
 \widetilde\sigma=\widehat U r_1\widehat U^\dagger.
\]
For all $M$, $\norm{M\widetilde\sigma^s}_p$ and $\norm M_*$ are within a factor $1+Ch e^{-c b_0}$ in both directions.
\end{lem}
\begin{proof}
The two weights $\Omega_l,\Omega_r$ have disjoint supports. Multiplying the localized factorization by its adjoint
gives $\widetilde\sigma$. Writing $\widehat F=F(I+D)$ with $\norm D\le Ch e^{-cb_0}$ compares this density in
positive order with $W e^{-K}W^\dagger$, $W=\widehat U U^\dagger$, between factors $(1\pm\norm D)^2$. Raise to the
power $2s\le1$ by operator monotonicity, apply congruence by $M$ and take the Schatten $p/2$ norm. After square roots
it remains to compare $\norm{MW e^{-sK}}_p$ with $\norm M_*$. Right multiplication by $e^{sK}W e^{-sK}$ and its
inverse costs at most $1+Ch e^{-cb_0}$ by \eqref{relerror}.
\end{proof}

\section[Removing a rectangle]{A linear map removes a rectangle and fixes its exterior}\label{recovery}
\begin{figure}[ht]
\centering
\begin{tikzpicture}[x=.95cm]
\fill[ink!6] (0,0) rectangle (14,1.45);
\fill[sea!12] (3,0) rectangle (11,1.45);
\foreach \x in {3,11}{\fill[rust!24] (\x-.34,0) rectangle (\x+.34,1.45);
 \draw[rust,thick] (\x,0)--(\x,1.45);}
\foreach \x/\l in {5.67/a,8.33/d}{\draw[ink,dashed,thick] (\x,-.15)--(\x,1.65);
 \node[above] at (\x,1.7) {cut $\l$};}
\node at (1.25,.73) {$E$};\node at (7,.73) {$Z$};\node at (12.75,.73) {$Y$};
\node[below] at (3,-.14) {entrance collar};
\node[below] at (11,-.14) {exit collar};
\draw[ink] (0,0) rectangle (14,1.45);
\draw[flow] (13.5,2.35)--(10.25,2.35) node[midway,above]{distance from $J$};
\end{tikzpicture}
\caption{A transverse section of the band. From left to right lie the exterior $E$, the band $Z$ and the neighbourhood $Y$ of $J$. The shaded collars support the localized factors. Cut $a$ is inserted first. After cut $d$ the exit polar unitary has no support near cut $a$.}\label{bandfig}
\end{figure}
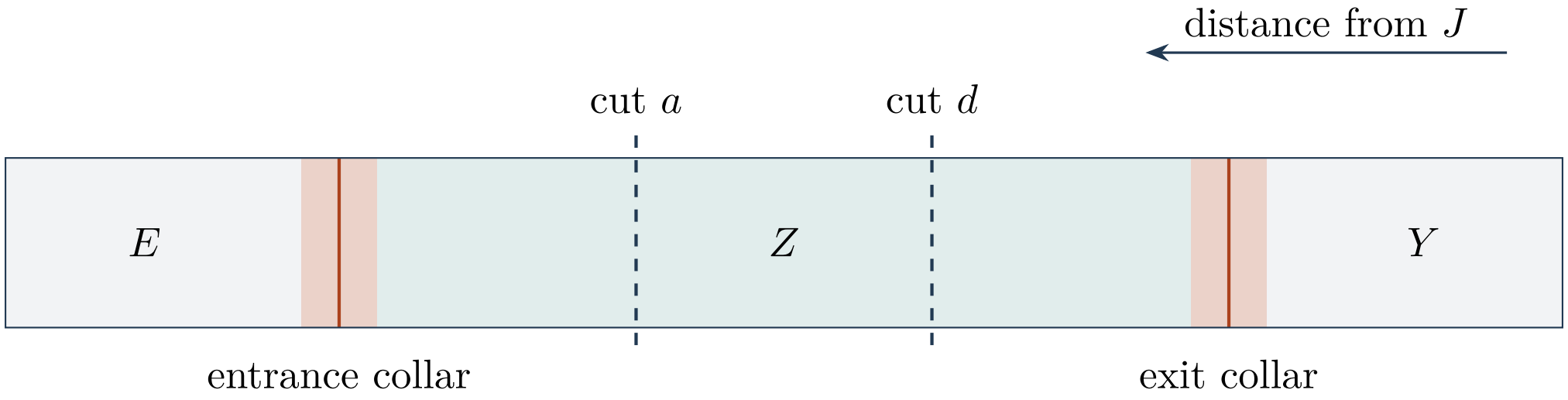

We will construct a recovery operation across the band of Definition~\textup{\ref{band}}. Two additional cuts allow us to
compare the polar unitaries defining a recovery operator. An integral over real time controls both its normalization
and its action on the weight. We use the adjoint operation to obtain the required linear map. Figure~\textup{\ref{bandfig}}
shows a transverse section of the band with the two cuts of \lref{echo}.

We fix the parameters in the following order. Choose the finite expansion rates and $C_0$ of Section~\textup{\ref{locality}}.
Fix $\delta_0>0$ small enough that real-time growth up to $4\delta_0 b_0$ consumes at most half the spatial decay
exponent in \lref{echo}. Next choose $C_1$ so large that for $w\ge C_1\log(2+h)$ the factors $h e^{-c b_0}$ in
the localization estimates are at most $e^{-c b_0/2}$ and $e^{\delta_0 b_0}\ge h^2$ for large $h$. Finally take
$c_0\ge C_1$, increasing it further in Section~\textup{\ref{shells}}.

\FloatBarrier\Needspace{12\baselineskip}
\begin{lem}[Visible conjugations and relative evolutions]\label{echo}
Let $\Omega_{r0}=\tr_Y\Omega_r$, $\Omega_1=\Omega_l\Omega_r$ and $\Omega_0=\Omega_l\Omega_{r0}$. For $\Omega$ among
$\Omega_r,\Omega_{r0},\Omega_1,\Omega_0$, an operator $T$ on a radius-$j$ ball in $Z$ satisfies
\[
 \norm{\Omega^{\pm1/2}T\Omega^{\mp1/2}}\le Ce^{C(j+1)}\norm T.
\]
For arbitrary operators on $Z$ the corresponding factor is at most $e^{Ch}$. Insert a cut a third of the way across
$Z$ from $E$ and then another at two thirds by deleting the crossing terms. Call the successive Hamiltonians
$K_Z,K_a,K_d$. For consecutive lists in either order let $Q(t)=e^{-\ii t K_i}e^{\ii tK_j}$. For fixed sufficiently
small $\delta_0>0$ and $|t|\le4\delta_0 b_0$,
\begin{equation}\label{echobound}
 \norm{\Omega^{\pm1/2}Q(t)\Omega^{\mp1/2}-Q(t)}
 \le C |t|e^{-c b_0}.
\end{equation}
There is also a unitary supported in a neighbourhood of the changed cut of radius $b_0/12$ within this norm error of
$Q(t)$ in ordinary operator norm.
\end{lem}
\begin{proof}
Before tracing, write $\Omega=DD^\dagger$ with $D$ the appropriate end Gibbs factors times the localized right
factors. Then $D^{-1}TD$ has the desired bound by \lref{segments}, since the end Gibbs factors commute with $T$.
Polar decomposition gives the negative sign and adjunction gives the positive one. For a unitary $T$ the negative
sign is equivalent to $T\Omega T^\dagger\le C^2 e^{2C(j+1)}\Omega$. Take the partial trace and use adjunction again.
Every contraction is an average of unitaries by singular value decomposition. The global estimate follows by bounding
the norms of the right factors and their inverses using their $O(h)$ generator roots.

The left generator of $Q$ is $-\ii\Adv_{e^{-\ii tK_i}}(K_i-K_j)$. Each crossing term has the expansion of
\lref{real}. Only balls reaching the collars can change under conjugation by the weight. Summing tails with a rate
larger than the ball cost gives $Ch e^{v|t|-c b_0}$ in norm. Truncation to the indicated neighbourhood has the same
bound, and can preserve skew-adjointness by taking conditional expectations. Choose $\delta_0$ small and $c_0$ large
to absorb time and length. Comparing each evolution to the unitary one by the relative equation and integrating
proves both estimates.
\end{proof}

\begin{lem}[Polar comparison]\label{polar}
For $\Omega=\Omega_r$ or $\Omega_{r0}$, let $G_i=e^{-K_i/2}$, $M_i=G_i\Omega G_i$, $V_i=M_i^{-1/2}G_i\sqrt\Omega$ for
$i=a,d$. Then
$\norm{V_d-V_a}\le C e^{-c b_0}$.
\end{lem}
\begin{proof}
Consider on $0\le\Im z\le1/2$
\[
 L(z)=M_d^{-\ii z}e^{-\ii z K_d}e^{\ii zK_a}M_a^{\ii z}.
\]
On the lower edge it is unitary. On the upper edge, up to outer unitaries, it is
\[
 V_d\Omega^{1/2}Q(t)\Omega^{-1/2} V_a^\dagger
\]
with $t=\Re z$. This follows from $M_i^{1/2}G_i^{-1}=V_i\sqrt\Omega$.
The inverse uses the reversed evolution. Thus the log norms of both on the upper edge are at most $C|t|e^{-c b_0}$ up
to $4\delta_0 b_0$ and~$Ch$~everywhere.

Use the analytic majorant
\[
 g(z)=C e^{-c' b_0}\cosh(z-\ii/4)\sqrt{-\ii z}\sqrt{1/2+\ii z}
\]
with principal roots. The arguments of the roots have opposite signs and their sum lies between $-\pi/4$ and $\pi/4$.
The argument of the hyperbolic cosine has modulus at most $1/4$. Hence the real part dominates a positive constant times
$C e^{-c'b_0}\cosh(t)|z|^{1/2}|z-\ii/2|^{1/2}$.
For sufficiently small $c'$ and large $c_0$ this dominates the edge log norms, since $h\le e^{\delta_0 b_0}$ for
large $h$. Apply the maximum principle to scalar pairings of $L$ and $L^{-1}$ multiplied by $e^{-g}$ on expanding
rectangles. Both unweighted norms are bounded on the strip for each finite instance.

At a point of the imaginary axis at distance $d'$ from the nearer edge, the log norms on the circle of radius $d'/2$
and inside are at most $Ce^{-c'b_0}\sqrt{d'}$. For a unit vector, the mean squared length on the circle dominates the
squared centre value plus $(d'/2)^2$ times the squared derivative length, by the Taylor series. The inverse bound
supplies the lower bound at the centre. Thus $\norm{L'}\le Ce^{-c'b_0/2}(d')^{-3/4}$. Integrate between the endpoints
$I$ and $V_dV_a^\dagger$. The integrable power makes the error independent of all condition numbers.
\end{proof}

\begin{lem}[Recovery in two norms]\label{orderrec}
Set $r_0=\tr_Y r_1=G_Z\Omega_0 G_Z$. There exists $\Gamma_*$ supported on $ZY$ with, for $\eta=C e^{-c b_0}$,
\begin{align}
 \norm{\tr_Y\Gamma_*^\dagger\Gamma_*-I}&\le\eta,\label{traceop}\\
 (1-\eta)r_1\le\Gamma_* (r_0\otimes I_Y)\Gamma_*^\dagger
 &\le(1+\eta)r_1 .\label{positive}
\end{align}
\end{lem}
\begin{proof}
For the once-cut list let $V,V_0$ be the two polar unitaries and $M,M_0$ their weights, using $\Omega_r,\Omega_{r0}$
respectively. Suppress identities on $Y$ in products. Define
\begin{align*}
 W_0&=V^\dagger V_0,\qquad B=\sqrt{\Omega_r}W_0\Omega_{r0}^{-1/2},\\
 \Gamma_a&=G_a B G_a^{-1}=M^{1/2}M_0^{-1/2}
          =V\sqrt{\Omega_r}\Omega_{r0}^{-1/2}V_0^\dagger .
\end{align*}
The equalities use both polar expressions for the positive square roots. Since $\tr_Y M=M_0$,
$\tr_Y\Gamma_a^\dagger\Gamma_a=I$. Define the column norm by
$\norm T_{\rm col}=\norm{\tr_Y T^\dagger T}^{1/2}$.
It is the norm of the column with entries $T(I\otimes\ket y)$ over a basis of $Y$, with input space the complement of
$Y$. A left multiplier costs its operator norm, as does a right multiplier missing $Y$. In the last expression for
$\Gamma_a$ the middle factor has column norm one. Thus \lref{polar} bounds the difference from the twice-cut version
by $Ce^{-c b_0}$ in column norm, and bounds the difference of the two $W_0$'s in operator norm. For the twice-cut
list the factors away from the exit have trivial polar unitary, so these versions are supported beyond the second cut.

With $Q(t)=e^{-\ii t K_Z}e^{\ii tK_a}$, use the kernel of \lref{factor} to set
\begin{align}
 \Gamma_*&=G_Z\left(\int_{\mathbb R} k(t) Q(t)B Q(t)^\dagger\,\dd t\right)G_Z^{-1}\notag\\
 &=\int_{\mathbb R} k(t+\ii/2) Q(t)\Gamma_a Q(t)^\dagger\,\dd t .\label{smooth}
\end{align}
Translate the contour upward by $\ii/2$, continuing the adjoint as the inverse. The exponential factors then cancel
$G_Z$ and insert $G_a$ around $B$. All matrices on the translated strip are bounded at fixed size and the kernel
decays doubly exponentially.

For $|t|\le\delta_0 b_0$ the localized unitary of \lref{echo} commutes with the twice-cut versions. Replacing both
factors and returning to the original ones therefore costs $Ce^{-c b_0}$, decreasing $c$ to absorb the time factor.
In the shifted integral use column norm and the fact that $Q(t)$ misses $Y$. At larger times the conjugated column
still has norm one. The shifted kernel integrates to one, giving $\norm{\Gamma_*-\Gamma_a}_{\rm col}\le Ce^{-c b_0}$.
Taking column Gram matrices proves \eqref{traceop}.

For the unshifted integral consider $\Omega_1^{-1/2}G_Z^{-1}\Gamma_* G_Z\Omega_0^{1/2}$. Its integrand apart from $k(t)$ is
\[
 (\Omega_1^{-1/2}Q(t)\Omega_1^{1/2}) W_0
 (\Omega_0^{-1/2}Q(t)^\dagger\Omega_0^{1/2}).
\]
Since $W_0$ misses the entrance by the first cut, it commutes with $\Omega_l$, which the display uses. For short times use \lref{echo} and the preceding commutation
comparison for $W_0$. For larger times the contribution is at most $C\exp(Ch-c e^{\delta_0 b_0})$ by the global
bound. Increase $c_0$ to make this exponentially small in $b_0$. The displayed average is thus within $Ce^{-c b_0}$
of a unitary in operator norm. Compare its singular values with one and undo the congruence to obtain~\eqref{positive}.
\end{proof}

\begin{prop}[Removing an interior region]\label{map}
Let $h\ge h_0(c_0)$, so that $\lfloor b_0/100\rfloor>r$ and $Che^{-cb_0}<1/2$. For $J$ as in Definition~\textup{\ref{band}} there is a linear map $P_J$ supported on $J^{+w}$, acting as the identity
superoperator on other factors, such that
\[
 \mathrm{ran}\,P_J\subset\mathcal A_J,\qquad
 P_J|_{\mathcal A_{J^{+w}}}=\id,\qquad
 \norm{P_J(M)}_*\le (1+Ce^{-cw})\norm M_* .
\]
All three conclusions hold with arbitrary finite reference systems.
\end{prop}
\begin{proof}
Let $\mathcal P$ be the trace adjoint of
$D\mapsto\Gamma_*[(\tr_Y D)\otimes I_Y]\Gamma_*^\dagger$.
It outputs an identity on $Y$. By \eqref{traceop}, $H_*=\mathcal P(I)$ is within $\eta$ of identity. Put
$P_0(M)=H_*^{-1}\mathcal P(M)$. This fixes every matrix supported outside $ZY$ by the bimodule property there. Its
operator norm is at most $(1+\eta)/(1-\eta)$. Schwarz for the completely positive subunital map $\mathcal P/(1+\eta)$
and \eqref{positive} give
\[
 \norm{P_0(M)r_1^{1/2}}_2^2
 \le\frac{1+\eta}{(1-\eta)^2}\tr r_1\mathcal P(M^\dagger M)
 \le\frac{(1+\eta)^2}{(1-\eta)^2}\norm{M r_1^{1/2}}_2^2 .
\]
The correction multiplies on the left.
Interpolate the analytic family $T_z(M)=P_0(M r_1^{-z})r_1^z$. Imaginary powers are unitary on both edges. For
clarity, for input $M=U|M|$ of unit $p$-norm use $U|M|^{pz}$, and in the bilinear trace test for $D=V|D|$ of
conjugate norm one use $V|D|^{p'(1-z)}$, $p'=p/(p-1)$. Powers are on supports. On the near edge the input and test
have operator and trace norms one respectively, and on the far edge both have Hilbert--Schmidt norm one. Scalar three
lines at $s$ and duality give the weighted Schatten bound for $P_0$ with factor $1+C\eta$.

Conjugate $P_0$ by $\Adv_{\widehat U}$ on the output and its inverse on the input. The tubes miss $J$ and the
operation is supported in $J^{+w}$. It has the required range and fixes the stated exterior exactly.
Lemma~\textup{\ref{weights}} transfers the norm estimate to $\norm{\cdot}_*$, absorbing $h e^{-cb_0}$ by the choice of $c_0$.
If the band is empty because $Y$ fills the lattice, the same formulas hold with trivial factors and no cuts. For $h<h_0(c_0)$ the averaging map $\mathcal E_J$ of \lref{split} has the first two properties and norm at most $e^{Cs|J|}$, which is bounded in terms of $h_0(c_0)$, so the later estimates extend to these $h$ after enlarging their constants.
\end{proof}

\section[Subdividing thin shells]{Subdividing thin shells proves the planar estimate}\label{shells}
A narrow transverse cut gives separated rectangles to which \pref{map} applies. The collars grow slightly at each
subdivision. We count this growth along a single branch of the recursion and then combine the resulting distance
bound with the two-cut information~estimate.

\begin{lem}[Size and separation of pieces]\label{separation}
The pieces of Definition~\textup{\ref{pieces}} have $|X^{+16w}|\le C h^D$ for $h\ge h_0(c_0)$, with $C$ depending only on $D$. Distinct pieces in the same family are separated by
more than $20w$. The reserve has size at most $CNw^2/h^2$ for $h<L$ and zero for $h\ge L$ when the slab partition is used.
\end{lem}
\begin{proof}
The side lengths of a room or panel are at most $2h$, so $|X^{+16w}|\le(3h)^D$ once $32w\le h$. For $h\ge L$ the volume bound is immediate, since slabs lie in the sample and $L^D\le h^D$. In a room depth is
1-Lipschitz, and a whole intervening shell separates two shells of the same parity. A shortcut between rooms,
including across a periodic seam, has to cross a band. An odd shell lies behind the first even shell. Parallel panels
are separated along the normal direction by a room or in a transverse direction by the trimming. Perpendicular panels
are separated by that trimming as well. Slabs alternate with even count. These gaps have width at least $W_{\rm p}$. For a
reserved site two distinct coordinates are constrained, one to bands and one to enlarged bands. Each such constraint
has fraction at most $3W_{\rm p}/h$. Sum over ordered pairs of coordinates.
\end{proof}

\begin{lem}[Averaging and subdivision]\label{split}
For a set $M$ of $l$ sites let $\mathcal E_M$ trace out $M$ and restore normalized identities. Then
\[
 \norm{\mathcal E_M}_{*\to *}\le e^{Csl},\qquad
 \norm{(I-\mathcal E_M)V}_*\le C e^{Csl}\sqrt{l g_s(M)} .
\]
In the plane, suppose $J=M\sqcup J_1\sqcup\cdots\sqcup J_k$, where $k$ is bounded, the $J_i$ meet the hypotheses of
\pref{map}, and their $w$-enlargements are disjoint. Then
\begin{equation}\label{recursive}
 d(J)\le C e^{Csl}\left(\sqrt{l g_s(M)}+\sum_i d(J_i^{+w})\right).
\end{equation}
\end{lem}
\begin{proof}
Averaging conjugations by products of independent site unitaries gives $\mathcal E_M$. Delete the terms meeting $M$
at total strength $O(l)$. The resulting Hamiltonian commutes with all these unitaries, so \lref{radius} bounds the
short conjugation of each product, or any prefix, by $e^{Csl}$. This proves the first bound by right multiplication.
Expand the commutator with $V$ along a product of site unitaries. Each site commutator costs at most
$C\sqrt{g_s(\{x\})}$ by expansion in the site basis. The left factors are unitary, and the combined right product
including the inverse costs at most $e^{Csl}$. Sum by Cauchy--Schwarz and average.

Apply the maps $P_{J_i}$ and then $\mathcal E_M$. The result avoids $J$ because the enlarged supports are disjoint
and the last operation acts on $M$ only. Each
$\norm{(I-P_{J_i})V}_*$ is at most ${(1+\norm{P_{J_i}}_{*\to *})d(J_i^{+w})}$ by exact exterior action. Expand the
difference from the ordered product with each error acting on the original $V$, multiplying on the left by the
remaining maps. Their number is bounded. Use the two preceding bounds to obtain \eqref{recursive}.
\end{proof}

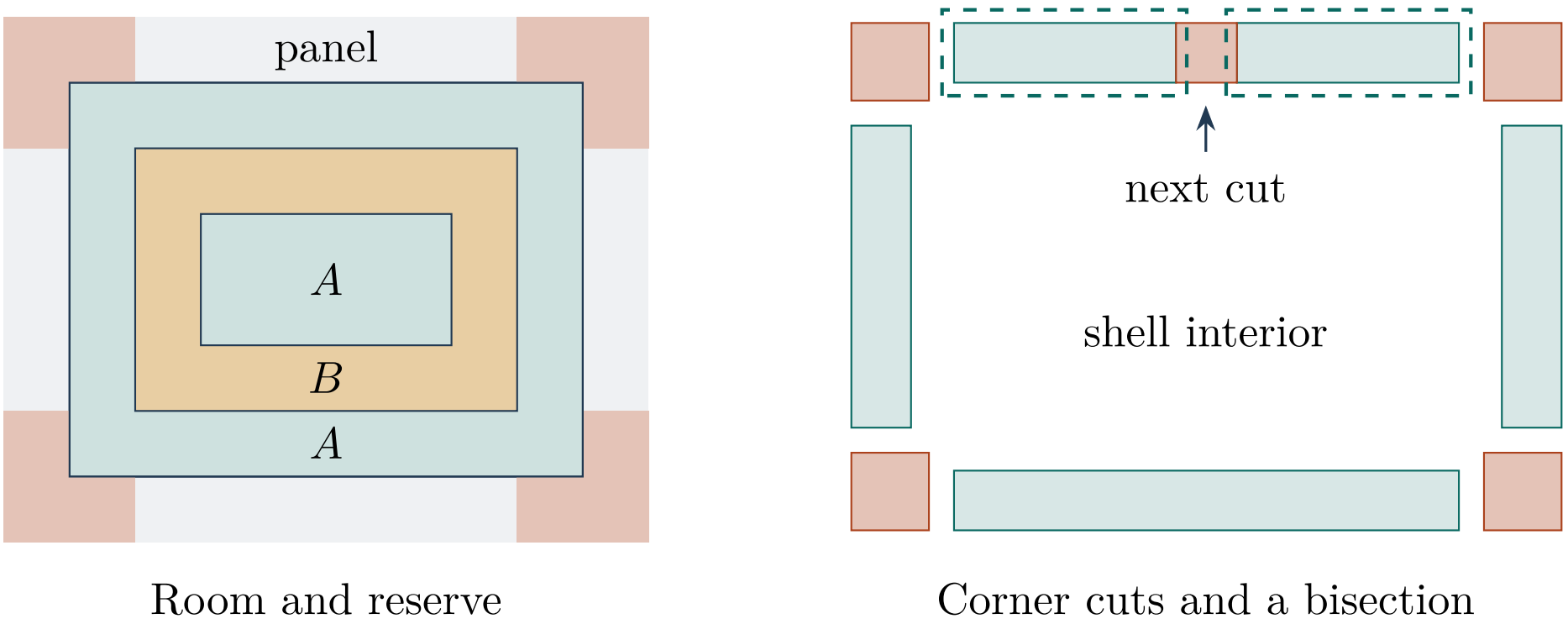
\begin{figure}[!ht]
\centering
\begin{tikzpicture}[scale=.94]
\begin{scope}
\fill[ink!7] (0,0) rectangle (5.4,4.4);
\foreach \i in {0,1,2}{
 \pgfmathsetmacro{\lo}{.55+.55*\i}
 \pgfmathsetmacro{\hi}{4.85-.55*\i}
 \pgfmathsetmacro{\htop}{3.85-.55*\i}
 \ifnum\i=1 \filldraw[draw=ink,fill=gold!42] (\lo,\lo) rectangle (\hi,\htop);
 \else \filldraw[draw=ink,fill=sea!20] (\lo,\lo) rectangle (\hi,\htop);\fi}
\foreach \x in {0,4.85}{\foreach \y in {0,3.85}{
 \fill[rust!32] (\x,\y) rectangle ++(.55,.55);}}
\foreach \x in {0,4.85}{\foreach \y in {.55,3.3}{\fill[rust!32] (\x,\y) rectangle ++(.55,.55);}}
\foreach \x in {.55,4.3}{\foreach \y in {0,3.85}{\fill[rust!32] (\x,\y) rectangle ++(.55,.55);}}
\draw[ink] (.55,.55) rectangle (4.85,3.85);
\node at (2.7,2.2) {$A$};\node at (2.7,1.38) {$B$};\node at (2.7,.83) {$A$};
\node at (2.7,4.12) {panel};
\node[below] at (2.7,-.2) {Room and reserve};
\end{scope}
\begin{scope}[shift={(7.1,.1)}]
\foreach \x in {0,5.3}\foreach \y in {0,3.6}
 \filldraw[draw=rust,fill=rust!32] (\x,\y) rectangle ++(.65,.65);
\filldraw[draw=sea,fill=sea!16] (.86,0) rectangle ++(4.23,.5);
\filldraw[draw=sea,fill=sea!16] (.86,3.75) rectangle (2.72,4.25);
\filldraw[draw=sea,fill=sea!16] (3.23,3.75) rectangle (5.09,4.25);
\foreach \x in {0,5.45}
 \filldraw[draw=sea,fill=sea!16] (\x,.86) rectangle ++(.5,2.53);
\filldraw[draw=rust,fill=rust!32] (2.72,3.75) rectangle (3.23,4.25);
\draw[flow] (2.97,3.17)--(2.97,3.56);
\node at (2.97,2.87) {next cut};
\draw[sea,dashed,thick] (.76,3.64) rectangle (2.81,4.36);
\draw[sea,dashed,thick] (3.14,3.64) rectangle (5.19,4.36);
\node at (2.97,1.67) {shell interior};
\node[below] at (2.97,-.3) {Corner cuts and a bisection};
\end{scope}
\end{tikzpicture}
\caption{Left, a room inside its wall. The outer and inner shells, labelled $A$, are even and belong to $A$. The middle shell, labelled $B$, is odd and belongs to $B$ with the wall panels. The reserve is the four L-shaped wall corners (red), where two coordinates are restricted. Right, an exploded view of one enlarged shell; the gaps beside the four corner blocks are for visibility only. Averaging over unitaries removes the red parts: first its four corner blocks, then at the next cut the middle strip of the top face, at the arrow. This cut splits the face into two children, whose dashed collars are disjoint.}\label{shellfig}
\end{figure}

\begin{prop}[Planar weighted distance]\label{planeproj}
Under Assumption~\textup{\ref{local}} with $D=2$, for all pieces of Definition~\textup{\ref{pieces}},
\begin{equation}\label{planedist}
 d(X^{+15w})\le \min\left(1,Ch^C\exp(Cs\log^4(2+h))\sqrt{g_X}\right).
\end{equation}
\end{prop}
\begin{proof}
Write $H_0=\hx$ for this proof. We construct a tree of applications of \lref{split}. A panel or parallel slab after
enlargement is a rectangle of width $O(w)$ and length $O(h)$. A shell is a rectangular frame, possibly with empty
hole. In a lift of the room, its enlargement is the outer rectangle enlarged by $15w$ with the interior hole eroded
by $15w$, clipped to the sample. The formula follows by maximum-coordinate distance to the four sides. Along a
periodic axis the omitted band has width at least $100w$, so this lift creates no near contact. If one outer side is at
most $300w$, use a single narrow enclosing rectangle. Otherwise cut away the corners of the frame (Figure~\textup{\ref{shellfig}}), including $4w$ of extra
length on each face. The removed set has $O(w^2)$ sites. The remaining long face rectangles have pairwise disjoint
$w$-enlargements. If a long interval wraps with a gap smaller than $4w$, remove an additional transverse band of
width $4w$ to open it. A periodic short interval is lifted across its own seam. These choices also work for the
whole-side slabs.

For explicit size control one can cover a narrow remaining set by its enclosing rectangle and clear the whole
rectangle, since $d$ is monotone under inclusion. In the frame case the only such filling is across a hole in a
direction of length $O(w)$, so every added site stays within $O(w)$ of the patch. Cut each long interval of length
greater than $20w$ near its midpoint by a removed band of width $4w$. The next nodes are the $w$-enlargements of the
children, as required by \eqref{recursive}. They are rectangles, of length at most half the former length plus $2w+2$
and width increased by at most $2w$. Clipping at open boundaries only reduces sizes. The initial seam gap, after
enlargement, still separates across the seam. At subsequent splits the gap in the lift increases for the child
adjacent to either end. Stop when the long interval has length at most $20w$ and average over the remaining rectangle.

There are $O(H_0)$ generations, and every transverse width is $O(w H_0)$. If $h\ge L$ and $L\le C' w H_0$ for a large
fixed $C'$, average directly over the whole lattice, of size $O(w^2 H_0^2)$ and within the test enlargement.
Otherwise $L$ is large enough to keep short directions lifted throughout. When $h<L$ this follows from $w H_0=o(h)$
as $h\to\infty$ for fixed $c_0$. In all cases choose $C_6$ large enough for all charged sites to lie in $X^{+C_6 w H_0}$.

Each ordinary cut or final node charges $O(w^2 H_0)$ sites. Along a branch the sum is $O(w^2 H_0^2)$, also covering
direct whole-lattice averaging. Bounded branching and depth $O(H_0)$ give polynomially many nodes and a polynomial
product of the constant factors in \eqref{recursive}. Since $w=O(H_0)$, unrolling proves \eqref{planedist}. The
discarded alternative $d\le1$ follows from the~zero~approximant.
\end{proof}

\begin{prop}[Rank one before the planar substitution]\label{prior}
In any fixed dimension, for a region with $|X^{+16w}|\le Ch^D$ and $P=X^{+15w}$,
\begin{align}
 \bar\delta&\le C h^C(e^{-cw}+d(P)^{1/4}),\label{doubledbound}\\
 f_1(X:Y_1)_\rho+\sqrt2\,\bar\delta^{1/4}
 &\le Ch^C\big(e^{-cw}+d(P)^{1/16}\big).\label{priorbound}
\end{align}
The same estimates hold with the tested patch replaced by a larger one of polynomial volume including its $w$-neighbourhood.
\end{prop}
\begin{proof}
Use \pref{gibbs}. The extra potential misses $X^{+10w}$ since each site of that enlargement is at distance greater
than $5w$ from $P^c$. In \pref{twocuts} use the ordinary comparison state with
\[
 A=X,\quad H=X^{+w}\setminus X,\quad S=J_1\setminus X^{+w},
 \quad V=J_1^c .
\]
Both conditional mutual informations are at most $Ch^D e^{-cw}$ by \lref{weightedkim}. In each case the entire
additional potential belongs to the exterior. Equation~\eqref{separable} gives a squared distance to separability at
most $Ch^C e^{-cw}$ with adjusted constants. Restrict to $Y_1\subset V$ and transfer to $\rho$ using \eqref{cmp}, the
triangle inequality and $\ddist^2\le2v$. This contributes at most $Ch^C(e^{-cw}+d(P))$.

For each of the three original cuts, \lref{weightedkim} bounds $I(J_i:J_{i+1}^c\mid Y_i)$ in the comparison, since
$J_4$ extends only $8w$ from $X$. Express the information as a difference of two conditional entropies of $J_i$. A
trace-distance change $v$ costs at most $Ch^D v^{3/4}$ by \lref{continuity}. Thus the ordinary information in $\rho$
is at most $Ch^C(e^{-cw}+d(P)^{3/4})$. Equation~\eqref{doubleeq} gives power $9/32$ on $d(P)$, which implies
\eqref{doubledbound} since $d(P)\le1$. Take the fourth root and add the live estimate. The proof uses only the volume
bound and the location of the potential, so it applies to the larger patch as well.
\end{proof}

\begin{proof}[Proof of \thref{static} in the plane]
Insert \eqref{planedist} into \eqref{priorbound}. The square root of the test sum raised to $1/16$ gives
$g_X^{1/32}$. More precisely, before choosing $c_0$ the spatial remainder in \eqref{priorbound} is at most
$C h^{A_0} e^{-c_* w}$ with $C,A_0,c_*>0$ independent of $c_0$. Indeed \eqref{cmp} charges a fixed polynomial in
$n+w$ depending only on local data and $C_0$, and \eqref{distancebound} has the same uniformity. For $h\ge h_0(c_0)$
we have $w\le h$ and $n\le C h^D$ with a geometric constant, also for the whole-side slabs. The fixed fractional
powers and the dimensional factors of \pref{twocuts} and \lref{double} preserve this uniformity. Take
$c_0>(A_0+24)/c_*$ in addition to the previous lower bounds, and increase $h_0(c_0)$ to absorb the prefactor. The
constants in the term multiplying $g_X^{1/32}$ may depend on this choice. This proves \eqref{onetest} and hence
\eqref{rankhyp} in dimension two by the trial $j=1$.
\end{proof}

\begin{cor}[The thermal case]\label{thermal}
For the exact Gibbs state in every fixed dimension, including $D=3$, the left side of \eqref{priorbound} is at most
$Ch^C e^{-cw}$.
\end{cor}
\begin{proof}
The matrix $V$ of Definition~\textup{\ref{avoid}} is scalar on the lattice, so $d(P)=0$. Apply \pref{prior}. The separated
Gibbs separability conclusion overlaps \cite[Theorem 4.1]{goel}.
\end{proof}

\begin{cor}[Direct local measurement in the plane]\label{directplane}
In the plane the pieces admit, for sufficiently large $c_0$, the bound
\[
 \EE_t\inf_{Z_X\ {\rm on}\ Y_2'}\cost
 \le h^{-6}+C h^a\exp(Cs\log^4(2+h))g_X^{1/72}.
\]
Only the three original cuts are required for this conclusion.
\end{cor}
\begin{proof}
Insert \eqref{planedist} into \eqref{doubledbound}. For $\bar\delta\le1$, applying Jensen's inequality to
\eqref{directeq} gives a bound $Ch^2\bar\delta^{1/9}$. For $\bar\delta>1$ the same bound follows by choosing the
constant answer and using the dimension bound on $X$. The exponents on the test are $1/2$ in the weighted distance,
$1/8$ in the mean doubled information and $1/72$ in the record bound. The spatial contribution is
$C h^{A_1} e^{-c_{**} w}$ with $A_1,c_{**}$ independent of $c_0$ by the same argument as for \thref{static}.
Increasing the width coefficient proves the claim.
\end{proof}

Thus one may use a measurement on a specified ring to pass directly from \eqref{doubledbound} to the planar channel
estimate. Lemma~\textup{\ref{double}} handles the doubled cuts for arbitrary states without a separate Gibbs purification
argument. This proof of \eqref{planarlaw} also bypasses the rank-dependent measurement bound of Appendix~\textup{\ref{rank}}.
The rank-one conclusion of \thref{static} provides additional information on the unprimed marginal. It uses
the inner division of $J_1$ into two successive separating regions.

\keeppart\part{Recovery in higher dimensions}
\section[Two local approximations]{Two local approximations for the recovery bound}\label{sec:ordered}
The recovery argument uses two boundaries of a complex strip. On one we need
a channel with exact support. On the other we need an approximation with a
factor independent of a real translation. We prove the two estimates separately.
All Hamiltonians in this section are dimensionless. We use $\ii=\sqrt{-1}$ in
exponentials and write $\operatorname{Ad}_U B=UBU^{-1}$.

\begin{defn}[Block and cuts]\label{def:cutsblock}
Consider a subset of the lattice with $n-1$ sites and the internal list $K$,
of either sign. We work with $D\ge3$ in Part III. We write $r_0=r$ for the diameter bound of Assumption~\ref{local}. Distances are ambient and enlargements are intersected with
the block. We fix $n\le C_{\rm v}h^{q}$, and use
$\ell=\log(2+h)$, $w=\lceil c_0\ell\rceil$, $p=2m$, $s=1/p$ as above.
For a core $A$ choose a domain $D_0\supset A^{+100w}$. In this section and the next
the three regions are
\[
 X=A^{+10w},\qquad XY=A^{+30w},\qquad Y=XY\setminus X,\qquad Z=(XY)^c .
\]
Juxtaposition means union. A subscript on $K$ denotes the internal list.
Let $\mathcal P(A,D_0)$ consist of channels on $D_0$, extended by the identity
outside, which first trace out $A$ and then map $D_0\setminus A$ to $D_0$.
Equivalently their adjoints have range avoiding $A$.
\end{defn}

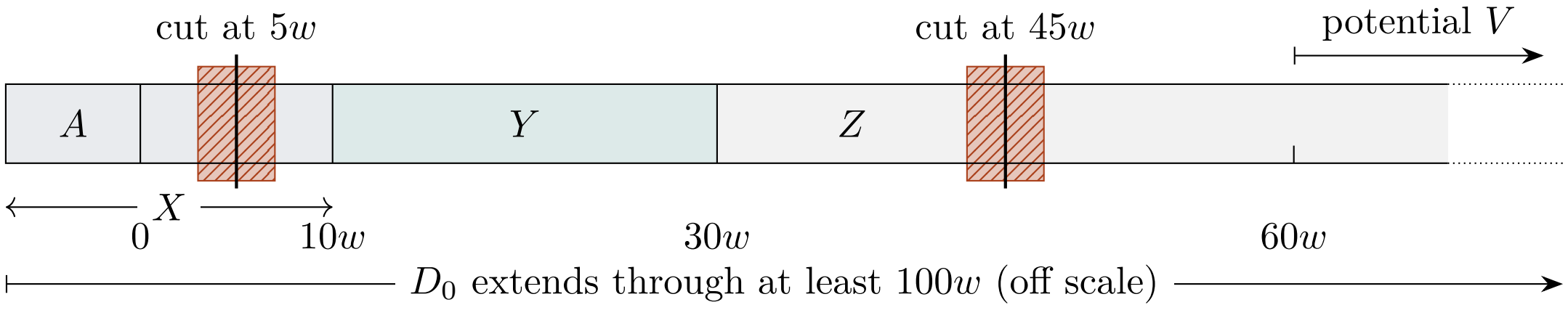
\begin{figure}[ht]
\centering
\begin{tikzpicture}[x=.175cm,y=1cm, font=\small]
 \fill[ink!10] (-7,0) rectangle (10,.72);
 \fill[sea!14] (10,0) rectangle (30,.72);
 \fill[black!5] (30,0) rectangle (68,.72);
 \foreach \a in {5,45}{
  \filldraw[draw=rust,fill=rust!30,postaction={pattern=north east lines,pattern color=rust}]
   (\a-2,-.16) rectangle (\a+2,.88);
  \draw[thick] (\a,-.23)--(\a,.99) node[above]{cut at $\a w$};}
 \draw (68,0)--(-7,0)--(-7,.72)--(68,.72);
 \draw[densely dotted] (68,0)--(74,0) (68,.72)--(74,.72);
 \foreach \a in {0,10,30} \draw (\a,0)--(\a,.72);
 \draw (60,0)--(60,.16);
 \node at (-3.5,.36) {$A$};
 \node at (20,.36) {$Y$};
 \node at (37,.36) {$Z$};
 \draw[|-{Stealth[length=2mm]}] (60,.98)--node[above]{potential $V$}(73,.98);
 \draw[<->] (-7,-.4)--node[pos=.50,fill=white,inner ysep=0pt]{$X$}(10,-.4);
 \foreach \a in {0,10,30,60} \node[below] at (\a,-.42) {$\ifnum\a>0 \a w\else 0\fi$};
 \draw[|-{Stealth[length=2mm]}] (-7,-1.1)--node[fill=white]{$D_0$ extends through at least $100w$ (off scale)}(74,-1.1);
\end{tikzpicture}
\caption{Distance from the core $A$. The hatched bands $[3w,7w]$ and
$[43w,47w]$ around the cuts carry the two corrections to the circuit. The
region $Z$ continues beyond $60w$, where the exterior potential $V$ may act.
The channel domain $D_0$ extends through at least $100w$, off scale.}\label{fig:cutsblock}
\end{figure}

Figure~\ref{fig:cutsblock} locates the cuts. Throughout, $P$ in an error
bound denotes a fixed polynomial in $n+w$ whose coefficients and degree may
increase a finite number of times. We choose the width coefficient after
these polynomials. Empty regions have one-dimensional spaces.

\subsection{Short complex times preserve a product expansion}
For an operator $M$ let $\|M\|_{\rm prod}$ be the infimum of $\sum_j|a_j|$
over sums $\sum_j a_j U_j$ with $U_j$ products of site unitaries.
Multiplication of expansions proves submultiplicativity. The norm dominates
operator norm. On $d$ sites it is at most $C^d$ times operator norm by expansion
in tensor products of shift and clock matrices, since each normalized trace
coefficient is bounded by operator norm. Restricting expansions of an operator
supported on those sites to them costs nothing. Indeed normalized partial trace
of a product on the other sites contributes a scalar of modulus at most one.

\begin{lem}[Product norm under complex conjugation]\label{lem:prodcomplex}
Let $U$ be a product of a fixed number of factors $e^{y_j K_j}$ with
$|y_j|\le y$, each list obeying the local bounds. For $y$ below a fixed
positive threshold and $M$ supported on $d$ sites,
\[
 \lVert\operatorname{Ad}_{U^{\pm1}} M\rVert_{\rm prod}
       \le (1+Cy)^{d+C}\|M\|_{\rm prod}.
\]
\end{lem}
\begin{proof}
Take a uniform integer bound $a\ge1$ for the size of a term.
After $j$ nested commutators the support of each summand has size at most
$d+aj$. At most $C(d+aj)$ terms meet it, and each commutator costs at most
twice the product norm of that term, hence at most a constant. For $d>0$
the sum of product norms at total degree $k$ is at most
\[
 \|M\|_{\rm prod}\frac{(Cy)^k}{k!}\prod_{j=0}^{k-1}(d+aj).
\]
Here the multinomial sum over the fixed number of successive series is absorbed
in $C^k$. Summation gives $(1-aCy)^{-d/a}$ times the initial norm,
which gives the claim after reducing the threshold. The scalar case is exact.
Reverse the order and signs for the inverse.
\end{proof}

Delete terms crossing either $A^{+5w}$ or $A^{+45w}$ to obtain $K_0$.
Let $K_b,K_{0b}$ be the lists restricted to the union of the bands
$[3w,7w]$ and $[43w,47w]$ in distance from $A$. For large $w$,
$W_0=K-K_0=K_b-K_{0b}$. Define
\begin{equation}\label{eq:circuit}
 \mathcal U(y)=e^{yK_0}e^{-yK_{0b}}e^{yK_b},\qquad
 V_v=e^{-2\ii svK},\qquad Q(v)=e^{-sK}\mathcal U(s-2\ii sv).
\end{equation}

\begin{lem}[Exact support and relative error]\label{lem:circuit}
If $y$ is imaginary, conjugating every Kraus operator of a channel on $XY$
that discards $X$ by $\mathcal U(y)$ gives a channel in $\mathcal P(A,D_0)$.
For fixed $a_0>0$ and real $|v|\le3a_0w$,
\begin{equation}\label{eq:prod28}
 Q(v)^{-1}=E(v)V_v^\dagger,\qquad
 \sum_{\pm}\|E(v)^{\pm1}-I\|_{\rm prod}\le P e^{-cw}.
\end{equation}
The same bound holds for the first derivatives of the differences and, in
operator norm, for $Q(v)-V_v$ and its first derivative.
\end{lem}
\begin{proof}
The outer band gates miss $XY$ and $K_0$ cannot propagate a Kraus operator
through the outer cut. In the adjoint the original output avoids $X$.
The inner band gates act within $X$ and the outer ones outside it.
The last conjugation by $e^{yK_0}$ leaves the inner component through $5w$
untouched. Thus the adjoint maps into the algebra avoiding $A$. Removing
the identity factor there is a unital completely positive map, giving the
asserted factorization.

Set $E=\mathcal U(y)^{-1}e^{yK}$. Direct differentiation gives
\[
 (\partial_y E)E^{-1}
 =\operatorname{Ad}_{\mathcal U(y)^{-1}}
  \bigl(W_0-\operatorname{Ad}_{e^{yK_0}}
                    \operatorname{Ad}_{e^{-yK_{0b}}}W_0\bigr).
\]
For each term of $W_0$ every nonzero commutator sequence attaches a new
term to the current support. For interaction range $r_0\ge1$, fewer than
$\lfloor w/(2r_0)\rfloor$ attachments cannot reach a term outside the
corresponding band. Up to those degrees $K_{0b}$ may be replaced by $K_0$,
so the coefficients inside the parentheses vanish. At degree $k$ the proof
of Lemma~\ref{lem:prodcomplex} bounds the sum for each initial term by
$C(C|y|)^k$, since its size is bounded. Each resulting summand has support
of size at most $a(k+1)$. The outside conjugation therefore costs at most
$(1+C|y|)^{a(k+1)+C}$ per summand. Choose a fixed disk so the resulting
geometric ratio is below $1/2$. With at most $Cn$ initial terms the generator
has product norm at most $Cn e^{-cw}$ on that disk.

Integration along a radius, for $E$ and for the inverse with generator on the
right, bounds each difference from identity by $\exp(Cn e^{-cw})-1$.
This is at most $P e^{-cw}$ for sufficiently large $c_0$.
Since $sw\to0$ as $h\to\infty$, $y=s-2\ii sv$ lies in the disk even on unit
complex neighbourhoods of the real segment. Cauchy's formula bounds the
derivatives. Substitution gives \eqref{eq:prod28}, and $Q=V E^{-1}$ on
the segment gives the last assertion since $\|V'_v\|\le 2s\|K\|$.
\end{proof}

\subsection{Signed evolutions admit a common first factor}
We use the ordered norm
\[
 \|M\|_{\rm ord}=\inf_{M=\sum_j L_jR_j}\sum_j\|L_j\|\|R_j\|,
 \qquad L_j\text{ on }XY,\quad R_j\text{ on }YZ .
\]
Left $XY$ and right $YZ$ unitaries are isometries. Left multiplication by
a product of site unitaries is also isometric, since its $Z$ part passes
through $L_j$. Thus left multiplication by $E$ costs at most
$\|E\|_{\rm prod}$. We give the time-dependent version of the ordered
estimate of Kim~\cite[Lemma 1 and Eqs.~(20)--(30)]{kim}.

\begin{lem}[Ordered evolution with an arbitrary exterior]\label{lem:ordered29}
Let $U$ solve $U'=-\ii H(t)U$ from identity for duration $T_0$, with
piecewise constant bounded local lists of either sign and any extra
piecewise constant Hermitian term in $Z$. Suppose
$d=\operatorname{dist}(X,Z)>r_0$. For restrictions use the same schedule,
including the extra term only on $YZ$. Then
\begin{equation}\label{eq:orderr}
 \|U-U_{XY}U_Y^\dagger U_{YZ}\|_{\rm ord}
 \le \exp\!\left(Cn T_0^2 e^{CT_0-cd}\right)-1 .
\end{equation}
The constants are independent of the norm and time dependence of the extra
term. When an end is empty the factorization is exact, with a scalar exterior
assigned to $YZ$.
\end{lem}
\begin{proof}
Use the time-reversed schedule with negated generators to form $U^\dagger$.
Denote its propagator by $B(t,v)$, $B(t)=B(t,0)$, and its generator again by
$H(t)$. Write $\|\cdot\|_{\rm rev}$ for the reversed order $ZY,YX$. Taking adjoints
returns the original order. Let $G_*(t)$ be the supremum of $\|B\|_{\rm rev}$
over all such lists on the block with duration at most $t$. It is finite,
for one may expand a unitary in matrix units on $X$ with contractive
coefficients on $ZY$. It is nondecreasing. Inserting products of site
unitaries at arbitrary times does not increase this supremum. Indeed
$B_2 P_1 B_1=P_1(P_1^\dagger B_2P_1)B_1$ moves a product $P_1$ to the
left. This preserves the interaction bounds, the exterior support and
the elapsed time. Left multiplication by the accumulated product preserves
the reversed norm.

For fixed $O$ on $YX$ set
\[
 D_O(t)=OB(t)-B(t)B_{YX}(t)^\dagger O B_{YX}(t),\qquad
 J(t)=B_Y(t)^\dagger B_{YX}(t).
\]
Since $H-H_{ZY}=H_{YX}-H_Y$, differentiation on each segment gives
\[
 (B_{ZY}^\dagger B J^\dagger)'=-\ii B_{ZY}^\dagger D_{H-H_{ZY}}J^\dagger.
\]
All propagators are continuous at the joins. Left $ZY$ and right $YX$
unitaries preserve the norm, hence
\begin{equation}\label{eq:orderedint}
 \|B(t)-B_{ZY}(t)J(t)\|_{\rm rev}
 \le \int_0^t\|D_{H(v)-H_{ZY}(v)}(v)\|_{\rm rev}\,\dd v .
\end{equation}
For the integrand we use two identities. With arguments $v$ suppressed on the right, they read
\begin{align*}
 \partial_v(B(t,v)D_O(v))
 &=-\ii B(t,v)\bigl(D_{[O,H_{YX}]}+[O,H-H_{YX}]B\bigr),\\
 D_{PQ}&=P D_Q+D_P B_{YX}^\dagger Q B_{YX}.
\end{align*}
The first follows by the product rule, with
$\partial_v B(t,v)=\ii B(t,v)H(v)$, and the second by inserting the
intermediate term $P B B_{YX}^\dagger Q B_{YX}$. The arbitrary exterior
commutes with $O$ and is absent from $H_{YX}$.

Here are the iteration details. Expand one term meeting $X$ in site products
and split its $D$ by the second identity. The sum of absolute coefficients is
bounded and the new $D$'s concern individual site unitaries. Left prefixes
are products of site unitaries and right suffixes are $YX$ unitaries.
Integrate the first identity from $0$ using $D_O(0)=0$. For a site unitary
only the boundedly many incident terms contribute. Each commutator with
such a term has a site product expansion with total coefficient at most $C$.
The first summand again splits into single-site $D$'s at distance at most
$r_0$ from the previous site. The second summand terminates the iteration
and vanishes unless the site lies within $r_0$ of $Z$.

After $k$ integrations all left propagators have consecutive time intervals.
In a terminated term these intervals together with the final $B(v)$ partition
$[0,t]$. The intervening site products can be moved left as above, and all
right suffixes multiply to a $YX$ unitary. Thus each such norm costs at most
$G_*(t)$. In a continuing term expanding the last $D$ directly costs at
most $2G_*(t)$ by the same argument. The coefficient sum including the
initial splitting is at most $C^{k+1}$ and the ordered simplex has volume
$t^k/k!$. The remainder tends to zero. Termination requires $k\ge1$
and $d\le (k+1)r_0$. Multiplying the series by
$e^{c((k+1)r_0-d)}\ge1$ on those indices gives per initial term
\[
 C G_*(t)\sum_{k\ge1}\frac{(Ct)^k}{k!}e^{c((k+1)r_0-d)}
 \le C G_*(t)t e^{Ct-cd}.
\]
This is the first integral comparison, retaining the actual elapsed time.

Sum over at most $Cn$ initial terms in \eqref{eq:orderedint}. With
$\lambda(v)=Cn v e^{Cv-cd}$ the difference costs at most
$\int_0^t\lambda(v)G_*(v)\,\dd v$. The product approximant has norm at most
one, so taking the supremum gives
$G_*(t)\le1+\int_0^t\lambda(v)G_*(v)\,\dd v$.
Gronwall gives $G_*(t)\le\exp(\int_0^t\lambda)$.
Substitution back into the difference integral bounds it by
$\exp(\int_0^t\lambda)-1$. Taking adjoints proves \eqref{eq:orderr}.
\end{proof}

\Needspace{12\baselineskip}
\begin{lem}[Common first factor]\label{lem:common29}
Let $\gamma=\exp(K+V)$ for Hermitian $V$ supported outside $A^{+60w}$,
allowing scalars. For a sufficiently small fixed $a_0>0$ and
$|u|,|t|\le a_0w$,
\begin{equation}\label{eq:ord29}
 \|Q(u+t)^{-1}\gamma^{(1-2s)\ii t} V_u-L(t)R_u(t)\|_{\rm ord}
 \le P e^{-cw},
\end{equation}
where the unitary factors are
\[
 L(t)=e^{\ii tK_{XY}}e^{-\ii tK_Y},\qquad
 R_u(t)=e^{2\ii s(u+t)K_{YZ}} e^{(1-2s)\ii t(K_{YZ}+V)}e^{-2\ii suK_{YZ}} .
\]
The bound also holds with $V_{u+t}^\dagger$ in place of $Q(u+t)^{-1}$.
\end{lem}
\begin{proof}
Apply Lemma~\ref{lem:ordered29} to the three segments, read right to
left, of $V_{u+t}^\dagger\gamma^{(1-2s)\ii t} V_u$. Absorb signs in the
lists and use absolute durations. Their sum is at most $C a_0w$,
whereas the separation is at least $20w$. First take $a_0$ small and
then $c_0$ large, so that the exponent in \eqref{eq:orderr} is
polynomial times an exponentially small quantity and is less than one.
The restricted times on $XY$ and $Y$ add to
$2s(u+t)+(1-2s)t-2su=t$. This gives the same $L(t)$ for every $u$.
The third restriction is exactly $R_u(t)$. The ordered norm of the full
product is therefore at most $1+P e^{-cw}$. Left multiplication by
$E(u+t)-I$ costs at most its product norm by the observation above,
so \eqref{eq:prod28} finishes the proof.
\end{proof}

\section[Multiplicative recovery]{A multiplicative recovery bound}\label{sec:multi}
A channel that approximately recovers a Gibbs state could make an absolute
error larger than the quantity we want to bound. We compare logarithms.
The far boundary of our strip pairs with an exact channel. On the near
boundary a Gaussian average pays for a change of time by a quadratic term.
Kim's entropy derivative~\cite[Eqs.~(11)--(15) and Proposition 1]{kim} then gives a relative
entropy charge. The next section evaluates that charge at consecutive optima.

\begin{defn}[Block functionals]\label{def:fun19}
In Definition~\ref{def:cutsblock} let $G=e^{-sK}$, $\eta=m/(m+1)$.
For $T\ge0$ and $H>0$ on the block define
\begin{equation}\label{eq:fun19}
 a(T)=\left(\tr (G^{-1}TG^{-1})^\eta\right)^{1/\eta},\quad
 F(H)=\tr (GHG)^{-m},\quad b(H)=F(H)^{-1/m}.
\end{equation}
For a density $r$ put $T(r)=G r^{1+2s}G$, so $a(T(r))=1$.
\end{defn}

\begin{prop}[Multiplicative recovery]\label{prop:multi27}
Fix the volume bound $n\le C_{\rm v}h^q$. Let
\begin{equation}\label{eq:gamma26}
 \gamma=e^{K+V},\qquad \tr\gamma=1,\qquad
 \operatorname{supp}V\subset (A^{+60w})^c,\qquad
 \lVert\log\gamma\rVert\le C_{\rm g}(n+w)^b
\end{equation}
with fixed $b\ge1$. For every block density $r$,
\begin{equation}\label{eq:multi27}
 \log M(r)\ge -\tfrac12(1-2s)D(r\Vert\gamma)-C,\qquad
 M(r)=\max_{\mathcal R\in\mathcal P(A,D_0)}
                  \sqrt{a(\mathcal R(T(r)))} .
\end{equation}
Within this polynomial volume class $C$ is independent of the area of the
cuts, $h$ and the spectrum of $r$. Fix the local bounds and $C_0$, then $q,C_{\rm v}$,
then $b,C_{\rm g}$ (in Lemma~\ref{lem:adj40}, $C_{\rm g}$ depends on $C_0$), then the Taylor exponent $b_1$ below, then $c_0$
sufficiently large, and finally the lower threshold on $h$.
\end{prop}

In this argument $\sigma$ will denote an auxiliary density and
$H(\rho)=-\tr\rho\log\rho$ denotes its entropy for any density $\rho$.
For the proof first take $r$ faithful with
$\lVert\log r\rVert\le C_{\rm r}(n+w)^{b+2}$ for a fixed sufficiently large
$C_{\rm r}$. This restriction is removed at the end. Let
$I=[-a_0w,a_0w]$, $I'=2I$, $k(u)=\pi^{-1/2}e^{-u^2}$,
$\kappa=\int_I k(u)\,\dd u$ and $\dd\mu(u)=k(u)\,\dd u/\kappa$ on $I$. Write
\[
 r(v)=V_v^\dagger r V_v,\quad B_v=r(v)_Y,\quad
 \tau_u=r(u)_{YZ},\quad \sigma^0=\int_{\mathbb R} k(v)r(v)\,\dd v .
\]
We use $c_2>0$ common to \eqref{eq:prod28}, \eqref{eq:ord29} and the
derivative estimates for $Q-V$. Fix $0<\nu<c_2/2$. All subsequent generic
decay rates $c$ are at most $\nu$ and may decrease.

\begin{lem}[Domination on the translated interval]\label{lem:reg30}
There is a density $\sigma$ with polynomial log norm, also for its marginals,
such that for every $v\in I'$,
\begin{equation}\label{eq:reg30}
\begin{gathered}
 \|\sigma-\sigma^0\|_1\le P e^{-\nu w},\qquad
 \sigma^0\le (1+P e^{-\nu w})\sigma,\qquad
 B_v\le P e^{\nu w}\sigma_Y,\\
 \tr_{XZ}[(Q(v)-V_v)^\dagger r(Q(v)-V_v)]
   \le P e^{-(2c_2-\nu)w}\sigma_Y .
\end{gathered}
\end{equation}
\end{lem}
\begin{proof}
Set $N_1(v)=\sqrt r V_v$ and $N_2(v)=e^{c_2w}\sqrt r(Q(v)-V_v)$.
Their Hilbert--Schmidt norms and those of their derivatives are at most $P$.
For either $N$, a vector $x$ has a point $v_0\in I'$ at which
$\|N(v_0)x\|^2$ is at most its mean. Integration and Cauchy--Schwarz give
\[
 \|N(v)x\|^2\le \frac{2}{|I'|}\int_{I'}\|N(t)x\|^2\,\dd t+
                 2|I'|\int_{I'}\|N'(t)x\|^2\,\dd t .
\]
Thus $\Omega=\sum_j\int_{I'}(N_j^\dagger N_j+N_j'{}^\dagger N_j')\,\dd v$
has trace at most $P$ and dominates either square up to a polynomial.
Normalize $\sigma^0+e^{-\nu w}\Omega$ to obtain $\sigma$. Taking partial
traces gives the last two inequalities. A common lower bound $e^{-P}I$
for the translates gives one of the same form for $\sigma$ and its
marginals.
\end{proof}

\subsection{The far boundary pairs with a channel}
For $v=u-\ii z$ define
\begin{equation}\label{eq:strip31}
\begin{aligned}
 F_u(z)&=Q(v)^{-1}\gamma^{(1-2s)z}V_u,\\
 f(z)&=\int_I\tr\!\left[
 \tau_u^{-z}\tr_X\!\left(V_u^\dagger r^{1+2sz}Q(v)\right)
 \sigma_Y^{z-1}\sigma_{XY}^{1-z} F_u(z)\right]\dd\mu(u).
\end{aligned}
\end{equation}
The outer trace restores all omitted identities. These functions are analytic,
with norms or absolute values bounded by $\exp(P)$ on $|\Re z|\le1$.
Indeed each exponential splits into a unitary and a factor of log norm
at most $P$, and dimension factors cost at most $\exp(Cn)$.

\begin{lem}[Exact pairing]\label{lem:far32}
For every real $t$, $|f(1/2+\ii t)|\le M(r)$.
\end{lem}
\begin{proof}
At $z=1/2+\ii t$ we have $Q(v)=G U$ with
$U=\mathcal U(-2\ii s(u+t))$ unitary. For an orthonormal basis of $X$
write $J_a=\langle a|_X\otimes I$. Put
\[
 L_{ab}=\sigma_{XY}^{1-\bar z}\sigma_Y^{\bar z-1}J_b^\dagger J_a .
\]
Summing the input over $a$ traces out $X$. In $\sum_b L_{ab}^\dagger L_{ab}$
the middle powers combine into $\sigma_{XY}$, whose $X$ trace is $\sigma_Y$.
The two powers of $\sigma_Y$ cancel it, leaving $J_a^\dagger J_a$.
Thus $U L_{ab}U^\dagger$ are Kraus operators of a channel
$\mathcal R_{u,t}\in\mathcal P(A,D_0)$ by Lemma~\ref{lem:circuit}.
Form the rows $D,C$ with~entries
\[
 D_{ab}=G^{-1}U L_{ab}U^\dagger G r^{1/2+s},\qquad
 C_{ab}=V_u J_b^\dagger\tau_u^{-z}J_a V_u^\dagger r^{1/2+2s\ii t}.
\]
The integrand in \eqref{eq:strip31} equals
$\sum_{a,b}\tr D_{ab}^\dagger\gamma^{(1-2s)z}C_{ab}$.
Indeed cycling the powers of $r$ together leaves
$J_a V_u^\dagger r^{1+2sz} G U J_a^\dagger$ inside the sum over $a$.
The sum over $b$ inserts the identity on $X$, and
$U^\dagger G^{-1}=Q(v)^{-1}$. In $CC^\dagger$ the sum over $a$ gives
$\tau_u$ between $\tau_u^{-z}$ and $\tau_u^{-\bar z}$, so $CC^\dagger=I$.
Also $DD^\dagger=G^{-1}\mathcal R_{u,t}(T(r))G^{-1}$.
Consequently
\[
 \|D\|_{2\eta}=\sqrt{a(\mathcal R_{u,t}(T(r)))},\qquad
 \|\gamma^{(1-2s)z} C\|_{1/(1/2-s)}=(\tr\gamma)^{1/2-s}=1 .
\]
Since $1/(2\eta)=1/2+s$, Schatten H\"older followed by averaging proves the
claim without any additive error.
\end{proof}

\subsection{Translation costs a quadratic term on the near boundary}
In \eqref{eq:strip31} replace $Q(u+t)$ in the partial trace by $V_{u+t}$
and $F_u(\ii t)$ by $L(t)R_u(t)$ of Lemma~\ref{lem:common29}. Call the result
$g(\ii t)$. Substituting $t=-\ii z$ in the exponential formulas defines an
analytic $g(z)$ with the same crude $\exp(P)$ bound.

\begin{lem}[Gaussian comparison]\label{lem:near36}
For $|t|\le a_0w$,
\begin{equation}\label{eq:near36}
 |f(\ii t)-g(\ii t)|\le P e^{-cw},\qquad |g(\ii t)|\le(1+P e^{-cw})e^{t^2}.
\end{equation}
\end{lem}
\begin{proof}
For contractions $L,R$ on $XY,YZ$ put
$P_L=\tr_X(\sigma_{XY}^{1-\ii t}L)$ and $T_L=\sigma_Y^{\ii t-1}P_L$. Then
\begin{equation}\label{eq:cois33}
 \tr \sigma_Y T_LT_L^\dagger=\|\sigma_Y^{-1/2}P_L\|_2^2\le1.
\end{equation}
Indeed the adjoint of $B\mapsto\sigma_Y^{-1/2}\tr_X(\sqrt{\sigma_{XY}}B)$
sends $H$ to $\sqrt{\sigma_{XY}}\sigma_Y^{-1/2}H$, a Hilbert--Schmidt
isometry by partial trace. Apply the map to $\sigma_{XY}^{1/2-\ii t}L$.
With $Q_*$ in the partial trace and $LR$ as last factor, the absolute
integrand is
\begin{equation}\label{eq:pair34}
 \left|\tr r^{1+2s\ii t} Q_* T_L R\tau_u^{-\ii t}V_u^\dagger\right|
 \le \left(\tr B_* T_L T_L^\dagger\right)^{1/2},\qquad
 B_*=\tr_{XZ} Q_*^\dagger r Q_* .
\end{equation}
Here we traced out $X$ in $\sigma_{XY}^{1-\ii t}L$ and undid the other
partial trace. Split $r^{1+2s\ii t}$ into two half powers with the imaginary
power on one side and use Hilbert--Schmidt Cauchy--Schwarz.

The estimates extend to sums by the ordered norm. Replacing $Q$ by $V$
costs at most $P e^{-(c_2-\nu/2)w}\|F_u(\ii t)\|_{\rm ord}$ by
\eqref{eq:reg30} and \eqref{eq:cois33}, with the norm at most
$1+P e^{-c_2w}$. The second change costs at most $P e^{\nu w/2}$
times the error in \eqref{eq:ord29}. This proves the first bound.
For the second, $T=T_{L(t)}$ is independent of $u$. Set $v=u+t$
and apply scalar Cauchy--Schwarz after extending the nonnegative integrals,
\[
 |g(\ii t)|\le \kappa^{-1}
 \left(\int_{\mathbb R}\frac{k(v-t)^2}{k(v)}\,\dd v\right)^{1/2}
 \left(\tr\sigma^0_Y TT^\dagger\right)^{1/2}.
\]
Completing the square gives $e^{2t^2}$ for the integral. Now use
\eqref{eq:reg30}, \eqref{eq:cois33} and the Gaussian tail.
\end{proof}

\subsection{The entropy derivative controls the logarithm}
\begin{lem}[First variation of the strip]\label{lem:entropy39}
We have $f(0)=1+O(P e^{-cw})$ and
\begin{equation}\label{eq:entropy39}
 \Re f'(0)\ge -(1-2s)D(r\Vert\gamma)-P e^{-cw}.
\end{equation}
On a disk about zero of inverse polynomial radius, $P$ bounds the first two derivatives of $f$ and~$g$.
\end{lem}
\begin{proof}
By \eqref{eq:near36} the functions are bounded by a constant on the
imaginary segment $|t|\le1$. On $0\le x\le1/2$, $|y|\le1$ the log modulus
at $z=x+\ii y$ is majorized by a constant plus $CP(3x+y^2-x^2)$. This is
harmonic and dominates the crude bound on the three outer sides. Reflect
for the left half. The functions are therefore bounded by a constant on
a disk of radius $1/(CP)$, and Cauchy's formula on a smaller disk proves
the derivative assertion. Taking an imaginary difference quotient in
\eqref{eq:near36} with step $e^{-cw/2}$ gives
$f'(0)=g'(0)+O(P e^{-c'w})$ for some $c'>0$. At zero the $X$ trace of
$\sigma_{XY}$ cancels $\sigma_Y^{-1}$ and $\tr\tau_u=1$, so $g(0)=1$.

The derivatives of $L(-\ii z),R_u(-\ii z)$ at zero are
\[
 B_L=K_{XY}-K_Y,\qquad B_R(u)=K_{YZ}+(1-2s)e^{2\ii suK_{YZ}}V e^{-2\ii suK_{YZ}} .
\]
By the version of \eqref{eq:ord29} with $V_{u+t}^\dagger$,
\begin{equation}\label{eq:gener37}
 B_L+B_R(u)=V_u^\dagger(2sK+(1-2s)\log\gamma)V_u+O(P e^{-cw}).
\end{equation}
Indeed take a real difference quotient at $t=0$ and divide by $\ii$.
Both sides before differentiation have second derivative bounded by $P$
on the real line since $\|V\|\le P$, so the same exponential step works.
In particular $K_{XY}-K_Y+K_{YZ}=K$ because no term meets both ends.

Write $\bar r=\int_I r(u)\,\dd\mu(u)$, $A_0=\sigma_Y$, $B_0=\bar r_Y$.
Equation~\eqref{eq:reg30} and the omitted Gaussian tail give
$\|\bar r-\sigma\|_1\le\delta$ and $B_0\le(1+\delta)A_0$ for
$\delta=P e^{-cw}$. If $T=\tr_X(\sigma_{XY}B)$ for $B$ on $XY$, then
\begin{equation}\label{eq:cancel38}
 |\tr B_0 A_0^{-1}T-\tr T|\le\sqrt{\delta}\,\|B\|.
\end{equation}
Indeed $J=A_0^{-1/2}B_0 A_0^{-1/2}$ has $\tr A_0J=1$ and
$J^2\le(1+\delta)J$. Thus $\|\sqrt{A_0}(J-I)\|_2^2\le\delta$.
Pair this matrix with $A_0^{-1/2}T$ and use \eqref{eq:cois33} at $t=0$.

We can now differentiate $g$ under the integral. The derivative of
$\tau_u^{-z}$ contributes $\int_I H(\tau_u)\,\dd\mu$. Differentiating
$r^{1+2sz}V_{u-\ii z}$ gives $-2sH(r)-2s\tr rK$ after tracing, since
$V_{u-\ii z}=V_u e^{-2szK}$. The two powers of $\sigma$ give
\[
 \tr B_0\log A_0-\tr B_0 A_0^{-1}\tr_X(\sigma_{XY}\log\sigma_{XY})
 =H(\sigma_{XY})-H(\sigma_Y)+O(P e^{-cw})
\]
by \eqref{eq:cancel38} and trace continuity against $\log A_0$.
The right derivative contributes $\int_I\tr r(u)B_R(u)\,\dd\mu$ exactly.
The left derivative gives $\tr B_0 A_0^{-1}\tr_X(\sigma_{XY}B_L)$,
which equals $\tr\bar r B_L$ within $P e^{-cw}$ by \eqref{eq:cancel38}.
Their sum is $2s\tr rK+(1-2s)\tr r\log\gamma$ to this accuracy by
\eqref{eq:gener37}.

Finally conditional entropy is concave by strong subadditivity with a
classical mixing register. Continuity extends this to the integral and
bounds the error in replacing $\sigma$ by $\bar r$, since the log dimension
is $O(n)$. Thus
\begin{align*}
 H(X\mid Y)_\sigma+\int_I H(\tau_u)\,\dd\mu
 &\ge \int_I [H(X\mid Y)_{r(u)}+H(YZ)_{r(u)}]\,\dd\mu-P e^{-cw}\\
 &\ge H(r)-P e^{-cw}.
\end{align*}
The last inequality is strong subadditivity on each translate.
The two explicit energy terms cancel, giving \eqref{eq:entropy39}.
\end{proof}

\begin{proof}[Proof of Proposition~\ref{prop:multi27}]
Apply harmonic majorization to $\log|f|$ at $0<\xi<1/4$ in the strip
of width $1/2$. One can first use $\log(|f|+\epsilon)$ and let
$\epsilon\downarrow0$. The far boundary has mass $2\xi$. The near
boundary density, obtained by mapping the strip to a half-plane by
$e^{2\pi\ii z}$, is
\[
 \frac{\sin(2\pi\xi)}{\cosh(2\pi t)-\cos(2\pi\xi)}.
\]
It is at most $C\xi/(\xi^2+t^2)$ for $|t|\le1$ and
$C\xi e^{-2\pi |t|}$ elsewhere. Its second moment is $O(\xi)$ and the
mass beyond $a_0w$ is $O(\xi e^{-cw})$. On the central interval
\eqref{eq:near36} bounds the near log modulus by $t^2+P e^{-cw}$.
Use the crude bound $P$ elsewhere and Lemma~\ref{lem:far32} on the far
side. Taylor expansion on the disk of Lemma~\ref{lem:entropy39} supplies
the other inequality,
\begin{align*}
 \log|f(\xi)|&\le 2\xi\log M(r)+C\xi+P e^{-cw},\\
 \log|f(\xi)|&\ge -\xi(1-2s)D(r\Vert\gamma)-P\xi^2-P e^{-cw}.
\end{align*}
For the lower estimate take $\xi$ small enough for $|f(\xi)-1|\le1/2$
and use $\log|1+x|\ge\Re x-C|x|^2$ there.
Choose $b_1$ large so $\xi=(n+w)^{-b_1}$ meets the disk conditions and
$P\xi\le1$. Next choose $c_0$ so that $P e^{-cw}/\xi\le1$ for large $h$.
This is possible because $n\le C_{\rm v}h^q$ and $w=\lceil c_0\ell\rceil$.
Division by $2\xi$ proves \eqref{eq:multi27} under the preliminary log bound.

For general $r$ use $r'=(1-\delta)r+\delta I/d$ with block dimension $d$,
$\delta=\exp[-C_1(n+w)^{b+2}]$ and fixed $C_1$. This specifies the
preliminary constant $C_{\rm r}$ before $b_1$ is chosen. Entropy continuity
and \eqref{eq:gamma26} change $D$ by at most $P\sqrt\delta$.
For any channel with Kraus operators $K_j$ the row with entries
$G^{-1}K_j G r^{1/2+s}$ has $2\eta$-norm $\sqrt{a(\mathcal R(T(r)))}$.
Trace preservation bounds the Hilbert--Schmidt norm of the row difference by
\[
 \|G^{-1}\|\|G\|\,\|(r')^{1/2+s}-r^{1/2+s}\|_2
 \le \|G^{-1}\|\|G\|\sqrt{d\delta}.
\]
The densities commute and each scalar power changes by at most
$\sqrt\delta$. Row rank is at most $d$, so the difference in $2\eta$-norm
is at most $e^{Cn}\sqrt\delta$, also after taking maxima.
As $D(r'\Vert\gamma)\le C_{\rm g}(n+w)^b$, this is less than half
the lower bound for $M(r')$ for large $w$. Absorbing $\log 2$ and the
entropy error proves the result.
\end{proof}

\addtocontents{toc}{\protect\columnbreak}
\section[The logarithmic recursion]{A logarithmic recursion on nested cores}\label{sec:logrec}
Here $H$ denotes a positive test matrix, $K$ the signed interaction list.
We now choose the comparison state in Proposition~\ref{prop:multi27}.
The first variation at one optimum controls an inverse moment of the next.
A local evolution estimate then converts this moment into a bound on the
relative entropy. This gives a contraction for the logarithm of the loss.

\begin{lem}[Reverse H\"older and the channel test]\label{lem:dual20}
For the functionals in \eqref{eq:fun19},
\[
 b(H)=\inf_{a(T)\ge1}\tr TH,\qquad
 a(T)=\inf_{b(H)\ge1}\tr TH .
\]
For $D_0=AB$ and remaining sites $C$, the following tests with $\Lambda\ge1$
are equivalent. In each, $\mathcal R=(\Phi\otimes\id_C)\tr_A$ for some
channel $\Phi:B\to AB$ that may depend on the argument.
\begin{align}
 &\text{For every }T\ge0\text{ some }\mathcal R\text{ gives }
 a(\mathcal R(T))\ge \Lambda^{-1}a(T). \label{eq:dual19}\\
 &\text{For every }H>0\text{ some }\mathcal R\text{ gives }
 F(\mathcal R^* H)\le \Lambda^m F(H). \label{eq:dual20}
\end{align}
\end{lem}
\begin{proof}
Absorb the weights into $G^{-1}TG^{-1}$ and $GHG$. On positive scalars,
H\"older applied to $\sum_j (x_j y_j)^\eta y_j^{-\eta}$ gives
\[
 \sum_j x_j y_j\ge
  \left(\sum_j x_j^\eta\right)^{1/\eta}
  \left(\sum_j y_j^{-m}\right)^{-1/m}.
\]
Equality has $x_j$ proportional to $y_j^{-m-1}$. In the eigenbasis
of either factor taking the diagonal of the other preserves the pairing
and relaxes its constraint by scalar Jensen for powers $\eta$ and $-m$.
Choosing commuting factors gives equality, by a positive limit for singular
$T$. In particular both functionals are concave.

Fix $H$ and suppose \eqref{eq:dual19}. For each $T$ with $a(T)\ge1$
some channel gives $\tr H\mathcal R(T)\ge b(H)/\Lambda$.
For any finite list of these $T$ the compact convex set of channel value
vectors meets the orthant above that target. Otherwise strict separation
from the orthant, with a nonnegative normal normalized to sum one, contradicts
the bound for that convex combination of inputs. Compactness of the channels
gives simultaneous attainment by the finite intersection property.
Taking the infimum gives \eqref{eq:dual20}. Conversely fix $T$, use
\eqref{eq:dual20} for $H$ in the convex set $b(H)\ge1$, and repeat
the separation with target $a(T)/\Lambda$. The second infimum gives
\eqref{eq:dual19}.
\end{proof}

\begin{defn}[Nested optima]\label{def:opt}
Take $k_0=\lceil C_3 p\ell\rceil$, $W=100k_0w$, $A_i=A^{+100iw}$
for $0\le i\le k_0$, and the common domain $D_0=A^{+W}$. Choose $C_3$
from the fixed volume bound so $k_0\ge(m+1)\log(Cn)$, with $C$ large
enough for the endpoint below. For $H>0$ put
\[
 \mathcal P_i=\mathcal P(A_i,D_0),\qquad
 f_i=\max_{\mathcal R\in\mathcal P_i} b(\mathcal R^*H),\qquad
 y_i=\log(b(H)/f_i).
\]
The maxima are positive by unitality of the adjoints and compactness.
The $f_i$ decrease weakly by inclusion. For maximizers $\mathcal R_i$ set
\[
 D_i=\mathcal R_i^*H/f_i,\qquad r_i=(G D_i G)^{-m},\qquad T_i=T(r_i).
\]
\end{defn}

\begin{lem}[First variation]\label{lem:firstopt}
The $r_i$ are densities, $a(T_i)=\tr D_iT_i=1$, and
\[
 \tr H\mathcal R(T_i)\le f_i\quad(\mathcal R\in\mathcal P_i),\qquad
 \tr D_{i+1}T_i\le f_i/f_{i+1}\quad(i<k_0).
\]
\end{lem}
\begin{proof}
Homogeneity gives $b(D_i)=1$, hence $\tr r_i=1$. Use
$G D_i G=r_i^{-1/m}$ for the other normalizations.
The differential of $b$ at $H'$ in direction $Z$ is
$F(H')^{-1/m-1}\tr (GH'G)^{-m-1}GZG$. At $H'=f_iD_i$
this is $\tr T_i Z$. The derivative toward $\mathcal R^*H$ is
nonpositive by convexity of the feasible set and maximality.
Take $\mathcal R=\mathcal R_{i+1}$ for the last inequality.
\end{proof}

\subsection{The logarithm is local in the interior}
\begin{lem}[Local evolutions on an induced block]\label{lem:block40}
Let $K$ be an internal list and $Y_0\ge0$ any matrix avoiding a core $P_0$.
Assume $B=e^{sK}Y_0 e^{sK}>0$ and $\lVert\log B\rVert\le C(n+w)$.
For a site unitary $O$ at depth greater than $3w$ in $P_0$,
\[
 \lVert\operatorname{Ad}_{B^{\ii t}e^{-2\ii stK}}O-O\rVert
 \le P e^{-cw}\qquad(|t|\le1).
\]
\end{lem}
\begin{proof}
We give the finite-block argument for the sign used here. Let $K_b$
be the restriction to the ball of radius $w$ at the site, and $K_d$
the list after deleting the terms crossing that ball. For $0\le\Re z\le1/2$
set
\[
 L(z)=\operatorname{Ad}_{B^z e^{-sK} e^{(1-2z)sK_b}}O .
\]
On the far edge $L$ is unitary. Indeed $B^{1/2}e^{-sK}$ is a unitary
times $\sqrt{Y_0}$ by polar decomposition and $Y_0$ misses the ball.
On the near edge
\[
 L(\ii t)=\operatorname{Ad}_{B^{\ii t}R}O_b(t),\qquad
 R=e^{-sK}e^{sK_d},\qquad O_b(t)=\operatorname{Ad}_{e^{-2\ii stK_b}}O .
\]
The detached exterior cancels. The left generator of
$R(x)=e^{-xK}e^{xK_d}$ is
\[
 J(x)=-\operatorname{Ad}_{e^{-xK}}(K-K_d).
\]
Lemma~\ref{lem:prodcomplex} on each crossing term gives $\|J(x)\|\le Cw^D$
for $0\le x\le s$. Thus $\|R(x)^{\pm1}\|\le C$ since $sw^D$ is bounded.

For $|t|\le w$, truncate both the full and ball evolutions of $O$ and
each summand of $J(x)$ after $\lfloor w/(5r_0)\rfloor$ commutators.
The series estimate in Lemma~\ref{lem:prodcomplex} gives tails $Ce^{-cw}$
per term since $2sw\to0$. The first two truncations agree and their
support misses every truncated crossing term. Hence
$\|[J(x),O_b(t)]\|\le Cw^D e^{-cw}$. Differentiating
$[R(x),O_b(t)]$ gives $J(x)[R(x),O_b(t)]+[J(x),O_b(t)]R(x)$.
Integration and the tail bounds give
\begin{equation}\label{eq:nearblock}
 \lVert\operatorname{Ad}_R O_b(t)-\operatorname{Ad}_{e^{-2\ii stK}}O\rVert
 \le Ce^{-cw}.
\end{equation}
The argument also holds for $O^\dagger$.

The log norms of $L$ and its inverse are bounded above by a constant on
both edges and by $Ce^{-cw}$ for $|\Im z|\le w$ there.
The harmonic function $\Re(C'e^{-c'w}\cos(z-1/4))$ majorizes these
bounds for $0<c'<\min(c,1)$ and sufficiently large $C'$.
Apply the maximum principle to scalar pairings divided by the exponential
of the analytic majorant on expanding rectangles. At each fixed block size
the strip norms are finite and bounded independently of imaginary part.
Thus for $|\Im z|\le2$ the two log norms are at most
$\epsilon=Ce^{-c'w}$. On an interior circle of radius $a$ around $z$ in
this rectangle the mean of $\|L(\cdot)v\|^2$ for unit $v$ is at least
$\|L(z)v\|^2+a^2\|L'(z)v\|^2$ by its Taylor series. The inverse bound gives
$\|L(z)v\|\ge e^{-\epsilon}$, hence $\|L'(z)\|\le C\sqrt\epsilon/a$.

Join $d$ to $d+\ii t$ through the line of real part $1/4$, with
$d=e^{-w}$. Radii half the distance to the nearer vertical boundary
bound the variation by $C\sqrt\epsilon(1+\log(1/d))$. For the two
segments of length $d$ at heights $0,t$, use
\[
 L(x+\ii t)=\operatorname{Ad}_{B^{\ii t}B^x R e^{-2xsK_b}} O_b(t).
\]
This follows by commuting the detached exterior past the ball.
For $0\le x\le d$, $d\lVert\log B\rVert\le1$ for large $c_0$,
$\|R^{\pm1}\|\le C$ and $s\|K_b\|\le C$. The conjugating product
and its inverse are bounded. Differentiating them inserts $\log B$
or $-2sK_b$, costing at most $P$. Hence the variation on these two
segments is at most $Pd$.
Thus $L(\ii t)$ and $L(0)$ agree up to $P e^{-cw}$.
Apply \eqref{eq:nearblock} at both endpoints. Only the ambient ball
volume and incidence bounds entered the proof.
\end{proof}

\begin{lem}[Entropy at adjacent optima]\label{lem:adj40}
For $i<k_0$ there is a density $\gamma$ as in \eqref{eq:gamma26} with
core $A_i$ such that, with $x=f_i/f_{i+1}$,
\begin{equation}\label{eq:adj40}
 D(r_i\Vert\gamma)\le m\log x+1 .
\end{equation}
\end{lem}
\begin{proof}
Write $j=i+1$ and $\delta=e^{-C_4(n+w)}$. Set
\[
 d_0=\|G^{-1}(D_j^{-1}+\delta I)G^{-1}\|_m,\quad
 \bar D=d_0(D_j^{-1}+\delta I)^{-1},\quad
 B=G^{-1}\bar D^{-1}G^{-1},\quad \bar r=B^m.
\]
Since $\|r_j^{1/m}\|_m=1$,
$1\le d_0\le1+\delta e^{2s\|K\|}(\dim\mathcal H)^{1/m}
\le1+e^{-c(n+w)}$ for large $C_4$. We have $\tr\bar r=1$,
$\|B\|\le1$ and $B\ge\delta d_0^{-1}e^{-2s\|K\|}I$, giving
$\lVert\log B\rVert\le C(n+w)$. The matrix $\bar D$ still avoids $A_j$.
Since $\bar D\le d_0D_j$, Lemma~\ref{lem:firstopt} gives
\[
 \tr\bar r^{-2s}r_i^{1+2s}=\tr\bar D T_i\le d_0 x .
\]
The function $t\mapsto\log\tr\bar r^{1-t}r_i^t$ is convex by expansion
in the two eigenbases as a log sum of exponentials with nonnegative
weights. Its value at one is zero and its derivative there is
$D(r_i\Vert\bar r)$. The secant to $1+1/m$ gives
$D(r_i\Vert\bar r)\le m\log(d_0 x)$.

Apply Lemma~\ref{lem:block40} with $Y_0=\bar D^{-1}$, $P_0=A_j$.
Every site of $A_i^{+60w}$ has depth at least $40w$ by the triangle
inequality. The second derivative of the conjugation on the real axis is
bounded by $C(\lVert\log B\rVert+2s\|K\|)^2$. A quotient at time $e^{-cw/2}$
therefore bounds $\|[\log B-2sK,O]\|$ by $P e^{-cw/2}$.
Multiplying by $m$ uses $2sm=1$. Twirl $\log\bar r-K$ successively
over the sites of $A_i^{+60w}$ and call the result $V_0$.
The twirls commute and are contractive, so telescoping costs at most
$n$ times the last commutator bound including the factor $m$.
Thus $\lVert\log\bar r-K-V_0\rVert\le P e^{-cw}$ with reduced rate.
The log trace exponential is one-Lipschitz in operator norm by eigenvalue
comparison. Subtracting $\log\tr e^{K+V_0}$ from $V_0$ gives $V$ with
$\lVert\log\bar r-\log\gamma\rVert\le P e^{-cw}$ and
$\lVert\log\gamma\rVert\le Cm(n+w)+1$, so $b=D+1$ suffices in \eqref{eq:gamma26}.
Taking expectation in $r_i$ and absorbing $m\log d_0+P e^{-cw}$ into one
proves \eqref{eq:adj40}.
\end{proof}

\begin{prop}[Uniform block test]\label{prop:recursion}
For $D_0=A^{+W}$, \eqref{eq:dual20} holds with a fixed $\Lambda$ for
either sign of the list.
\end{prop}
\begin{proof}
For $i<k_0$, $A_i^{+100w}\subset D_0$. For each $\mathcal R\in\mathcal P_i$,
Lemmas~\ref{lem:firstopt} and \ref{lem:dual20} give
\mbox{$f_i\ge\tr H\mathcal R(T_i)\ge b(H)a(\mathcal R(T_i))$}.
Maximize and apply \eqref{eq:multi27} and \eqref{eq:adj40}. Since $x\ge1$,
\[
 y_i\le C+m\log x=C+m(y_{i+1}-y_i),\qquad
 y_i\le\frac C{m+1}+\frac m{m+1}y_{i+1}.
\]
At the endpoint full depolarization on $D_0$ is allowed. Its adjoint
averages unitary conjugations, and $b$ is concave. Comparing
$\|G^{-1}H^{-1}G^{-1}\|_m$ with $\|H^{-1}\|_m$ in both directions
costs $e^{2s\|K\|}$ each way. Every conjugate therefore has value at
least $e^{-4s\|K\|} b(H)$. Thus $y_{k_0}\le4s\|K\|\le Cn$.
Since $k_0\ge(m+1)\log(Cn)$,
\[
 y_0\le C+(m/(m+1))^{k_0} Cn\le C+1 .
\]
Exponentiating gives \eqref{eq:dual20} with $\Lambda=e^{C+1}$.
The argument allows repeated cores when an enlargement fills the block.
\end{proof}

\section[Cutting a broad shell]{The cost of cutting a shell in higher dimensions}\label{sec:broad}
\begin{figure}[ht]
\centering
\begin{tikzpicture}[font=\small,x=.92cm,y=.9cm,
 twirl/.style={draw=rust,fill=rust!30,postaction={pattern=north east lines,pattern color=rust}}]
 \fill[ink!8] (0,0) rectangle (5.2,3.6);
 \fill[white] (.62,.62) rectangle (4.58,2.98);
 \begin{scope}[even odd rule]
  \clip (0,0) rectangle (5.2,3.6) (.62,.62) rectangle (4.58,2.98);
  \foreach \a in {0,4.25} \foreach \b in {0,2.65}{
   \filldraw[twirl] (\a,\b) rectangle ++(.95,.95);}
 \end{scope}
 \draw (0,0) rectangle (5.2,3.6);
 \draw (.62,.62) rectangle (4.58,2.98);
 \node at (2.6,1.8) {interior};
 \node at (2.6,3.28) {face};
 \node at (2.6,-.45) {Two short coordinates at a ridge};
 \draw[flow] (5.38,1.8)--(5.96,1.8);
 \begin{scope}[shift={(6.5,0)}]
 \foreach \a in {0,4.25}{
  \fill[ink!4] (\a-.38,1.12) rectangle ++(3.41,1.36);
  \fill[sea!14] (\a-.13,1.37) rectangle ++(2.91,.86);
  \fill[ink!16] (\a,1.5) rectangle ++(2.65,.60);}
 \filldraw[twirl] (2.65,1.5) rectangle (4.25,2.1);
 \foreach \a in {0,4.25}{
  \draw[dashed] (\a-.38,1.12) rectangle ++(3.41,1.36);
  \draw[sea!80!black] (\a-.13,1.37) rectangle ++(2.91,.86);
  \draw[ink!70] (\a,1.5) rectangle ++(2.65,.60);
  \node at (\a+1.325,1.8) {child};}
 \node at (3.45,3.25) {central seam};
 \draw[->] (3.45,2.96)--(3.45,2.19);
 \node at (1.32,.55) {$3W$ block (dashed)};
 \draw[->] (1.32,.78)--(1.32,1.06);
 \node at (5.57,.55) {$W$ enlargement (solid)};
 \draw[->] (5.57,.78)--(5.57,1.32);
 \node at (3.45,-.45) {A transverse split of one face};
 \end{scope}
\end{tikzpicture}
\caption{Cross-sections of the two splits. Hatching marks what is twirled:
on the left the parts of the shell at its ridges, and on the right the central
seam. The seam spans the whole gap between the children, including the parts
inside their enlarged blocks. Each child has a dashed outer $3W$ block and a
solid inner $W$ enlargement. The outer blocks are isolated together, and the
recursion continues on the inner enlargements.}\label{fig:widesplit}
\end{figure}
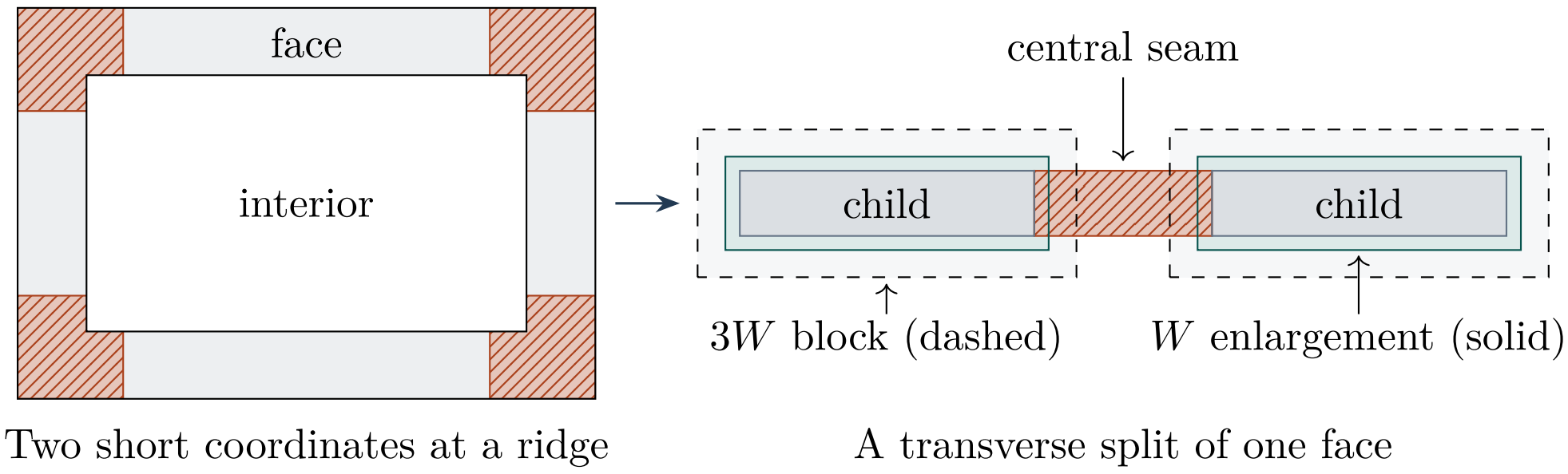

We pass from a channel chosen for each positive test to a single linear
map on all matrices. We then isolate disjoint blocks by changing the
weight away from their cores. The resulting recursion charges a cut
through the shell at each scale. Only the matrix estimate uses the
larger buffer $W$. Figure~\ref{fig:widesplit} shows how the block
supports and seams fit together.

\begin{lem}[Removing an idle system]\label{lem:partial22}
For a density $r$ on a block and an idle system, block marginal $r_b$
and operators $W_j$ on the block,
\begin{equation}\label{eq:partial22}
 \left\|\sum_j W_j^\dagger r^{1/m} W_j\right\|_m
 \le\left\|\sum_j W_j^\dagger r_b^{1/m} W_j\right\|_m.
\end{equation}
\end{lem}
\begin{proof}
Let $z=1/m$ and pair the left sum with $\xi^{1-z}$ for a joint density
$\xi$. First use faithful densities. The map
$J:X\xi_b^{1/2}\mapsto(X\otimes I)\xi^{1/2}$ is a Hilbert--Schmidt
isometry. The positive operator $\Delta:Y\mapsto rY\xi^{-1}$ compresses
to $Y\mapsto r_bY\xi_b^{-1}$, since the pairing on $X\xi_b^{1/2},Z\xi_b^{1/2}$
is $\tr X^\dagger r_b Z$. For $0<z<1$,
$J^\dagger\Delta^z J\le(J^\dagger\Delta J)^z$. Indeed the upper left
block of $(\Delta+tI)^{-1}$ dominates $(J^\dagger\Delta J+tI)^{-1}$ by the Schur complement. Subtract $t$ times
this inequality from identity and integrate against
$(\sin\pi z/\pi)t^{z-1}\,\dd t$. Evaluation on $W_j\xi_b^{1/2}$ gives
\[
 \tr \xi^{1-z}W_j^\dagger r^zW_j
 \le\tr\xi_b^{1-z}W_j^\dagger r_b^zW_j.
\]
Sum and use Schatten duality. Continuity removes faithfulness.
\end{proof}

\begin{prop}[A uniform map on an isolated block]\label{prop:amp21}
Let $K_{\rm phys}$ be the internal physical list on a block of the
specified polynomial size. With $D_0=AB=A^{+W}$ and remainder $C$,
there is a linear map $\Pi$ acting on the block, with output avoiding $A$
and fixing all matrices avoiding $AB$, such that on every extension by
an idle system,
\begin{equation}\label{eq:amp21}
 n_{K_{\rm phys}}(\Pi V)\le \sqrt{\Lambda}\,n_{K_{\rm phys}}(V).
\end{equation}
\end{prop}
\begin{proof}
Write $G=e^{-sK_{\rm phys}}$. Apply Proposition~\ref{prop:recursion}
to $-K_{\rm phys}$, so the test weight is $G^{-1}$ and the comparison
state in \eqref{eq:gamma26} and \eqref{eq:adj40} is
$\exp(-K_{\rm phys}+V_{\rm out})$, with the physical Gibbs sign.
Thus $F(H)=\tr(G^{-1}HG^{-1})^{-m}$ here.

First choose the map for one nonzero $V$. Normalize $M=VG$ to $p$-norm
one, put $r=|M|^p$, and assume $r_b>0$. Then $H=G r_b^{-1/m}G$
has $F(H)=1$. Let $L_\mu:B\to AB$ be Kraus operators of the channel
$\Phi$ in \eqref{eq:dual20}, extended through $C$. Set
\[
 D'=\sum_\mu L_\mu^\dagger H L_\mu,\qquad
 R_\mu=H L_\mu(D')^{-1},\qquad
 \Pi_V(Z)=I_A\otimes\sum_\mu L_\mu^\dagger Z R_\mu .
\]
Here $\sum_\mu L_\mu^\dagger R_\mu=I_{BC}$ and
$\sum_\mu R_\mu^\dagger H^{-1}R_\mu=(D')^{-1}$.
The left factors commute through matrices on $C$ and the idle system,
so the map fixes the required algebra even though the right factors
can act throughout the block.

For $J_a=\langle a|_A\otimes I_{BC}$ set
$L'_j=L_\mu J_a$, $R'_j=R_\mu J_a$, $j=(\mu,a)$ and
$W_j=G^{-1}R'_j G$. The row of adjoints of $L'_j$ is contractive
since $\sum_j(L'_j)^\dagger L'_j=I$. Multiply the column of $MW_j$
by this row and use $M^\dagger M=r^{1/m}$ to get
\begin{align*}
 n_{K_{\rm phys}}(\Pi_V V)^2
 &\le \left\|\sum_j W_j^\dagger r^{1/m}W_j\right\|_m
 \le \left\|\sum_j W_j^\dagger r_b^{1/m}W_j\right\|_m\\
 &=\|G(I_A\otimes(D')^{-1})G\|_m
 =F(I_A\otimes D')^{1/m}\le\Lambda .
\end{align*}
The second inequality is Lemma~\ref{lem:partial22}. If $r_b$ is singular,
use $r_b+\delta I$ in $H$. Operator monotonicity of the power $1/m$
bounds the last expression by $\Lambda(1+\delta\dim\mathcal H_b)^{1/m}$.
Allowed outputs on this $V$ form a closed affine image in finite dimensions.
A bounded subsequence of outputs converges there as $\delta\downarrow0$.

For a finite list of unit inputs $V_j$ with arbitrary idle systems,
pad them by zeros and take the direct sum $\bigoplus_j t_j^{1/p}V_j$
on a further classical register, for any probability vector $t$.
Its norm is one. The preceding argument gives a block map with
$\sum_j t_j n_{K_{\rm phys}}(\Pi V_j)^p\le\Lambda^{p/2}$.
The upward closure of the vectors of these powers is convex since the
constraints are affine and the costs convex. If it missed the open box
with each coordinate below $(\sqrt\Lambda+\epsilon)^p$, a separating
normal would be nonnegative and could be normalized to a contradicting
probability vector. Include a fixed normalized basis of the block algebra
in every list. Its bounds for $\epsilon\le1$ restrict the maps to a
compact set. The finite intersection property, including all
$\epsilon>0$, now gives one map for every input and idle system.
\end{proof}

\subsection{The blocks can be detached before the maps are applied}
\begin{lem}[Local change of weight]\label{lem:remote}
Suppose two lists $K,H$ agree on every term meeting $U^{+b}$.
For sufficiently small $s$ there is an invertible right multiplier $R_0$
avoiding $U$ such that
\[
 e^{-\epsilon}n_K(V)\le n_H(VR_0)\le e^\epsilon n_K(V),
 \qquad \epsilon=C(1+|U|)e^{-cb}.
\]
The same comparison holds for distances to avoiding any subset of $U$
and for tests on $U$.
\end{lem}
\begin{proof}
For large $b$ delete terms crossing $U^{+\lfloor b/2\rfloor}$ in both
lists, obtaining $K_0,H_0$ with common deleted sum $W_0$.
Set $R_0=e^{-sK_0}e^{sH_0}$. The common interior cancels,
so $R_0$ avoids $U$. Differentiating $Q(x)=e^{xK}e^{-xK_0}e^{xH_0}e^{-xH}$
gives
\[
 Q'Q^{-1}=\operatorname{Ad}_{e^{xK}}
 \left(W_0-\operatorname{Ad}_{e^{-xK_0}}\operatorname{Ad}_{e^{xH_0}}W_0\right).
\]
For each crossing term the commutator sequences of length below $c b$
see identical lists inside the parentheses, so these degrees vanish.
The proof of Lemma~\ref{lem:circuit} bounds the remaining series by
$Ce^{-cb}$ per term for $0\le x\le s$. There are at most
$C|U|(1+b)^D$ crossing terms. Integration bounds both $Q(s)$ and
its inverse by $e^\epsilon$ after reducing $c$.
For bounded $b$ the same construction cuts at $U$, allowing different
deleted sums on the two sides. Both cost $C|U|$ by the series estimate.
Now $Ve^{-sK}Q(s)=VR_0 e^{-sH}$. Right multiplication maps each indicated
algebra bijectively to itself and commutes with the tested commutators.
\end{proof}

\begin{lem}[One split]\label{lem:split42}
Let a parent $P_0$ be the union of a seam $M$ and boundedly many
children $A$ at mutual distances greater than $8W$, with their
$3W$ enlargements of polynomial size. Then
\begin{equation}\label{eq:split42}
 d_K(P_0,V)\le C e^{Cs|M|}
 \left(\sqrt{|M|}\, j_K(M,V)+\sum_A d_K(A^{+W},V)\right).
\end{equation}
\end{lem}
\begin{proof}
Sever the terms crossing the boundaries of $A^{+3W}$, retaining their
internal lists. This agrees with $K$ on terms meeting the $w$ enlargement
of $U=\bigcup_A A^{+W}$. Lemma~\ref{lem:remote} compares all required
distances with the same multiplier at bounded cost since $|U|$ is polynomial.
In the detached weight the maps of Proposition~\ref{prop:amp21} have disjoint
supports. Weights of other factors pass through each map into its input.
Their product avoids all children. Expand identity minus the product as a
telescoping sum with each individual error acting on the original argument
in that weight. Each error has norm at most $1+\sqrt\Lambda$ times the distance
to avoiding $A^{+W}$ by the fixed algebra property. The maps remaining on its
left cost at most $\Lambda^{(k-1)/2}$ for $k$ children, a constant since $k$
is bounded. Transfer this distance
inequality back to $K$ before treating the seam.

Let $\mathcal E_M$ average independent site conjugations on $M$. Deleting
the terms incident to $M$ changes the weight in either direction by
$e^{Cs|M|}$, since the left generator of $e^{xK}e^{-xH}$ for the deleted
list $H$ is $\operatorname{Ad}_{e^{xK}}(K-H)$, bounded by $C|M|$
by Lemma~\ref{lem:prodcomplex}. Thus right products of unitaries on $M$
and the twirl cost at most $e^{Cs|M|}$ in the original norm.
Expand the commutator of each product, using a bounded basis expansion
for each single-site unitary and Cauchy--Schwarz over the sites. This gives
$n_K((I-\mathcal E_M)V)\le C e^{Cs|M|}\sqrt{|M|}\,j_K(M,V)$.
Twirl a nearest approximant avoiding the children. The result avoids
$P_0$, and the triangle inequality gives \eqref{eq:split42}.
\end{proof}

\begin{prop}[Matrix distance on a broad piece]\label{prop:broad41}
For $D\ge3$, a piece $X$ of the physical partition, $P_0=X^{+15w}$,
$\widehat U=X^{+C_7 W\ell}$ and $b_D=2D+6$, every matrix satisfies
\begin{equation}\label{eq:broad41}
 d_K(P_0,V)\le C h^C \exp(Cs h^{D-2}\ell^{b_D}) j_K(\widehat U,V).
\end{equation}
\end{prop}
\begin{proof}
We have $W=O(\ell^{D+2})$. If $L\le C W\ell$, then $L\le h$ for large
$h$, since $h<L\le CW\ell=O(\ell^{D+3})$ is impossible. Twirl directly,
using $L^D\le L^{D-2}(CW\ell)^2\le C'h^{D-2}(W\ell)^2$. Otherwise $P_0$ lies in intervals of
length $O(h)$, possibly circular, and in a union of $O_D(1)$ slabs,
each specified by one coordinate in a band of length $O(w)$. Indeed
expand the faces of a shell, or use a short side of the last box, a panel
or a balanced slab. The same box count gives $|X^{+16w}|\le Ch^D$.

On each axis merge bands within $20W$ by filling gaps until the remaining
ones are farther apart. Their lengths are $O(W)$. Remove to the seam
the points within $10W$ of bands in two different directions. The two
coordinate restrictions cost $O(h^{D-2}W^2)$ sites. The remaining portions
belong to individual bands and are mutually farther than $8W$ apart.

Enlarge each portion by $W$ and carry its short direction without splitting.
In any transverse periodic coordinate with a gap smaller than $12W$, open
the interval by removing a band of width $12W$ at an endpoint, or anywhere
on a full circle. Bisect each transverse interval longer than $60W$ by
deleting a central band of width $12W$, with integer rounding. All deleted
points form the seam. Intersect the boxes with the actual set and omit
empty children. The gaps give the required separations even across a
periodic join. Repeat on the $W$ enlargements, reopening gaps as needed.
After a split a length $a$ becomes at most $a/2+2W+2$. Unsplit lengths
can grow by $2W$ and split again. Hence within $O(\ell)$ levels every
transverse length is at most $65W$, where we stop and twirl the leaf.

The short length is now at most $CW\ell$. Each transverse seam costs
at most $C h^{D-2}W^2\ell$ and each leaf $CW^D\ell$, which obeys the
same bound. All tests are in $\widehat U$ for large enough $C_7$.
The isolated blocks have $n\le C h^{2D+2}$ for large $h$, so one can fix
$q=2D+2$ before choosing the width. Bounded branching and logarithmic
depth give polynomially many nodes. Along one path the sum of seam and
leaf sizes is at most $C h^{D-2}W^2\ell^2\le C' h^{D-2}\ell^{b_D}$.
Iteration of \eqref{eq:split42} proves the claim.
\end{proof}

\keeppart\part{Storage bounds}
\section[One measurement for all inputs]{One bath measurement works for every input}\label{time}
We now pass from a local estimate on an arbitrary state to a channel estimate. We separate the physical rotation used
to find a state with small tests, the choice of a purification for that state, and the final measurement on the
specified environment. This is the implication of \mbox{\cite[Proposition~J.2]{private}}, with the scale choices made explicit.

\begin{lem}[Production at one instant, {\cite[Proposition 4.7 and Lemma D.1]{private}}]\label{production}
Under Assumptions~\textup{\ref{local}}--\textup{\ref{bath}}, for any joint input, $T>0$ and sufficiently large even $p$ with $s=1/p$,
there exist $t_*\in[0,T]$ and a system rotation $\cU$ in the closed group such that
\begin{equation}\label{produced}
 \rho=\cU\cN_{t_*,0}(\rho_{RS}),\qquad
 g_s(S)\le C(1+p)^C N T^{-2s}.
\end{equation}
The system channel $\cN_{T,t_*}\cU^{-1}$ takes $\rho$ to the actual joint output.
\end{lem}
\begin{proof}
Apply the cited production estimate with the two rows of \eqref{filters} as alternatives. The joint stationary weight
there is $\sigma\otimes I_R/\dim R$. Expansion in reference matrix units extends \eqref{diss} with the very same law
to every joint matrix, since both sides are sums of the scalar matrix-coefficient forms divided by $\dim R$. Thus the
constants of the cited lemma are independent of this dimension. Its short-power bound is \eqref{produced}, including
singular inputs by continuity. A closed-group rotation is unitary conjugation by compactness. Composition proves
the~last~assertion.
\end{proof}

\begin{lem}[Combining the pieces]\label{assembly}
Consider a partition $A,B,C_*$ into two unions of pieces and a reserve. For pieces of $A$ require that their regions
$XY$ in Definition~\textup{\ref{costs}} be disjoint. In~a~common doubled vector measure these pieces on their primed regions
and retain all answers as $Z$. Then
\begin{equation}\label{assemblyeq}
\begin{split}
 I(R:S\mid Z)\le{}&2|C_*|\log d_0+
 \sum_{X\in\calA}\big[I(X:FF'\mid Z_X)+I(Z_X:FF'\mid XY)\big]\\
 &+ I(R:B\mid A C_*).
\end{split}
\end{equation}
If the $Y$ of every $B$-piece lies in $AC_*$, the last term is at most $\sum_{X\in\calB} I(X:F\mid Y)$.
\end{lem}
\begin{proof}
Use the identity $I(R:S\mid Z)=I(R:S)-I(R:Z)+I(R:Z\mid S)$. Expand $I(R:S)$ in the order $A,C_*,B$. The reserve costs
at most twice its log dimension and $I(R:A)-I(R:Z)\le I(R:A\mid Z)$.

Order the measured pieces. In the chain rule for $I(R:Z\mid S)$ the term for $Z_X$ is bounded by $I(Z_X:FF'\mid XY)$.
Indeed all previous answers can be obtained from $F'$. Retain $F$, make those measurements on $F'$, then move the
previous answers and $F\setminus R$ into the conditioning system. For $I(R:A\mid Z)$ each summand is bounded by
$I(X:FF'\mid Z_X)$ by producing all other answers from $F'$, retaining $R$ and previous live pieces, then moving all
except $R$ to the middle. Operations on disjoint primed factors give exactly the marginals used here. For $B$ take
the chain rule in any order. Starting with $I(X:F\mid Y)$ move $AC_*\setminus Y$ and previous $B$-pieces to the
middle and discard later pieces. This proves the assertion.
\end{proof}

This step explains why the private estimate does not extend to public
messages. With no record the first-family term would require control of
$I(R:A)$. The local argument bounds $I(X:FF'\mid Z_X)$, whereas
$I(X:FF')$ can include a classical bit shared by every piece.
A measurement can reveal that bit and leave little conditional information.

\begin{lem}[Uniform choice, {\cite[Lemmas 7.2--7.3]{private}}]\label{uniform}
Suppose for every purified input the joint output has some classical extension with finite label and conditional
mutual information at most $b_0>0$. Then one finite POVM on any specified environment works for all joint inputs with
bound $2b_0$.
\end{lem}
\begin{proof}
For a purified input the joint output together with the environment is pure. Measuring that purifier can realize its
given ensemble of conditional states by \lref{ensemble} and grouping. For fixed POVM $M$ let $f_M(p)$ be the
conditional mutual information for the canonical purification of system density $p$. It is continuous including on
the boundary. To see concavity, purify $\sum_i a_i p_i$ as $\sum_i\sqrt{a_i}\ket i\ket{\sqrt{p_i}}$ with flag on the
reference. This differs only by an isometry on the reference support. Dephasing the flag cannot increase conditional
mutual information. The resulting value is the mean $\sum_i a_i f_M(p_i)$ plus a nonnegative term for the flag.

Select a finite subcover of the open sets $f_M<2b_0$. The downward closure of the vectors of these finitely many
values is convex by concavity, and closed by compactness of the domain. It excludes the vector with all coordinates
$2b_0$. Strict separation gives nonnegative weights by downward closure. Normalize them to sum to one. Choosing the
corresponding measurement randomly and keeping its index as part of the answer gives exactly the weighted mean,
bounded by $2b_0$ everywhere. Any extension of $p$ is obtained by a channel on its purifying reference, so data
processing gives the joint-input assertion.
\end{proof}

\begin{lem}[Whole system]\label{whole}
With $s_0>0$ the reciprocal of a sufficiently large even integer, there are constants $a,C,c>0$ such that under
Assumptions~\textup{\ref{local}}--\textup{\ref{bath}}, for every $T>0$,
\begin{equation}\label{wholesystem}
 I(R:S_T)\le C(1+L)^a e^{C s_0 L^{D-1}}T^{-s_0/2}.
\end{equation}
In particular for $u\ge C'(1+L)^{D-1}$ with sufficiently large $C'$ the bound is at most $C e^{-cu}$.
\end{lem}
\begin{proof}
Use \lref{production} and order the whole sample by successive coordinate slices. Terms crossing a prefix meet a
bounded number of layers of the current slice or the periodic seam, including when a slice is partly traversed. Their
norm sum is $O(L^{D-1})$. Apply \lref{exchange} and the product case of \pref{gibbs}. The distance to a product is
bounded by $C(1+L)^C e^{Cs_0 L^{D-1}}T^{-s_0}$. Conditional entropy continuity on the lattice alone, using
$\omega_d(v)\le C(1+\log d)\sqrt v$, bounds the mutual information. The remaining system channel cannot increase it.
Absorption of the polynomial and boundary exponential gives the~final~assertion.
\end{proof}

\begin{prop}[Local to global]\label{implication}
Suppose at the scales of Definition~\textup{\ref{pieces}} that for all~joint~states
\begin{equation}\label{localgoal}
 \EE_t\inf_{Z_X}\cost
 \le h^{-D-4}+Ch^a\exp\!\big(Cs h^{D-2}\ell^{b_D}\big)\mathfrak g_X^\theta
\end{equation}
for some fixed $a>0$, $0<\theta\le1$, with measurements on $(XY)'$.
\par\Needspace{8\baselineskip}Under Assumptions~\textup{\ref{local}}--\textup{\ref{bath}}, for $T\ge1$ whenever the partition is used, one
finite POVM chosen before the input gives, for every joint input,
\begin{equation}\label{trade}
 I(R:S_T\mid Z)\le C |C_*|+CN\left[h^{-D-4}+
 h^{a'} e^{Cs h^{D-2}\ell^{b_D}}T^{-2s\theta}\right].
\end{equation}
The exponent $a'$ depends
only on $a,\theta$, the fixed dimension and the overlap bound.
\end{prop}
\begin{proof}
Take the state of \lref{production}. The independent parameter $t$ now changes its purification alone. Measurability
as in \pref{direct} and averaging the sum give one $t$ and one choice of finite measurements within total error
$Nh^{-D-4}$ of the summed mean bound. Retain just the first family's answers. By \lref{separation} the hypotheses of
\lref{assembly} hold. 

There are at most $N$ pieces. Each site occurs in at most $Ch^C$ test sets, by counting one distinct core site in the
enlargement radius for each occurrence. Thus H\"older's inequality and \eqref{produced} give
$\sum_X \mathfrak g_X^\theta\le N^{1-\theta}(\sum_X \mathfrak g_X)^\theta\le CN h^C T^{-2s\theta}$.
Send the live system through the remaining channel of \lref{production}, preserving the answer. This gives an
extension of the correct output. Lemma~\textup{\ref{uniform}} yields the claimed common measurement.
\end{proof}

\begin{proof}[Proof of \thref{law} in the plane, and of its information clauses]
Corollary~\ref{directplane} gives \eqref{localgoal} with $b_2=4$
and $\theta=1/72$. Apply \pref{implication}. For large $u$ take
$h=\lfloor\exp(c_1 u^{1/4})\rfloor$. For sufficiently small $c_1$,
$C\ell^4\le\theta\log T$. Since $s^{-1}=O(\ell^2)$, the quantity
$s\theta\log T$ exceeds $(a'+7)\log h$ for large $u$.
The bracket in \eqref{trade} is at most $Ch^{-6}$.
The reserve fraction is $O(w^2/h^2)$ for $h<L$ and zero for
$h\ge L\ge1000w$. Absorb the polynomial in $w$ into the exponential.
For $L<1000w$ in the latter scale regime, $u$ dominates $L$,
so \lref{whole} with constant answer suffices. Dimension covers bounded $u$.

For either dimension regime, data processing and the chain rule give
\begin{align*}
 I(R:S_T)-I(R:E)&\le I(R:S_T)-I(R:Z)\\
 &=I(R:S_T\mid Z)-I(R:Z\mid S_T)\le I(R:S_T\mid Z).
\end{align*}
Take a classical reference for private information. For a pure joint input
the left side is twice the coherent information.
\end{proof}

\section[The higher-dimensional law]{Production and the higher-dimensional law}\label{higherproof}
We return to the physical partition of width $100w$. The new neighbourhood
$\widehat U$ enters the sum of dissipation tests. All three conditional
mutual informations keep the original cuts.

\begin{prop}[Production on a piece]\label{prop:high43}
For $D\ge3$, put $\widehat g_X=j_K(\widehat U,\rho^s e^{sK})^2$.
With the reference included in the full complement,
\begin{equation}\label{eq:high43}
 \sum_{i=1}^3 I(J_i:J_{i+1}^c\mid Y_i)_\rho
 \le Ch^C\left(e^{-cw}+e^{Cs h^{D-2}\ell^{b_D}}\widehat g_X^{1/4}\right).
\end{equation}
\end{prop}
\begin{proof}
By \pref{gibbs}, $d_*=d_K(X^{+15w},\rho^s e^{sK})$ gives an error in trace norm
at most \mbox{$Ch^C(d_*+e^{-cw})$} to a Gibbs state with a potential
outside $X^{+10w}$. Indeed $|X^{+16w}|\le Ch^D$ by \lref{separation}.
The term $K_l-K$ in the exterior potential reinstates the full list
as in \eqref{cmp}. Since $J_4$ ends at $8w$, \lref{weightedkim} applies
at all three cuts, with $F=J_{i+1}^c$ including the reference.
Use \lref{continuity} twice on $J_i$ with
$\omega_d(v)\le C(1+\log d)\sqrt v$ for dimension $d$.
This gives $Ch^C(e^{-cw}+d_*^{1/2})$
for the sum. Substitute \eqref{eq:broad41} and
$j_K(\widehat U,\rho^s e^{sK})=\widehat g_X^{1/2}$.
\end{proof}

\begin{proof}[Proof of \thref{static} for $D\ge3$]
Insert \eqref{eq:broad41} into \eqref{priorbound} and choose $j=1$
in \eqref{test}. The power $1/16$ on the distance gives $1/32$ on
$\widehat g_X$. As in the planar proof, the spatial error of
\eqref{priorbound} is at most $Ch^{A_0}e^{-c_*w}$ with $A_0,c_*$
independent of $c_0$. Take $c_0>(A_0+4(D+4))/c_*$ in addition to
the bounds in Part III and increase the threshold on $h$.
This proves \eqref{rankhyp}.
\end{proof}

\begin{prop}[A common record at scale $h$]\label{prop:time44}
Under Assumptions~\textup{\ref{local}}--\textup{\ref{bath}}, for $D\ge3$,
large $h$ and $T\ge1$, one finite bath measurement
independent of the input and reference gives
\begin{equation}\label{eq:time44}
 I(R:S_T\mid Z)\le CN\left[
 {\bf1}_{h<L}\frac{w^2}{h^2}+h^{-D-4}
  +h^C e^{Cs h^{D-2}\ell^{b_D}}T^{-2s/96}\right].
\end{equation}
\end{prop}
\begin{proof}
First suppose the partition is used.
By \lref{double}, $\bar\delta$ is at most $Ch^D$ times the $3/8$ power
of the sum in \eqref{eq:high43}. If $\bar\delta\le1$, Jensen's inequality
in \eqref{directeq} bounds the expected infimum by
$Ch^D\bar\delta^{1/9}$. For $\bar\delta>1$ use a constant answer
and dimension. Hence a measurement on $Y_2'$~gives
\[
 \EE_t\inf_{Z_X}\cost
 \le h^{-D-4}+Ch^C e^{Cs h^{D-2}\ell^{b_D}}\widehat g_X^{1/96},
 \qquad \tfrac14\cdot\tfrac38\cdot\tfrac19=\tfrac1{96}.
\]
As in the proof of \thref{static}, choose $c_0$ last to absorb the
polynomial times the spatial error. No exponential in the cut size
multiplies that error. Each site is within $C_7W\ell$ of a distinct
core site for every test set containing it. The multiplicity is at most
$C(1+W\ell)^D$, a polynomial in $\ell$. Thus \pref{implication} applies
with $\theta=1/96$. Use the reserve count of \lref{separation}.
For $L<1000w$ with $h\ge L$, use \lref{whole} with constant answer.
For $u\ge C'(1+L)^{D-1}+C''\log h$ its exponential tail suffices
after increasing $C''$. Below that threshold $s\log T=O(1)$,
since $L=O(w)$ and $s=O(w^{-D})$, so dimension suffices in
\eqref{eq:time44}.
\end{proof}

\begin{proof}[Proof of Theorems~\ref{law} and \ref{higher} for $D\ge3$]
For large $u$ take
\[
 h=\left\lfloor c\left(u/\log^{b_D}(2+u)\right)^{1/(D-2)}\right\rfloor .
\]
For $c$ small, $Ch^{D-2}\ell^{b_D}\le(\log T)/96$.
Since $s\log T$ dominates every fixed multiple of $\log h$, the last
term of \eqref{eq:time44} is at most $h^{-D-4}$. For $h<L$ the reserve contributes a fraction at most
\[
 C w^2/h^2\le C' u^{-2/(D-2)}\log^{2+2b_D/(D-2)}(2+u).
\]
For $h\ge L$ there is no reserve. For bounded $u$ use dimension.
The private and coherent information statements follow by the same
chain rule as in the plane. Lemmas~\ref{secret} and \ref{bell}
below give the bound on $k$ in \eqref{eq:cut46}.
For the lifetime bound in terms of the side length take $h=L$ directly. Once
$u\ge C L^{D-2}\log^{b_D}(2+L)$ the right side of \eqref{eq:time44}
is $O(L^{-4})$. This falls below the positive information required by either test
for large $L$. The density estimate covers bounded $L$ by increasing
the constant. In three dimensions the density and lifetime log powers
are respectively $26$ and $12$.
\end{proof}

\section[Secret bits and qubits]{Private information limits secret bits and storage at fixed entanglement fidelity}\label{storage}
Let $B_T$ denote an upper bound on $I(R:S_T\mid Z)$ with the measurement quantifiers of \thref{law}. We include the
one-shot reductions of \cite[Propositions 8.1 and 8.3]{private}. For the entanglement-fidelity test the relevant baseline depends
on the entire register size.

\begin{lem}[Secret messages]\label{secret}
For the classical test of Definition~\textup{\ref{scores}},
\[
 B_T\ge(1-\eps-p_e)k\log2
 -(1+\eps)h_2(\eps/(1+\eps))-h_2(p_e)\ge c k .
\]
\end{lem}
\begin{proof}
By secrecy and data processing the joint law of $M,Z$ is within distance $\eps$ of the uniform message times the
answer marginal. The common mixture proof of \lref{continuity} costs only $\eps k\log2$ plus the mixing entropy here,
since classical conditional entropy is nonnegative. This lower bounds $H(M\mid Z)$. Decode and condition on the error
bit to bound ${H(M\mid S_T Z)\le h_2(p_e)+p_e k\log2}$. At $\eps,p_e\le1/16$ the two binary terms sum to at most
$[2+\log(16\cdot17)]/16$ by $h_2(t)\le t\log(e/t)$. This is less than $(14/16)\log2$, giving a positive coefficient
already for $k=1$.
\end{proof}

\begin{lem}[Entanglement-fidelity advantage]\label{bell}
For $d=2^k$, $k\ge1$, the recovered entanglement fidelity $F\ge1/d+\delta$ implies $B_T\ge c_\delta k$.
\end{lem}
\begin{proof}
Decode after the waiting channel and condition on the bath outcome. Denote the decoded pair states by $\rho_z$.
Measure the reference in a random orthonormal basis and the decoded register in the conjugate basis, giving outcomes
$M,V$. For each fixed basis, $I(M:V\mid Z)\le B_T$ by data processing. The ensemble $\rho_z$ is common to the bases.

The average match effect is $(I+d\Phi_d)/(d+1)$. Indeed the second moment of a Haar unit vector projector is
$(I+\mathrm{Swap})/[d(d+1)]$ by the Gaussian moment computation of \lref{moments} below. Transpose the second factor
and sum over the $d$ basis vectors. Thus the mean match probability is $p=(1+dF)/(d+1)$. For products of the two
conditional marginals the mean is at most $2/(d+1)$ since a product state has fidelity at most $1/d$ with the maximally entangled state. Pinsker's
inequality applied to the binary match event and Jensen's inequality therefore give
$B_T\ge2(d\delta/(d+1))^2$.

The same second moment gives mean collision probability for $M$ at most $2/(d+1)$ in each branch. Shannon entropy
dominates negative log collision probability by Jensen, so the mean of $H(M\mid Z)$ over bases is at least
$\log((d+1)/2)$. The error indicator gives a mean $H(M\mid VZ)$ at most $\log2+(1-p)\log d$. Consequently
$B_T\ge p\log d-2\log2$. Use $p\ge d\delta/(d+1)$ for large $k$ and the first lower bound for the finitely many smaller $k$.
\end{proof}

\begin{proof}[Proof of \thref{lifetime} in the plane]
Apply the two lemmas to \eqref{planarlaw}, then take logarithms and enlarge the constant to include bounded $N/k$.
\end{proof}

\Needspace{8\baselineskip}
\section[Discussion and outlook]{Discussion and outlook}\label{discussion}
For the measurement in \thref{law}, \mbox{$I(R:S_T\mid Z)/N$}, the conditional mutual information per site, tends to zero as the waiting time grows. It may
still be difficult to implement the measurement. The construction allows collective access to the entire environment,
including its purification. Restricting the observer to spatially local operations or to the mixed bath alone changes
the problem.

The estimates leave a substantial gap in time. In the plane, for commuting systems and sufficiently small local perturbations the
private information decays at least as a power of time \cite[Theorems A and F]{private}. Whether this holds for every
planar interaction under the same dissipation assumption remains open. The whole-system polynomial bound on entanglement-fidelity lifetime of
\cite[Theorem~D]{plane} gives a reason to ask for such a bound at intermediate scales.

In higher dimensions the leading power comes from a transverse cut through
a shell. Two logarithmic costs have different origins. The reserve at
intersecting walls contributes the factor $\ell^2$ in the density.
The block comparison takes $O(p\ell)$ steps of width $100w$, and a
path in the geometric subdivision costs $O(h^{D-2}W^2\ell^2)$ sites.
Reducing this second loss would improve even the single-qubit lifetime bound.
The commuting bound of \cite[Theorem A]{private} has neither loss.
Appendix~\ref{example} limits improvements based solely on faster
spatial decay of the doubled information.

For the complete exact bath the comparison with Yuan \cite[Theorem 11]{yuan} needs no further hypothesis. Take his
codes \cite[Theorem 46 and Corollary 13]{yuan} with unit violation energies, put each qubit on its own site after a
fixed rescaling of the lattice, give unused sites dimension one, and take $I,X,Y,Z$ divided by $\sqrt2$ as the basis
at each qubit. A single-qubit Pauli $P$ maps each syndrome sector onto one sector, so on that sector its component of
gap $x$ in Definition~\textup{\ref{exact}} equals $P/\sqrt2$ for the single gap $x=\beta\Delta E$ and vanishes for
every other gap, whether or not equal gaps are grouped. On mixtures of Pauli error labels of a code state with an
untouched reference the bath therefore acts exactly as the reversible classical chain with rates
$(\kappa/2)\min(1,e^{-\beta\Delta E})$, which depend only on the syndrome, are bounded per qubit and include $Y$
updates, as the lifetime argument after \cite[Eq.~(23)]{yuan} for the thermal encoding \mbox{\cite[Eq.~(C3)]{yuan}}
requires. Definition~\textup{\ref{exact}} and \pref{davies} give Assumptions~\textup{\ref{markov}} and
\textup{\ref{bath}} for the same generator.\par\Needspace{5\baselineskip}
At a sufficiently low fixed temperature and for each fixed $\eps>0$, this
family stores $k\ge cL^{D-2}\log^{-(2+\eps)}L$ qubits at joint entanglement fidelity $2/3$ for
$\log T\ge cL^{D-2}\log^{-(1+\eps)}L$ \cite[Eq.~(25)]{yuan}. For this bath the powers in Theorems~\ref{law} and
\ref{higher} are therefore sharp up to logarithmic factors. Establishing the sharp logarithmic dependence remains open.

\section*{How this work was done}\phantomsection
\addcontentsline{toc}{section}{How this work was done}\label{method}
The proofs use finite-dimensional entropy inequalities, analytic interpolation and geometric counting. The arguments
with auxiliary copies take limits of finite ensembles. The spatial estimates bound finite matrix products before
optimizing the size of a region. The example in Appendix~\textup{\ref{example}} is evaluated by an exact determinant
calculation. No numerical computation enters the results. Lean~4 proofs of Theorems~\ref{law} and~\ref{higher} for finite
environments and of Theorems~\ref{static}--\ref{onecopy} were added afterwards and replayed in two kernels
(Appendix~\ref{lean}).

\appendix
\section[The broadcasting inequality]{The broadcasting inequality for regularized formation}\label{broadcast}
We give a convex-roof proof of the broadcasting theorem of Wyderka, Brinster, Kampermann, Bru\ss\ and Kondra
\cite[Theorem 1]{wb}. See also Schmitt's marginal bound \cite[Theorem 1.1]{schmitt} and Parentin and Ganardi on
broadcast regularization \cite{pg}. The theorem of Wyderka et al.\ uses operational entanglement cost under local operations and
classical communication. We use only the proof below for the regularized formation formula of
Definition~\textup{\ref{formdef}}. The proof explains why the cost in \eqref{costeq} must be regularized in this argument.

\begin{lem}[Symmetrized insertions]\label{insertion}
Let $\tau$ be fixed on $m$ pairs, with every matched pair marginal $\xi$. Let $\ell=\lfloor\alpha n\rfloor$ with
$0<\alpha<1/(2m)$. Denote by $\omega_n$ the uniform symmetrization over pair positions of
$\tau^{\otimes\ell}\otimes\xi^{\otimes(n-m\ell)}$. Then
$\ddist(\omega_n,\xi^{\otimes n})\le C_{\tau,m}\alpha$.
\end{lem}
\begin{proof}
First insert one block in $L$ independent pairs and symmetrize, obtaining $\eta_L$. Work on the support of
$W=\xi^{\otimes L}$. All inserted states are supported there, since each single-pair support projection has
probability one. We claim
\[
 \tr(\eta_L-W)W^{-1}(\eta_L-W)
             =\tr\eta_L W^{-1}\eta_L-1\le C_{\tau,m} L^{-2}.
\]
Expand the bilinear term using two independent uniformly chosen ordered embeddings. If they share at most one
position the cross trace is one. Indeed, at each noncommon position at least one tensor is an independent $\xi$
there, cancelling the inverse on that position, and tracing down leaves the common marginal $\xi$ if there is a
shared position. Cauchy--Schwarz in the weighted Hilbert--Schmidt pairing bounds all terms by their common diagonal
value $\tr\tau(\xi^{\otimes m})^{-1}\tau$. The chance of at least two coincidences is $O_m(L^{-2})$ by the union
bound over two positions.

In spectral bases of $\eta_L,W$ the left side is $\sum_{ij}|\langle u_i|v_j\rangle|^2(a_i-b_j)^2/b_j$ with
eigenvalues $a_i,b_j$. It dominates $\norm{\sqrt{\eta_L}-\sqrt W}_2^2$, which dominates $\ddist^2$ since
$\Fid\ge\tr\sqrt{\eta_L}\sqrt W$. For each of $\ell$ insertions symmetrize first within the remaining independent
positions, then over the entire list. Each change costs $C_{\tau,m}/L$ by contractivity, with $L\ge n/2$. Sum by the
triangle inequality.
\end{proof}

\begin{lem}[Truncating independent formation ensembles]\label{truncate}
For fixed $\alpha$ and $\eps>0$, the state $\omega_n$ lies at purified distance tending to zero as $n\to\infty$ from
a state of Schmidt number at most
\[
 r_n=\left\lceil\exp\{\ell\EC(\tau)+(n-m\ell)\EC(\xi)+2n\eps\}\right\rceil .
\]
\end{lem}
\begin{proof}
For each of $\tau,\xi$ choose a fixed block length and an optimal formation ensemble with cost per instance within
$\eps$ of the limit. Use independent blocks and bounded remainders. Draw each ensemble member and then a Schmidt
index with its Schmidt probability. The negative log of that probability has expectation equal to the mean
entanglement in the block. For fixed block lengths these are independent variables from two finite laws, with
zero-probability indices omitted. Their total variance is $O(n)$ and the bounded leftovers cost $O(1)$. The mean is
at most $\ell\EC(\tau)+(n-m\ell)\EC(\xi)+n\eps+O(1)$ since $\ell+n-m\ell\le n$. By Chebyshev's inequality the mass of
coefficients with probability below $1/r_n$ tends to zero. Retaining the others gives at most $r_n$ coefficients per
vector. Apply \lref{ensemble} and symmetrize by the same permutation on both sides, preserving the Schmidt-number bound.
\end{proof}

\begin{thm}[Broadcasting {\cite[Theorem 1]{wb}}]\label{wbthm}
In the notation of \lref{insertion},
\[
 m\EC(\xi)\le\EC(\tau).
\]
\end{thm}
\begin{proof}
Lemmas~\textup{\ref{insertion}}, \ref{truncate} and \ref{ensemble} give an ensemble of $\xi^{\otimes n}$ with mean tail past
$r_n$ at most $(C_{\tau,m}\alpha+o(1))^2$, as $n\to\infty$ with $\alpha,\eps,\tau,m$ fixed. A member of tail $u$ has
entropy at most $\log r_n+\log 2+un\log d$ by splitting into leading and discarded indices, where $d$ is the smaller
single-pair dimension. Divide by $n$ and use the formation infimum. Thus
\[
 \EC(\xi)\le\alpha\EC(\tau)+(1-m\alpha)\EC(\xi)
        +2\eps+C_{\tau,m}^2\alpha^2\log d
\]
after the limit. Send $\eps$ to zero, cancel $\EC(\xi)$, divide by $\alpha$ and let $\alpha\downarrow0$.
\end{proof}

\section[A rank-dependent estimate]{A rank-dependent estimate for the same\\ local measurement problem}\label{rank}
The direct estimate \eqref{directeq} loses a power on the doubled informations. For a fixed error in \eqref{test} we retain the live Schmidt tail explicitly. We first bound correlations seen by a measurement on
a small factor. We then compress that factor on each member of an auxiliary ensemble, while keeping the actual record
on $Y_2'$.

\begin{lem}[Third moments and a local test]\label{moments}
In dimension $d$ there is a single finite POVM, independent of the state, whose answer $Z$ on $A$ satisfies
\[
 I(U:Z)\ge \frac{c}{d}\norm{\rho_{AU}-\rho_A\otimes\rho_U}_1^2
\]
for any $\rho_{AU}$ with $\dim A=d$.
\end{lem}
\begin{proof}
For uniform complex unit vector $v$ and $P_v=\ket v\bra v$ the first three moments~are
\[
 \EE P_v^{\otimes j}=\frac{\sum_{\pi\in\mathfrak S_j} U_\pi}
                              {d(d+1)\cdots(d+j-1)} .
\]
Here $U_\pi$ permutes tensor factors. Indeed a standard complex Gaussian has independent direction and radius with
moment of order $2j$ given by the denominator by radial integration. In an entry of its tensor moment, barred and
unbarred indices must match by phase invariance. Multiplicity $a$ contributes $a!$ by the one-coordinate radial
integral, giving the numerator. By compact convexity a finite distribution matches the three moments simultaneously.
Use its probabilities times $dP_v$ as effects.

Write $\sigma=\rho_A\otimes\rho_U$ and $\Delta=\norm{\rho-\sigma}_1$. For a Hermitian contraction $H$ attaining
$\tr H(\rho-\sigma)=\Delta$, set $H_0=H-I_A\otimes\tr_A H/d$. The pairing is unchanged and $\norm{H_0}\le2$. On the
measured state consider $X(v)=\bra v H_0\ket v$. The second moment formula gives a difference of means
$\Delta/(d+1)$. In a basis diagonalizing $\rho_A$ with probabilities $p_i$, the third moment gives
\[
 d\EE[\bra v\rho_A\ket v X(v)^2]
 =\frac{\sum_{ij}(1+p_i+p_j)H_{ij}H_{ji}}{(d+1)(d+2)}
 \le \frac{12}{d}I_U ,
\]
where $H_{ij}$ are blocks of $H_0$. The three contractions with a singleton trace of $H_0$ vanish. The transposition
of the two copies of $H_0$ gives weight one, and the two cycles give $p_i,p_j$. Use
$\sum_{ij}H_{ij}H_{ji}=\tr_A H_0^2\le4dI_U$.

Read this observable conditionally on $U$ for the proof. The relative entropy of the resulting laws under
$\rho,\sigma$ is at most $I(U:Z)$ by data processing. For $0\le a\le1$ nonnegativity of relative entropy against the
exponentially tilted product law gives
\[
 I(U:Z)\ge a\EE_\rho X-\log\EE_\sigma e^{aX}
       \ge a\Delta/(d+1)-C a^2/d.
\]
Use the scalar Taylor remainder for $|X|\le2$ and the second-moment bound under $\sigma$. Choose $a=c'\Delta$ with a
sufficiently small absolute $c'$.
\end{proof}

\begin{lem}[Formation loss and compression]\label{loss}
Write $b_d(t)=t\log(ed/t)$ on $0<t\le1$ with $b_d(0)=0$ and constant extension above one. For the pure state of
\lref{few} put $d=\max(2,\dim A)$, $L_0=\max(2,\dim(AMS))$ and $g=\EF(AMS:U)-\EF(S:U)$. One rank-one measurement of
$B$ gives, simultaneously for $j\ge1$,
\begin{align}
 0\le g&\le C b_{L_0}(\sqrt\delta),\notag\\
 I(A:U\mid Z)&\le C b_d(f_j(A:SUB))+g+
                    C b_{j+1}(\sqrt{(j+1)g}).\label{compress}
\end{align}
\end{lem}
\begin{proof}
Recover $AMS$ from $S$ as in \lref{few}. The recovered state has purified distance at most $\sqrt\delta$ to the
target. Transfer a rank-one formation measurement from one of two matched purifications to the other and compare the
mean $AMS$ entropies using \lref{continuity}. Both ensembles are pure. Reversing the roles bounds the absolute change
by $C b_{L_0}(\sqrt\delta)$. Recovery and discarding are local operations, proving the bounds on $g$.

Choose $Z$ to realize the first formation cost. Every further measurement on $AM$, allowed to depend on $Z$, has
answer $W$ satisfying $I(U:W\mid Z)\le g$. Indeed after rank-one refinement the conditional $SU$ vectors are pure
with mean $U$ entropy at least $\EF(S:U)$, whereas the initial mean equals $\EF(AMS:U)$. Forgetting the refinement
only decreases the information.

As a hypothetical test, measure $M$ to realize the ensemble attaining the mean tail $f_j(A:SUB)$ of \lref{ensemble},
and call its answer $a$. This can be done alongside $Z$ because the supports are disjoint. Keep the first $j$ Schmidt
directions on $A$ chosen by $a$, sending their complement to an erasure flag. The resulting $A_0$ has dimension at
most $j+1$. The branch miss probability $u$ has mean $f_j$, since forgetting $Z$ leaves the original ensemble. In each branch
\[
 I(U:A)\le I(U:A_0)+2h_2(u)+2u\log d .
\]
Indeed coherently flag the two subspaces and copy the flag. Discarding its copy costs at most twice the flag entropy
by the chain rule and the entropy triangle inequality. The remaining flag is classical, and erasing the failure block
costs at most $2u\log d$.

Include in $W$ the answer $a$ and the local test of \lref{moments} on $A_0$. The bound $g$ therefore controls
$I(U:a\mid Z)$ and gives mean squared trace-norm difference from product on $UA_0$ at most $C(j+1)g$. Apply
conditional entropy continuity to $A_0$ against its branch product state. Cauchy--Schwarz and concavity of $b_{j+1}$
bound the mean compressed information by the last term of \eqref{compress}. The flag error averages to at most
$C b_d(f_j)$. Ignoring $a$ preserves the actual $AUZ$ marginal, whose conditional information is at most
$I(U:a\mid Z)+I(U:A\mid Za)$. The only actual measurement is the fixed one producing $Z$.
\end{proof}

\begin{prop}[Rank-dependent record]\label{rankbound}
In Definition~\textup{\ref{costs}} put $d=\max(2,\dim X)$ and
$g_2=\EF(J_2J_2'Y_2:U_2)-\EF(Y_2:U_2)$. At each $t$ a single measurement of $Y_2'$ satisfies for all $j$
\begin{align}
 \cost&\le\delta_2+\delta_3+C b_d(f_j(X:Y_1)+\delta_1)
              +g_2+C b_{j+1}\big(\sqrt{(1+j)g_2}\big).\label{rankrecord}
\end{align}
For any fixed $M_0>0$, the pieces of Definition~\textup{\ref{pieces}} satisfy
\begin{equation}\label{rankaverage}
 \EE_t\inf_{Z_X}\cost\le h^{-M_0}+C_{M_0}h^{2D}\cl_h(X).
\end{equation}
\end{prop}
\begin{proof}
By recovery \cite[Eqs.~(2)--(3)]{fr} at the first cut, a channel on $Y_1$ applied to $\rho_{XY_1}$ approximates the
doubled marginal on $XU_1$ to purified distance $\sqrt{\delta_1}$, after discarding surplus systems. This channel
cannot increase Schmidt number by Kraus refinement. Thus \mbox{$f_j(X:U_1)\le2(f_j(X:Y_1)+\delta_1)$} by the triangle
inequality. In \lref{loss} set $A=X$, $M=(J_2J_2')\setminus X$, $S=Y_2$, $U=U_2$ and $B=Y_2'$. Then $SUB=U_1$.
Restrict the answer estimate to $FF'$ and use the first and third cost arguments of \pref{direct} to obtain~\eqref{rankrecord}.

If $\bar\delta>1$ use a constant answer and the dimension bound. Otherwise geometry gives $\log L_0\le C_2 h^D$ and ${\log(1+\dim X)}\le C_2 h^D$.
For $d'\le\exp(C_3 h^D)$ and any fixed $K>0$,
\[
 b_{d'}(t)\le (1+C_3 h^D+K h^D)t+e^{-K h^D}
\]
by maximizing $t\log(1/t)-K h^D t$ for $t\le1$ and using monotonicity above one. By Jensen,
$\EE g_2\le C_K h^D\sqrt{\bar\delta}+C e^{-K h^D}$.
Choose $K>2C_2+2$ before multiplying by $1+j$ and taking a square root, so the residual remains exponentially small.
The last term of \eqref{rankrecord} then contributes at most
$C_K h^{3D/2}\sqrt{1+j}\,\bar\delta^{1/4}$ plus an exponentially small remainder. The other terms cost at most
$C_K h^D(f_j+\bar\delta^{1/4})$ up to the same type of remainder. Minimize over $j$ and absorb remainders into
$h^{-M_0}$ for large $h$.
\end{proof}

\section[A lower bound on spatial decay]{An exponential lower bound for the doubled information}\label{example}
We prove \pref{lower} using a finite hopping chain through a single ring. The example has no entanglement between the
live piece and the ring. It limits the decay of the doubled information itself.

\begin{figure}[ht]
\centering
\begin{tikzpicture}
\fill[ink!8] (-.7,-.5) rectangle (2.5,.55);
\fill[sea!12] (2.5,-.5) rectangle (8.5,.55);
\fill[ink!8] (8.5,-.5) rectangle (11.7,.55);
\foreach \x in {2.5,8.5} \draw[ink!55,thin] (\x,-.5)--(\x,.55);
\draw[ink,thick] (2,0)--(9,0);
\foreach \x in {2,3,4,5,6,7,8,9}\filldraw[fill=white,draw=ink,thick] (\x,0) circle (.09);
\foreach \x in {2,9}\fill[rust] (\x,0) circle (.105);
\node at (.5,0) {$J_1$};\node at (10.45,0) {$J_2^c$};
\node at (5.5,.26) {$Y_1$};
\node[below] at (2,-.57) {$2w$};\node[below] at (9,-.57) {$4w+1$};
\end{tikzpicture}
\caption{Schematic chain. The end qubits (filled) lie at outward distances $2w$ and $4w+1$ from $X$, on opposite sides of the first ring $Y_1$. The $2w$ intervening qubits (six shown) are the only interacting sites in the conditioning system.}\label{chainfig}
\end{figure}
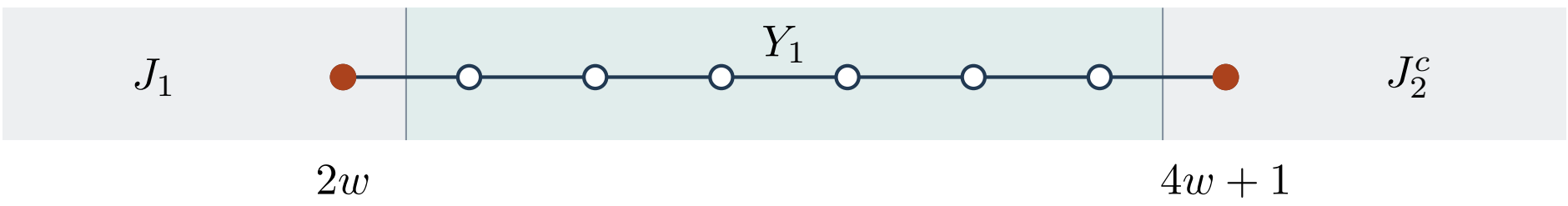

\begin{defn}[Chain crossing the first ring]\label{chain}
Take $L=h$ on the torus and a whole-side slab $X$ of Definition~\textup{\ref{pieces}}. On a line normal to a face use the
sites at outward distances $2w,2w+1,\ldots,4w+1$. These form an open chain of $m=2w+2$ qubits
(Figure~\textup{\ref{chainfig}}). All other qubits are
free. The dimensionless Hamiltonian and density are
\[
 K=2\sum_{j=1}^{m-1}(\ket{10}\bra{01}+\ket{01}\bra{10})_{j,j+1},
 \qquad \rho=e^{-K}/\tr e^{-K}.
\]
All local bounds are independent of $h$.
\end{defn}

\begin{lem}[Interval entropies]\label{fermions}
Let $A$ be the path adjacency matrix, $T_0=\tanh A$ and $C=(I+e^{2A})^{-1}=(I-T_0)/2$. For each contiguous interval
$I_0$ of the chain,
\[
 H(I_0)_\rho=\tr h_2(C_{I_0}),
\]
where the subscript on a matrix takes its principal submatrix.
\end{lem}
\begin{proof}
We recall the correlation matrix argument \cite{peschel}. Multiply the lowering operator $\ket0\bra1$ at $j$ by the
signs $\mathrm{diag}(1,-1)$ on all earlier sites to get $c_j$. The sign at the earlier of two sites gives
$\{c_i,c_j^\dagger\}=\delta_{ij}I$, $\{c_i,c_j\}=0$, with the same-site identities by multiplication. Adjacent
strings cancel, yielding $K=2\sum A_{ij}c_i^\dagger c_j$. Real orthogonal diagonalization of $A$ gives modes with the
same relations and common vacuum. Ordered products of distinct creation modes on the vacuum form an orthonormal basis
by the relations and dimension. Occupations in the Gibbs state are independent with means $(1+e^{2\lambda})^{-1}$ for
eigenvalues $\lambda$ of $A$.

Moments with unequal numbers of creations and annihilations vanish by number invariance. In normal order,
\[
 \tr\rho\, c_{i_1}^\dagger\cdots c_{i_k}^\dagger c_{j_k}\cdots c_{j_1}
       =\det(C_{i_a j_b})_{a,b=1}^k .
\]
In the diagonal modes this follows from independence and the signs of permutations. Multilinearity gives the formula
in the original basis. On an interval the common sign string to its left cancels in even moments, and odd interval
moments vanish. Thus interval operators have the moments of independent modes diagonalizing $C_{I_0}$. The moments
determine the state since one can recover site matrices using the occupation signs and then normally order by the
relations. Summing binary entropies proves the formula.
\end{proof}

\begin{lem}[A corner entry controls the endpoint information]\label{endpoint}
Let $a,b$ be the two end qubits and $B$ the intervening interval. With $v=|(T_0)_{1m}|$,
\[
 I(a:b\mid B)_\rho\ge v^3/64,\qquad v\ge2(4+\pi^2/4)^{-m/2}.
\]
\end{lem}
\begin{proof}
For $|x|<1$ the logarithm series gives
\[
 h_2((1-x)/2)=\log2+\frac12\int_0^1\log(1-t^2x^2)\frac{\dd t}{t^2},
\]
since the coefficients at $x^{2k}$ are $-1/[2k(2k-1)]$. Apply \lref{fermions} to the four intervals and split the
determinant into the two signs. The conditional mutual information becomes
\[
 \frac12\int_0^1\sum_{\pm}\log
  \frac{\det L_{aB}\det L_{Bb}}{\det L_B\,\det L}\frac{\dd t}{t^2},
 \qquad L=I\pm tT_0 .
\]
Each $L$ is positive definite. Its Schur complement over $B$ has two diagonal entries equal to the respective
single-end determinants divided by $\det L_B$. The inverse complement is the endpoint block of $L^{-1}$. Inverting a
positive two-by-two matrix preserves the absolute normalized off-diagonal entry. Thus the ratio is $1/(1-r_t^2)$ where
\[
 r_t=\frac{|(L^{-1})_{1m}|}{\sqrt{(L^{-1})_{11}(L^{-1})_{mm}}}.
\]
Both integrands are nonnegative. For $0<t\le v/4$ the inverse differs from $I\mp tT_0$ by at most $t^2/(1-t)\le tv/2$
in norm. Its diagonal entries are at most two. Hence $r_t\ge tv/4$. Integrating $-\log(1-r_t^2)\ge t^2v^2/16$ on that
interval proves the first bound.

For $a_j=(j+1/2)\pi$ we have
$\tanh x=\sum_{j\ge0}2x/(x^2+a_j^2)$ for real $x$.
Indeed expand $\sinh(xt)/(x\cosh x)$ on $[0,1]$ in $\sin(a_jt)$. Two integrations by parts using the second
derivative equation and derivative one at $1$ give coefficients $2(-1)^j/(x^2+a_j^2)$. Even reflection at $1$ gives
ordinary sine convergence there. Evaluate at $1$, multiply by $x$ and use continuity at zero.

For $a>0$, $2A(A^2+a^2I)^{-1}=(A-\ii a I)^{-1}+(A+\ii a I)^{-1}$. The corner entry of either resolvent is
$(-1)^{m+1}$ divided by its determinant, from the triangular cofactor with diagonal ones. Alternating signs on the
path take $A$ to $-A$. For even $m$ the opposite eigenvalue pairs give both determinants sign $(-1)^{m/2}$ for every
$a>0$. There is no cancellation, so using $\norm A\le2$ in the first term proves the second bound.
\end{proof}

\begin{proof}[Proof of \pref{lower}]
Each site test vanishes by substitution of the Gibbs density. The piece $X$ is independent of the chain, giving
$f_1=0$. Discard from the two ends of $\delta_1(t)$ to the live qubits $a,b$. The remaining sites in $Y_1$ outside
the chain are independent, and the live state is unchanged at every $t$. Lemma~\textup{\ref{endpoint}} gives
$\delta_1(t)\ge c_1 e^{-C_1 w}$. Since $\log h=O(w)$ for fixed $c_0$, any fixed polynomial in $h$ times
$\exp(-cw^{1+\eps})$ is smaller for sufficiently large $h$.
\end{proof}

\section[Earlier results used here]{Results used from earlier work}\label{imports}
The bath hypothesis, the tests for storage and the scale-dependent pieces agree with Section~2 and
Definitions~6.2 and~J.1 of \cite{private}, version 1.1.0, \href{https://doi.org/10.5281/zenodo.25394482}{doi:10.5281/zenodo.25394482}.
Proposition~4.7 and Lemma~D.1 there are the dynamical input to \lref{production}. The cited production proof
integrates entropy production, interpolates the sum of filtered errors and removes the Gaussian filters before taking
the limit of faithful inputs. In this paper only \eqref{produced} and the continuation channel are needed from that
argument. The complete exact Davies--Metropolis example satisfies the dissipation assumption by Proposition 2.6
there, with the calculation repeated in \pref{davies}.

For the transfer from a local estimate, Lemmas 7.1--7.3 and Proposition J.2 of the same work are proved here in the
form needed in Section~\textup{\ref{time}}. Section~\textup{\ref{patch}} supplies the matrix arguments underlying Lemmas 9.3, C.4 and
D.2--D.5 there. Section~\textup{\ref{storage}} gives the one-shot implications. The planar factorization, projected supports
and polar comparison follow the methods of \cite[Lemmas~6.1--6.3 and~8.1--8.4]{plane}, version 3.1.0,
\href{https://doi.org/10.5281/zenodo.25365332}{doi:10.5281/zenodo.25365332}. Sections~\textup{\ref{locality}} and
\ref{recovery} give proofs at the widths and in the norms used here.
\par
\clearpage
\section{Lean formalization}\label{lean}
\noindent Lean~4 proves Theorems~\ref{law} and~\ref{higher} for finite-dimensional environments under
Assumptions~\mbox{\ref{local}--\ref{bath}}, Definitions~\mbox{\ref{channel}--\ref{formdef}} and the constants of
Table~\ref{constants}, Theorem~\ref{static} under Assumption~\ref{local}, and Theorems~\ref{costbound}
and~\ref{onecopy} for all finite registers. The table below also lists two auxiliary checks. The comparator targets are
Theorems~\ref{law}, \ref{higher}, \ref{costbound} and~\ref{onecopy} and the two auxiliary checks, all stated in
\texttt{lean/Statements.lean}. Theorem~\ref{static} is stated with definitions from the proof modules; it is audited
and replayed as a dependency of Theorem~\ref{law}. The formalization excludes Propositions~\ref{davies}
and~\ref{lower} and the sharpness claims of Section~\ref{discussion}, which rest on Proposition~\ref{davies} and on
Yuan's construction.

\begin{center}
\setlength{\tabcolsep}{4pt}
\begin{tabular}{@{}>{\raggedright\arraybackslash}p{.17\linewidth}>{\raggedright\arraybackslash}p{.28\linewidth}p{.51\linewidth}@{}}
\toprule
Result & Lean declaration & Scope and hypotheses\\
\midrule
Theorem~\ref{law}
& \texttt{Barrier.TheoremA}
& \raggedright\arraybackslash Boxes and tori in every dimension $D\ge2$, either filter, every $T\ge0$ and every
finite-dimensional dilation. The constants depend only on the microscopic bounds and the bath. For each $T$ and
dilation one finite measurement of $E$ serves every reference and input, with the bounds
\eqref{planarlaw}--\eqref{strong} for all three quantities.\\
\addlinespace[.6em]
Theorem~\ref{higher}
& \texttt{Barrier.TheoremB}
& \raggedright\arraybackslash The same class. Either test implies the lifetime bounds \eqref{eq:cut46}: the secret
test with average block error and secrecy at most $1/16$ each, and the entanglement-fidelity test for each fixed
$\delta>0$. Encoder and decoder may depend on $T$.\\
\addlinespace[.6em]
Theorem~\ref{static}
& \texttt{Barrier.TheoremC}
& \raggedright\arraybackslash Boxes and tori in every dimension $D\ge2$ under Assumption~\ref{local}. Both
inequalities of \eqref{rankhyp}, hence \eqref{onetest}, for all large $h$, every piece of Definition~\ref{pieces}, every
site test basis and every joint state. The thresholds for $C_0$ and $c_0$ depend only on the microscopic bounds. The
reference is carried by non-interacting sites outside the lattice regions.\\
\addlinespace[.6em]
Theorem~\ref{costbound}
& \texttt{Barrier.TheoremD}
& \raggedright\arraybackslash Both bounds on $\EC$, for all finite registers and states, with absolute constants.\\
\addlinespace[.6em]
Theorem~\ref{onecopy}
& \texttt{Barrier.TheoremE}
& \raggedright\arraybackslash All finite registers and pure states. The minimum over finite measurements is
attained.\\
\addlinespace[.6em]
Normalization
& \texttt{Barrier.Nontriviality}
& \raggedright\arraybackslash At $H=0$ the time-filter form is finite and equals half the sum of squared KMS
commutator norms.\\
\addlinespace[.6em]
Example
& \texttt{Barrier.Nonvacuity}
& \raggedright\arraybackslash For every $D\ge2$, $L\ge1$, $\beta>0$ and positive time-filter width, one qubit under depolarizing
noise meets all hypotheses of Theorems~\ref{law} and~\ref{higher}, evolves at every positive time and passes the entanglement-fidelity
test at $T=0$.\\
\bottomrule
\end{tabular}
\end{center}

\noindent The last two rows show that the formal hypotheses are not vacuous, but only for one non-interacting
qubit. That interacting and noncommuting Hamiltonians with the exact Davies--Metropolis bath satisfy
Assumptions~\ref{markov} and~\ref{bath} is Proposition~\ref{davies}, which is proved in this paper and not in Lean.

\par\Needspace{7\baselineskip}\noindent
Lean assumes a finite environment; the finite-span reduction of Definition~\ref{channel} is proved only in the paper.
Finiteness of the form is also assumed for the time filter, where it holds automatically in finite dimension.
Otherwise the formal hypotheses are as general as the printed ones or more general: scalar terms are allowed, and the
constants are uniform in the Hamiltonian, the generator and the environment.

\Needspace{27\baselineskip}
\paragraph{Formal statement of Theorem~\ref{law}.}
\begingroup\footnotesize
\begin{verbatim}
def UniformBound (V : Matrix (S × E) S ℂ) (N bound : ℝ) : Prop :=
  (∃ P : POVM E, ∀ (R : Type) [Fintype R] [DecidableEq R] (ρ : Op (R × S)),
    State ρ → cmi (observe P (output V ρ)) / N ≤ bound) ∧
  (∀ (n : ℕ) (p : Prior n) (ρ : Fin n → Op S), (∀ i, State (ρ i)) →
    advantage V (cq p ρ) / N ≤ bound) ∧
  (∀ (R : Type) [Fintype R] [DecidableEq R] (ρ : Op (R × S)), Pure ρ →
    advantage V ρ / N ≤ bound)

/-- All channels allowed by the fixed parameters. L^D always counts positions. -/
def AtWait (m : Micro) (b : Bath)
    (goal : ∀ (S E : Type) [Fintype S] [DecidableEq S] [Fintype E] [DecidableEq E],
      ℕ → ℝ → SuperC S → Matrix (S × E) S ℂ → Prop) : Prop :=
  ∀ (L : ℕ), 1 ≤ L → ∀ (Vtx : Type) [Fintype Vtx] [DecidableEq Vtx]
    (periodic : Bool) (loc : Vtx → Point m L) (d : Sites Vtx) (h : Interaction d),
    LocalBounds m L periodic loc h →
    ∀ F gen P, Dynamics b m.β (energy h) F gen P →
    ∀ T : ℝ, 0 ≤ T → ∀ (E : Type) [Fintype E] [DecidableEq E]
      (V : Matrix (Config d × E) (Config d) ℂ), IsDilation (P T 0) V →
        goal (Config d) E L T (P T 0) V

def TheoremA_statement : Prop :=
  ∀ (m : Micro) (b : Bath), ∃ c C : ℝ, 0 < c ∧ 0 < C ∧
    AtWait m b fun _ _ _ _ _ _ L T _ V =>
      UniformBound V ((L : ℝ)^m.D) (C * rate m.D c (clock T))
\end{verbatim}
\endgroup

\noindent The record \texttt{m} holds the bounds of Assumption~\ref{local} and $\beta$, and \texttt{b} holds the
filter and $c_d$ of Assumption~\ref{bath}, so $c,C$ cannot depend on $L$, $T$ or the input. \texttt{LocalBounds} is
Assumption~\ref{local}, and \texttt{Dynamics} collects Assumptions~\ref{markov} and~\ref{bath} for the generator
path \texttt{gen} and propagator \texttt{P}. \texttt{IsDilation (P T 0) V} makes $V$ a Stinespring isometry of
$\mathcal N_T$. In \texttt{UniformBound} the three clauses are the conditional mutual information after one
measurement of $E$, the private information of every ensemble, and twice the coherent information. \texttt{clock T}
is $u=1+\log(1+T)$ and \texttt{rate} is the right side of \eqref{planarlaw}--\eqref{strong} without $C$.
All definitions are in \texttt{lean/Statements.lean}, which imports only Mathlib.

\paragraph{Axioms, versions and checks.}
All seven declarations depend only on \texttt{propext}, \texttt{Classical.choice} and \texttt{Quot.sound}.
The comparator of Lean~4.35.0 matched its six targets against \texttt{lean/Challenge.lean}
and replayed the proofs in the Lean kernel and in the independent Nanoda kernel.
\begin{verbatim}
lean-toolchain   leanprover/lean4:v4.35.0
Lean commit      eb6cafb7290e8bd5f2937522d8d804f58f02bafc
mathlib          56a005855ea17e0b0958f73ec801ae140b0a1679
SHA-256 of lean/SHA256SUMS
ede20f13995d0813f7d78f6c1f361ee2c71826c0fc813fa840c2df9cc8c41467
\end{verbatim}

\par\Needspace{12\baselineskip}
\paragraph{Reproduction.}
The archive on p.~\pageref{archive} contains \texttt{lean/}. With Lean~4.35.0 installed through \texttt{elan}, Git
and network access, and \texttt{lake-manifest.json} kept in place, run these commands in order from \texttt{lean/},
stopping on any error.
\begin{verbatim}
lake exe cache get
lake build
lake env lean -j1 -M6144 scripts/Audit.lean
\end{verbatim}
The last command checks all 10,318 compiled declarations in the 1,024 project modules against the three axioms above.
\texttt{lean/README.md} describes the optional comparison in both kernels.
\par
{\normalsize\raggedright
}

\begin{thebibliography}{99}
\setlength{\itemsep}{2pt plus 1pt minus 1pt}
\interlinepenalty=10000
\phantomsection\addcontentsline{toc}{section}{References}
\bibitem{afh} R.~Alicki, M.~Fannes and M.~Horodecki, On thermalization in Kitaev's 2D model, J. Phys. A: Math. Theor.~42 (2009) 065303. \href{https://doi.org/10.1088/1751-8113/42/6/065303}{doi:10.1088/1751-8113/42/6/065303}. \href{https://arxiv.org/abs/0810.4584}{arXiv:0810.4584}.
\bibitem{ahhh} R.~Alicki, M.~Horodecki, P.~Horodecki and R.~Horodecki, On thermal stability of topological qubit in Kitaev's 4D model, Open Syst. Inf. Dyn.~17 (2010) 1--20. \href{https://doi.org/10.1142/S1230161210000023}{doi:10.1142/S1230161210000023}. \href{https://arxiv.org/abs/0811.0033}{arXiv:0811.0033}.
\bibitem{blmt} A.~Bakshi, A.~Liu, A.~Moitra and E.~Tang, High-temperature Gibbs states are unentangled and efficiently preparable (2025). \href{https://arxiv.org/abs/2403.16850v2}{arXiv:2403.16850v2}.
\bibitem{bdl} S.~Balasubramanian, M.~Davydova and T.-C.~Lin, A passive self-correcting quantum memory in three dimensions (2026). \href{https://arxiv.org/abs/2605.10943}{arXiv:2605.10943}.
\bibitem{bh11} S.~Bravyi and J.~Haah, Energy landscape of 3D spin Hamiltonians with topological order, Phys. Rev. Lett.~107 (2011) 150504. \href{https://doi.org/10.1103/PhysRevLett.107.150504}{doi:10.1103/PhysRevLett.107.150504}. \href{https://arxiv.org/abs/1105.4159}{arXiv:1105.4159}.
\bibitem{bh13} S.~Bravyi and J.~Haah, Quantum self-correction in the 3D cubic code model, Phys. Rev. Lett.~111 (2013) 200501. \href{https://doi.org/10.1103/PhysRevLett.111.200501}{doi:10.1103/PhysRevLett.111.200501}. \href{https://arxiv.org/abs/1112.3252}{arXiv:1112.3252}.
\bibitem{bt} S.~Bravyi and B.~M.~Terhal, A no-go theorem for a two-dimensional self-correcting quantum memory based on stabilizer codes, New J. Phys. 11 (2009) 043029. \href{https://doi.org/10.1088/1367-2630/11/4/043029}{doi:10.1088/1367-2630/11/4/043029}. \href{https://arxiv.org/abs/0810.1983}{arXiv:0810.1983}.
\bibitem{brown} B.~J.~Brown, D.~Loss, J.~K.~Pachos, C.~N.~Self and J.~R.~Wootton, Quantum memories at finite temperature, Rev. Mod. Phys.~88 (2016) 045005. \href{https://doi.org/10.1103/RevModPhys.88.045005}{doi:10.1103/RevModPhys.88.045005}. \href{https://arxiv.org/abs/1411.6643}{arXiv:1411.6643}.
\bibitem{ckg} C.-F.~Chen, M.~J.~Kastoryano and A.~Gily\'en, An efficient and exact noncommutative quantum Gibbs sampler (2023). \href{https://arxiv.org/abs/2311.09207}{arXiv:2311.09207}.
\bibitem{clbt} S.~Chesi, D.~Loss, S.~Bravyi and B.~M.~Terhal, Thermodynamic stability criteria for a quantum memory based on stabilizer and subsystem codes, New J. Phys.~12 (2010) 025013. \href{https://doi.org/10.1088/1367-2630/12/2/025013}{doi:10.1088/1367-2630/12/2/025013}. \href{https://arxiv.org/abs/0907.2807}{arXiv:0907.2807}.
\bibitem{davies} E.~B.~Davies, Markovian master equations, Commun. Math. Phys. 39 (1974) 91--110. \href{https://doi.org/10.1007/BF01608389}{doi:10.1007/BF01608389}.
\bibitem{dklp} E.~Dennis, A.~Kitaev, A.~Landahl and J.~Preskill, Topological quantum memory, J. Math. Phys.~43 (2002) 4452--4505. \href{https://doi.org/10.1063/1.1499754}{doi:10.1063/1.1499754}. \href{https://arxiv.org/abs/quant-ph/0110143}{arXiv:quant-ph/0110143}.
\bibitem{commuting} S.~Douglas and N.~Mghirbi, No superpolynomial passive quantum memory from commuting Hamiltonians in two dimensions, v1.0.1 (2026). \href{https://doi.org/10.5281/zenodo.25182642}{doi:10.5281/zenodo.25182642}.
\bibitem{plane} S.~Douglas and N.~Mghirbi, No superpolynomial passive qubit storage on square tori and open squares, v3.1.0 (2026). \href{https://doi.org/10.5281/zenodo.25365332}{doi:10.5281/zenodo.25365332}.
\bibitem{private} S.~Douglas and N.~Mghirbi, Private information lives one dimension lower than total information in commuting thermal memories, v1.1.0 (2026). \href{https://doi.org/10.5281/zenodo.25394482}{doi:10.5281/zenodo.25394482}. Concept \href{https://doi.org/10.5281/zenodo.25371719}{doi:10.5281/zenodo.25371719}.
\bibitem{fr} O.~Fawzi and R.~Renner, Quantum conditional mutual information and approximate Markov chains, Commun. Math. Phys. 340 (2015) 575--611. \href{https://doi.org/10.1007/s00220-015-2466-x}{doi:10.1007/s00220-015-2466-x}. \href{https://arxiv.org/abs/1410.0664v3}{arXiv:1410.0664v3}.
\bibitem{companion} D.~Goel, Gibbs states pass structured joint separability tests. Ten barriers pinpoint what the 2D reduction still needs, v2 (2026). \href{https://doi.org/10.5281/zenodo.25372816}{doi:10.5281/zenodo.25372816}.
\bibitem{goel} D.~Goel, Hastings's (2011\/) 2D thermal triviality question reduces to a single corner inequality, v1 (2026). \href{https://doi.org/10.5281/zenodo.25371876}{doi:10.5281/zenodo.25371876}.
\bibitem{hp} J.~Haah and J.~Preskill, Logical-operator tradeoff for local quantum codes, \mbox{Phys. Rev. A}~86 (2012) 032308. \href{https://doi.org/10.1103/PhysRevA.86.032308}{doi:10.1103/PhysRevA.86.032308}. \href{https://arxiv.org/abs/1011.3529}{arXiv:1011.3529}.
\bibitem{kim} I.~H.~Kim, Global Markov property of quantum Gibbs states (2026). \href{https://hexagonmath.org/2612.03328v1}{\mbox{Hexagon preprint~2612.03328v1}}.
\bibitem{klt} A.~K\'om\'ar, O.~Landon-Cardinal and K.~Temme, Necessity of an energy barrier for self-correction of Abelian quantum doubles, Phys. Rev. A~93 (2016) 052337. \href{https://doi.org/10.1103/PhysRevA.93.052337}{doi:10.1103/PhysRevA.93.052337}. \href{https://arxiv.org/abs/1601.01324}{arXiv:1601.01324}.
\bibitem{lp} O.~Landon-Cardinal and D.~Poulin, Local topological order inhibits thermal stability in 2D, Phys. Rev. Lett. 110 (2013) 090502. \href{https://doi.org/10.1103/PhysRevLett.110.090502}{doi:10.1103/PhysRevLett.110.090502}. \href{https://arxiv.org/abs/1209.5750}{arXiv:1209.5750}.
\bibitem{michnicki} K.~P.~Michnicki, 3D topological quantum memory with a power-law energy barrier, Phys. Rev. Lett.~113 (2014) 130501. \href{https://doi.org/10.1103/PhysRevLett.113.130501}{doi:10.1103/PhysRevLett.113.130501}. \href{https://arxiv.org/abs/1406.4227}{arXiv:1406.4227}.
\bibitem{nkplane} H.~Nishikawa and T.~Kuwahara, Global Markovianity of two-dimensional quantum Gibbs states. Quasi-locality of quantum belief propagation and its limitations (2026). \href{https://arxiv.org/abs/2612.25936v2}{arXiv:2612.25936v2}.
\bibitem{nk} H.~Nishikawa and T.~Kuwahara, Quantum thermal states are globally Markov at any temperature (2026). \href{https://arxiv.org/abs/2612.29166v1}{arXiv:2612.29166v1}.
\bibitem{pg} M.~Parentin and R.~Ganardi, All about entanglement cost (2026). \href{https://arxiv.org/abs/2612.27193v1}{arXiv:2612.27193v1}.
\bibitem{peschel} I.~Peschel, Calculation of reduced density matrices from correlation functions, \mbox{J. Phys. A: Math. Gen.}~36 (2003) L205--L208. \href{https://doi.org/10.1088/0305-4470/36/14/101}{doi:10.1088/0305-4470/36/14/101}. \href{https://arxiv.org/abs/cond-mat/0212631}{arXiv:cond-mat/0212631}.
\bibitem{schmitt} L.~Schmitt, A marginal bound on entanglement cost and classical capacity (2026). \href{https://arxiv.org/abs/2612.24962v1}{arXiv:2612.24962v1}.
\bibitem{temme} K.~Temme, Thermalization time bounds for Pauli stabilizer Hamiltonians, Commun. Math. Phys.~350 (2017) 603--637. \href{https://doi.org/10.1007/s00220-016-2746-0}{doi:10.1007/s00220-016-2746-0}. \href{https://arxiv.org/abs/1412.2858}{arXiv:1412.2858}.
\bibitem{wangpath} X.~Wang, Energy barriers, path multiplicity and lifetimes of thermal quantum memories (2026). \href{https://doi.org/10.5281/zenodo.25325875}{doi:10.5281/zenodo.25325875}.
\bibitem{wang} X.~Wang, Geometry, energy barriers and dynamical limits of local quantum memories (2026). \href{https://doi.org/10.5281/zenodo.25210668}{doi:10.5281/zenodo.25210668}.
\bibitem{survival} X.~Wang, Survival capacity of local thermal stabilizer memories. Staircases, rate--lifetime trade-offs and defects (2026). \href{https://doi.org/10.5281/zenodo.25305862}{doi:10.5281/zenodo.25305862}.
\bibitem{wanglife} X.~Wang, Thermal lifetimes of local quantum memories: witness free energy, cheap paths, classes and design (2026). \href{https://doi.org/10.5281/zenodo.25305864}{doi:10.5281/zenodo.25305864}.
\bibitem{winter} A.~Winter, Tight uniform continuity bounds for quantum entropies. Conditional entropy, relative entropy distance and energy constraints, Commun. Math. Phys. 347 (2016) 291--313. \href{https://doi.org/10.1007/s00220-016-2609-8}{doi:10.1007/s00220-016-2609-8}. \href{https://arxiv.org/abs/1507.07775}{arXiv:1507.07775}.
\bibitem{wb} N.~Wyderka, R.~Brinster, H.~Kampermann, D.~Bru\ss\ and T.~V.~Kondra, Correlations do not decrease entanglement cost (2026). \href{https://arxiv.org/abs/2612.27106v1}{arXiv:2612.27106v1}.
\bibitem{yoshida} B.~Yoshida, Feasibility of self-correcting quantum memory and thermal stability of topological order, Ann. Phys.~326 (2011) 2566--2633. \href{https://doi.org/10.1016/j.aop.2011.06.001}{doi:10.1016/j.aop.2011.06.001}. \href{https://arxiv.org/abs/1103.1885}{arXiv:1103.1885}.
\bibitem{yuan} A.~C.~Yuan, Almost optimal self-correcting quantum memories in $D\ge3$ dimensions (2026). \href{https://arxiv.org/abs/2612.02133v1}{arXiv:2612.02133v1}.
\end{thebibliography}
\end{document}